\documentclass[fleqn,usenatbib]{mnras}

\usepackage{newtxtext,newtxmath,comment}
\usepackage[T1]{fontenc}
\usepackage{float}
\DeclareRobustCommand{\VAN}[3]{#2}
\let\VANthebibliography\thebibliography
\def\thebibliography{\DeclareRobustCommand{\VAN}[3]{##3}\VANthebibliography}

\usepackage{graphicx}	% Including figure files
\usepackage{amsmath}	% Advanced maths commands
\title[LoTSS DR2 AGN environments]{Disentangling jet--environment connections with 400,000 radio galaxies from the LOFAR Two-Metre Sky Survey}

\author[J. H. Croston]{
J. H. Croston$^{1}$\thanks{E-mail: Judith.Croston@open.ac.uk}, M.~J. Hardcastle$^{2}$, K.~J.~Duncan$^{3}$, and H.~J.~A. R\"{o}ttgering$^{4}$
\\
$^{1}$School of Physical Sciences, The Open University, Walton Hall, Milton Keynes, MK7 6AA, UK\\
$^{2}$Centre for Astrophysics Research, University of Hertfordshire, College Lane, Hatfield AL10 9AB, UK\\
$^{3}$Institute for Astronomy, University of Edinburgh Royal Observatory, Blackford Hill, Edinburgh, EH9 3HJ, UK\\
$^{4}$Leiden Observatory, Leiden University, PO Box 9513, 2300 RA Leiden, The Netherlands\\
}

\date{Accepted XXX. Received YYY; in original form ZZZ}

\pubyear{2025}

\begin{document}
\label{firstpage}
\pagerange{\pageref{firstpage}--\pageref{lastpage}}
\maketitle

\begin{abstract}
The LOFAR Two-Metre Sky Survey (LoTSS) provides the largest radio source samples to date. We present a new catalogue of environmental richness estimates for 383,802 radio-loud AGN (RLAGN), comprising a subset of LoTSS Data Release 2 with $z<1$, constructed using the DESI Legacy Imaging Surveys photometric catalogues. Focusing primarily on a luminosity-complete sub-sample with $0.2 < z < 0.8$, we examine the relationships between environmental richness, radio properties and stellar mass. Moderate to high-luminosity RLAGN occupy environments spanning a very wide range of environmental richness, from poor groups to rich clusters, with a median halo mass of $M_{500} \sim 3 \times 10^{13}\,\text{M}_{\odot}$. The median environmental halo mass and host-galaxy stellar mass increase with radio luminosity up to around the canonical Fanaroff-Riley break luminosity, but are decoupled at luminosities above this break. This high luminosity decoupling does not appear linked to accretion mode and may result from changes in jet/lobe evolution at higher power and/or the relationship between luminosity and jet power. At fixed redshift, we find a strong trend of increasing radio luminosity with stellar mass and halo mass for extended, hundred-kpc scale radio galaxies. We find no evidence that halo mass influences radio luminosity at fixed stellar mass, but find a relation between stellar mass and radio luminosity at fixed halo mass for rich systems. We make available the largest catalogue to date of environmental richness measurements for RLAGN, which will provide a useful resource for studies of jet populations, environmental impact, and wider questions in galaxy evolution.
\end{abstract}


\section{Introduction}
\label{sec:intro}

Galaxy evolution is regulated via a number of feedback processes linked to star formation and fuelling of the central black hole. Radio-loud active galaxies (RLAGN) are systems in which a key feedback process can be observed in action. Radio emission associated with jet activity is ubiquitous in the most massive galaxies at low redshift \citep[e.g.][]{sabater19}, and these jets are thought to regulate gas cooling and star formation in massive galaxies, galaxy groups and clusters \citep[e.g.][]{fabian12,hardcastle20,bourne23,harrison24}. Questions remain about the evolutionary cycles of jet activity in massive galaxies, the microphysics of the feedback process, and the impact of jet-driven feedback on the evolution of the gas-mass fraction over cosmic time \citep[e.g.][]{oppenheimer21}. To address these questions, it is necessary to build as complete a picture as possible of the relationships between radio/AGN properties and the large-scale environments into which radio jets channel their energy output. 

There have been many previous studies of the environmental properties of AGN, and of radio-loud AGN in particular \citep[see, e.g.][for recent reviews]{hardcastle20,magliocchetti22}. Methods include optical and infrared characterisation of surrounding galaxy densities \citep[e.g.][]{ching17,croston19}, direct measurement via X-ray observations of the intracluster or intragroup medium into which the jets propagate \citep[e.g.][]{croston08,ineson13,ineson15}, and two-point correlation measures of clustering scales \citep[e.g.][]{magliocchetti04,hickox09,petter24}. The large-scale environments of galaxies within the cosmic web and their multi-wavelength signals are also actively being explored \citep[e.g.][]{oei22}. To date, X-ray observations have provided the most detailed characterisation of the immediate environment of evolving radio jets, lobes and ``bubbles'', including well-determined gas density and pressure profiles that can be used as constraints for hydrodynamical modelling of radio-source evolution and impact \citep[e.g.][]{laing02,bourne19,hardcastle14}. Unfortunately, deep X-ray studies can only be carried out for relatively small samples and nearby redshifts due to the sensitivity limitations of current generation X-ray telescopes, although {\it eROSITA} \citep{predehl21} is enabling systematic measurements of global group/cluster properties including environments of AGN \citep[e.g.][]{pasini22}. Future X-ray facilities such as {\it NewAthena} \citep{nandra13} will enable dramatic progress in studying RLAGN environments.

One strong conclusion from both optical and X-ray studies is that, while radio-loud AGN are common in the richest galaxy clusters, the majority of RLAGN at low redshifts are found in galaxy groups \citep[e.g.][]{best04,croston08,ineson15,ching17}. There are some conflicting results as to whether properties such as radio luminosity and source size are related to large-scale environment \citep[e.g.][]{ineson15,magliocchetti18,ching17,pasini20}. However, relationships have been found between radio {\it morphology} and environment \citep[e.g.][]{owen76,odea85,mingo19,hardcastle20}, and with accretion mode \citep[e.g.][]{gendre13,ineson15,ching17}. Most of these studies are based on comparatively small and/or flux-limited samples, and are limited to relatively low redshifts, so cannot fully address the questions posed at the start of this section.

The LOFAR Two-Metre Sky Survey (LoTSS) \citep{shimwell19,shimwell22,shimwell26} is sensitive to much lower surface brightness and steeper spectrum systems than could be detected in earlier large-area surveys, and so provides a large and representative dataset for exploring radio-galaxy physics. In this work we compile environment richness estimates using the all-sky photometric redshift catalogue for the DESI Legacy Imaging Surveys (Data Release 8) of \citet{duncan22}, for the subset of LoTSS Data Release 2 (DR2) radio sources with well-determined redshifts and $z < 1$. The aim of this work is to facilitate large population studies that incorporate group/cluster membership information, as well as to establish overall environmental properties for the sample and their relation to AGN properties. In Section~\ref{sec:methods} we describe the datasets used and our method for measuring environmental richness, and we validate our method against other richness and halo mass measurements. In Section~\ref{sec:science} we present our results for both the radio-loud AGN (RLAGN) and non-AGN population, and investigate the relations between radio properties and group/cluster properties. In Section~\ref{sec:discussion} we place our results in the context of previous work and discuss their implications for radio-loud AGN physics and jet feedback, and in Section~\ref{sec:conclusions} we present our conclusions.

Throughout the paper we assume a cosmology with $H_{0} = 70$ km s$^{-1}$ Mpc$^{-1}$, $\Omega_{\rm m}= 0.3$ and $\Omega_{\Lambda}= 0.7$.

\section{Data and methods}
\label{sec:methods}
\subsection{Datasets and sample selection}

Our parent radio source sample is the LoTSS DR2 catalogue of optically identified sources \citep{hardcastle23}, which is a value-added catalogue of $\sim 4$ million sources derived from the LoTSS DR2 source catalogue \citep{shimwell22} with careful association of extended source components via a citizen science project as well as optical identifications (for $85$ per cent of sources) and reliable redshift measurements or estimates (for $58$ per cent of sources). The catalogue also includes host-galaxy stellar mass estimates obtained via SED fitting. For our environmental richness measurements we use the all-sky photometric redshift catalogue for the DESI Legacy Imaging Surveys of \citet{duncan22} to identify candidate group/cluster members in the regions around each radio source. Following \citet{wen15}, we use the total $r$-band luminosity of neighbouring galaxies as an environmental richness proxy, and we apply a k-correction using \texttt{kcorrect}\footnote{\url{https://kcorrect.readthedocs.io/en/5.1.2/}} \citep{blanton07} to enable calculation of absolute $r$-band luminosities. The median $5\sigma$ limiting magnitude of the DESI Imaging Legacy Surveys varies between $m_{\rm r} = 23.7 - 24.3$ \citep{dey19} across the surveyed area,  which enables reliable detection of bright cluster member galaxies out to $z = 1$ (see Section~\ref{sec:optrich}). 

Our method, which is explained fully in Section~\ref{sec:optrich}, involves identifying potential group/cluster member galaxies via spatial and redshift selection. We make environmental richness estimates for all LoTSS DR2 sources that have either a spectroscopic redshift or a well-determined photometric redshift\footnote{Sources with well-determined redshift are defined as those with \texttt{flag\_qual}==1 in the catalogue of \citet{hardcastle23}}. As the systems with photometric redshifts have a larger uncertainty in the redshift range being searched for members we discuss the quality of our results for both the full sample and the spectroscopic subsample (which comprises $32$ per cent of the radio-loud AGN subsample of our catalogue) in later sections. We use an updated version of the catalogue of \citet{hardcastle23}\footnote{available at \url{www.lofar-surveys.org/dr2_release.html}} which incorporates new spectroscopic redshifts from DESI DR1 \citep{desi25} and updated stellar masses for those sources, roughly doubling the number of DR2 sources with spectroscopic redshifts. To minimise contamination in the environmental estimates, we restrict the radio sample used for the environmental study to a redshift range of $z<1$, as this is the range in which the scatter in photometric redshifts for the catalogue of \citet{duncan22} is less than $10$ per cent. %We discuss the implications of the spectroscopic selection in Section~\ref{sec:zselec}.

Although we calculated the environmental richness for all radio sources meeting the redshift selection criteria (1,758,343 radio sources), the majority of our scientific analysis will focus on radio-loud AGN. In  Section~\ref{sec:science} we therefore apply a further selection to exclude star-forming galaxies, using the radio-excess and mid-IR colour-based AGN sample selection of \citet{hardcastle25}. The resulting sample of RLAGN with $z<1$ comprises 383,802 objects. These samples are discussed further in Section~\ref{sec:science}.

The aim of the present work is to obtain a local environmental richness estimate and/or upper limits for each individual LoTSS DR2 radio source. Rather than cross-matching with an existing group catalogue, our local richness estimation method enables us to use all of the available information about the neighbouring galaxy population for each source. Obtaining individual measurements and limits for systems in the poorest group environments will enable statistical investigations of environmental properties and source evolution across the widest range in radio source and environmental properties.

In order to verify our optical richness estimates and obtain estimates of halo mass, we used the galaxy group/cluster catalogue of \citet{yang21} derived from the DESI Legacy Imaging Surveys, with mass estimates obtained via halo abundance matching (hereafter the ``Yang21 sample''). \citet{yang21} report a $60$ per cent completeness in member identification for $90$ per cent of halos with mass greater than $10^{12.5} h^{-1}\,\text{M}_{\odot}$ at $z < 1$. We note that the \citet{yang21} catalogue was derived from the same parent dataset as our environmental estimates, but using a different photometric redshift catalogue \citep{zhou21}. \citet{duncan22} note the consistency between their redshift estimates and those of Zhou et al. in the redshift range of interest for this work. We also carried out some comparisons using the eROSITA galaxy cluster catalogue of \citet{bulbul24} (hereafter the ``eRASS sample''), which is an X-ray flux limited sample, spanning a mass range of $5 \times 10^{12}\,\text{M}_{\odot}$ to $2 \times 10^{15}\,\text{M}_{\odot}$.

\subsection{Optical richness measurements and halo mass calibration}
\label{sec:optrich}

Our aim is to obtain the most reliable estimate of the environmental richness at the location of each radio source, and so we use the parent radio source positions and redshifts as our starting point for identifying potential group and cluster members. In the initial stages of our method development and validation we used only the subset of LoTSS sources with spectroscopic redshifts, to ensure that the redshift search region was well anchored. However, after preliminary cross-calibration (using the approaches set out below) and visual checking, we extended the catalogue to all LoTSS sources with well-determined redshifts (\texttt{flag\_qual} == 1 in the catalogue of \citealt{hardcastle23}). We discuss comparisons between the full and spectroscopic subsamples in later sections. 

Following \citet{wen15}, we use the total, background-subtracted $r$-band luminosity of potential cluster members within a radius of 1 Mpc and an appropriate redshift range as our initial optical richness measure, $L_{\rm 1 Mpc}$. We then obtain a scaling relation between $L_{\rm 1Mpc}$ and $R_{500}$\footnote{$R_{500}$ is the radius within which the mean total density is 500 times the critical density, $\rho_{\rm c}(z)$.} by cross-matching our sample with the calibration sample with previously measured group/cluster masses. Finally, we repeat the cluster member identification within a fixed overdensity radius for each object, so as to obtain a richness estimator that accounts for the dependence of cluster size on halo mass.

Our aim is to identify the bright cluster member galaxies and to select uniformly the cluster galaxy population at each redshift, and so we calculate the evolution-corrected $r$-band magnitude, $M_{\rm r}^{\rm e}$ and apply a magnitude threshold for member galaxies of $M_{\rm r}^{\rm e} < -20.5$ (following \citet{wen15}). For objects with positive k-correction, as expected for bright cluster member galaxies, our selection is expected to be luminosity-complete out to $z \sim 0.7 - 0.8$. We discuss redshift selection effects further in Section~\ref{sec:zselec}. 

The first step in measuring $L_{\rm 1 Mpc}$ is to determine the most appropriate group/cluster centre. While previous studies show that powerful radio galaxies are often located at group or cluster centres, this is not always the case, particularly at lower luminosities \citep[e.g.][]{croston19} and so we experimented with several approaches to identifying the most probable group or cluster centre within an appropriate projected physical distance ($\Delta r$) and redshift range ($\Delta z$) of the LoTSS source. We explored the use of two centring approaches: (i) identification of the brightest galaxy within the search region around each source (following \citealt{wen15}), and (ii) a luminosity-weighted mean of the locations of candidate member galaxies within the search region. In the discussions that follow we refer to quantities measured using these two approaches as the BCG and LUMW richness measures, respectively.

We used a redshift search criterion of $\Delta z < 0.04 (1 + z)$, where $z$ is the catalogued redshift of the radio source's host galaxy (column \texttt{z\_best} in the catalogue of \citet{hardcastle23}). The $\Delta z$ criterion corresponds to $2\sigma_{\rm z}$, where $\sigma_{\rm z}$ is the typical dispersion in the photometric redshift estimates of \citet{duncan22} over the redshift range considered. 

After exploration of several values for $\Delta r$, we adopted $\Delta r = {\rm 1 Mpc}$ for both the centre identification as well as the initial richness estimator $L_{\rm 1 Mpc}$. While it is possible to obtain a comparable mass calibration for a range of $\Delta r$ values, our primary aim is to obtain a relatively local environmental richness measure, and systematic visual checking found that this was the best compromise for poor and rich systems. The majority of galaxy environments are group scale, so that this search distance encompasses the virial radius; however, the choice of $\Delta r$ could lead to underestimation of the cluster richness and/or central offset of the LoTSS source in cases where the source is located in the outskirts of a very rich cluster. We comment further on any impact of this potential bias for the most massive environments in the context of validation and scaling relations below.

For each LoTSS source, we then used the following procedure to measure $L_{\rm 1 Mpc}$ separately for the BCG and LUMW central positions:
\begin{enumerate}
    \item Identify galaxies within $\Delta r < 1\,{\rm Mpc}$ of the identified centre at the source redshift and within $\Delta z < 0.04 (1 + z$). 
    \item Determine the total $r$-band luminosity of the potential cluster members within a radius of 1\,\text{Mpc} in units of $L_{*}(z)$. 
    \item Obtain an estimate of the background luminosity of non-member galaxies within the selected region by identifying galaxies within $2\,{\rm Mpc} < \Delta r < 4\,{\rm Mpc}$ of the centre position in the same redshift slice, summing their $r$-band luminosity in 12 angular sectors of the 2 -- 4 Mpc annulus, excluding outlier sectors, and then rescaling to match the area of the source region.
    \item Record the background-subtracted $L_{\rm 1\,Mpc}$ and estimate the associated uncertainty via the standard error on the summed $r$-band luminosity in the source region and background sectors, combined in quadrature. 
\end{enumerate}

\begin{figure}
\includegraphics[width=\columnwidth]{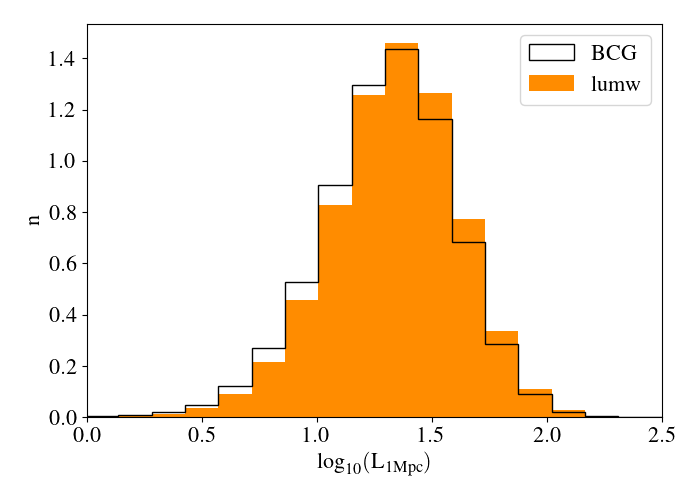}
\caption{Probability density functions for the $L_{\rm 1Mpc}$ distributions obtained using the BCG centres (solid black line) and luminosity-weighted centres (red filled region) for the full sample. $L_{\rm 1Mpc}$ has units of $L_{*}(z)$, as discussed in the text.}
    \label{fig:bcglumw}
\end{figure}

Using this procedure, we were able successfully to obtain $L_{\rm 1 Mpc}$ measurements for 1,755,191 radio sources, comprising 99.8 per cent of sources with good redshifts at $z < 1$. The distributions of (background-subtracted) $L_{\rm 1 Mpc}$ for the BCG and LUMW centres are shown in Fig.~\ref{fig:bcglumw}. There is a slight offset in the distributions, with the median luminosities differing by $\sim 7$ per cent. Visual checking of randomised subsamples of poor, medium richness and rich systems led us to conclude that -- while there are individual cases where the LUMW centre better corresponds to the most obvious visual overdensity -- in general the BCG-based centres appear most reliable. We checked that subsequent calibration steps are not sensitive to the choice of centre, and retain positions and richness quantities for both centre definitions. Our final catalogue includes properties for both centres, with a quality flag to indicate where the two central positions have a large offset, to enable future catalogue users to explore individual subsamples more carefully and/or to filter based on reliability of the central offset estimate. 

\begin{figure*}
\includegraphics[width=0.95\textwidth]{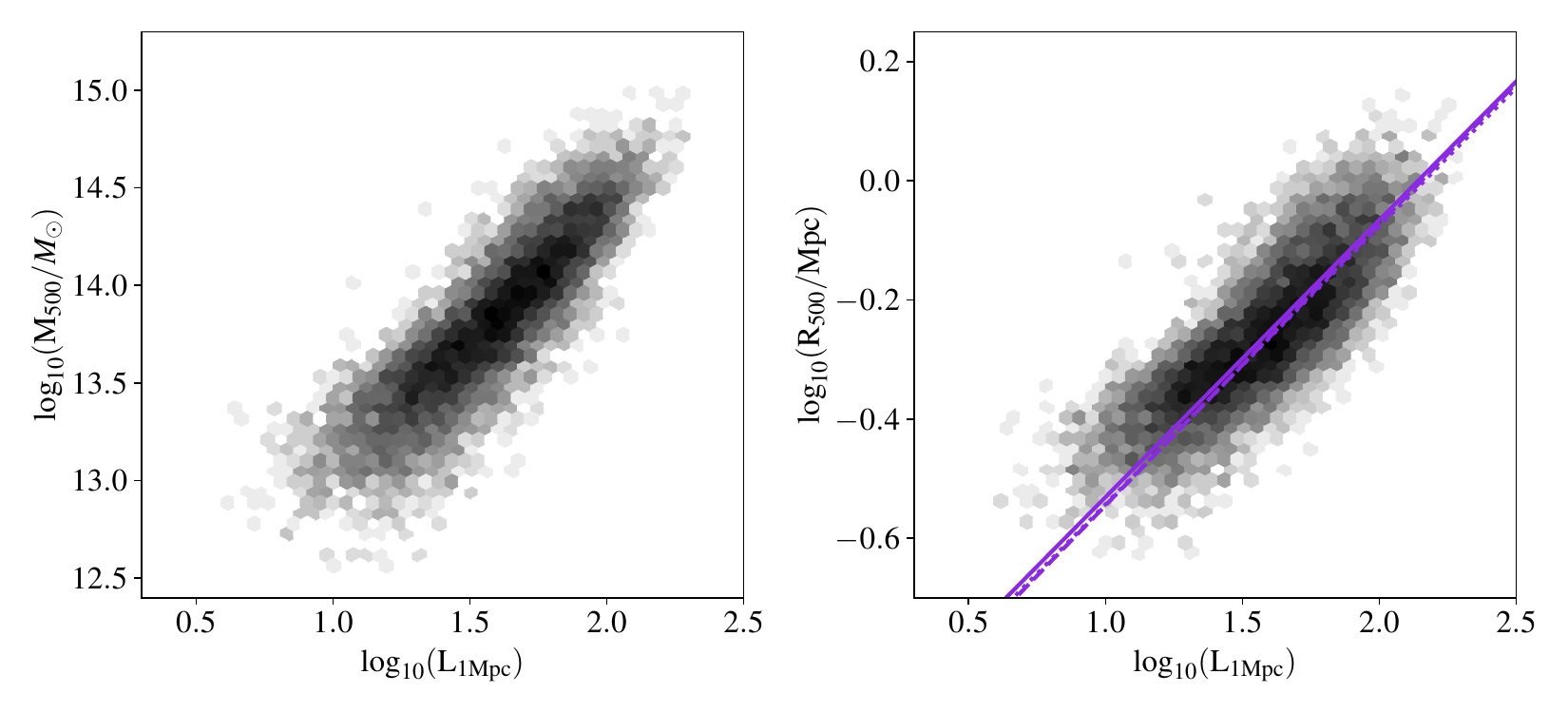}
\caption{Comparisons of $L_{\rm 1Mpc}$ with $M_{500}$ (left) and $R_{500}$ (right) for the combined cross-matched comparison sample. The best-fitting relation for the full sample with BCG centres is shown as a solid purple line for the right-hand plot. The spectroscopic subsample and LUMW-centre full sample fits are plotted as dashed and dotted lines, but these are nearly indistinguishable. $L_{\rm 1Mpc}$ has units of $L_{*}(z)$, as discussed in the text.}
    \label{fig:massrel}
\end{figure*}

To test the reliability of our richness estimates and to proceed to richness estimates in physical overdensity regions, we examined the relations between $L_{\rm 1Mpc}$, $M_{500}$ and $R_{500}$ using the Yang21 catalogue as a calibration sample. In each case, we searched for the nearest match within a radius of $1.5R_{500}$ of the group centre and a redshift slice of $\Delta z < 0.01 (1 + z)$, resulting in a cross-matched sample of 11,278 clusters. For this step we used a more conservative redshift range than for the cluster member selection above, so as to obtain a clean calibration sample, but we have tested that varying the redshift criterion does not significantly alter the resulting calibration. Figure~\ref{fig:massrel} shows that $L_{\rm 1Mpc}$ is well correlated with halo mass, and therefore with $R_{500}$, demonstrating that it is a useful environmental richness measure. 

We also investigated whether it was possible to calibrate the sample against an X-ray cluster catalogue, to enable comparisons with direct hydrostatic mass estimates. We compared the eRASS catalogue described in Section~\ref{sec:methods} with the Yang21 catalogue, but find that the X-ray flux limit for the eRASS sample means that it contains very few matched systems with $M_{500} < 10^{14}\,{\rm M}_{\odot}$. The resulting scaling relations would be biased to high mass at low optical richness. We therefore decided to use only the Yang21 sample for the mass calibration.

We obtained a best-fitting relation between $L_{\rm 1Mpc}$ and $R_{500}$ for the Yang21 sample, using {\sc linmix} \citep{kelly07}, to refine our richness estimates and minimise any halo-mass dependence caused by use of a fixed physical radius in the previous step. In the right-hand panel of Figure~\ref{fig:massrel} we show the relations for the BCG and LUMW subsamples for the full (photometric and spectroscopic) sample, as well as the BCG relation for the spectroscopic subsample alone. All three relations have slopes and intercepts consistent to within $<2$, leading to the following scaling:
\begin{equation}
    \log_{10}{R_{500} / {\rm Mpc}} = (0.47\pm0.01)\log_{10}{L_{\rm 1Mpc}} - 1.0\pm0.1
\end{equation}
with a dispersion of $\sigma_{\rm logR} = 0.03$.

This relation was then used to determine $R_{500}$ for every radio source in the sample so as to be able to obtain a final richness measurement for a fixed overdensity region. We chose to use a radius of $1.5R_{500}$ after experimentation with different multiplicative factors of $R_{500}$, finding that smaller overdensity radii (e.g. $R_{500}$) were too small for reliable member selection, leading to a $>30$ per cent increase in scatter, particularly at the low mass end. For a typical assumed profile shape, $1.5R_{500}$ is of a similar scale to the virial radius \citep[e.g.][]{arnaud05}, and so is an appropriate scale to encompass the majority of cluster member galaxies.

\begin{figure}
\includegraphics[width=\columnwidth]{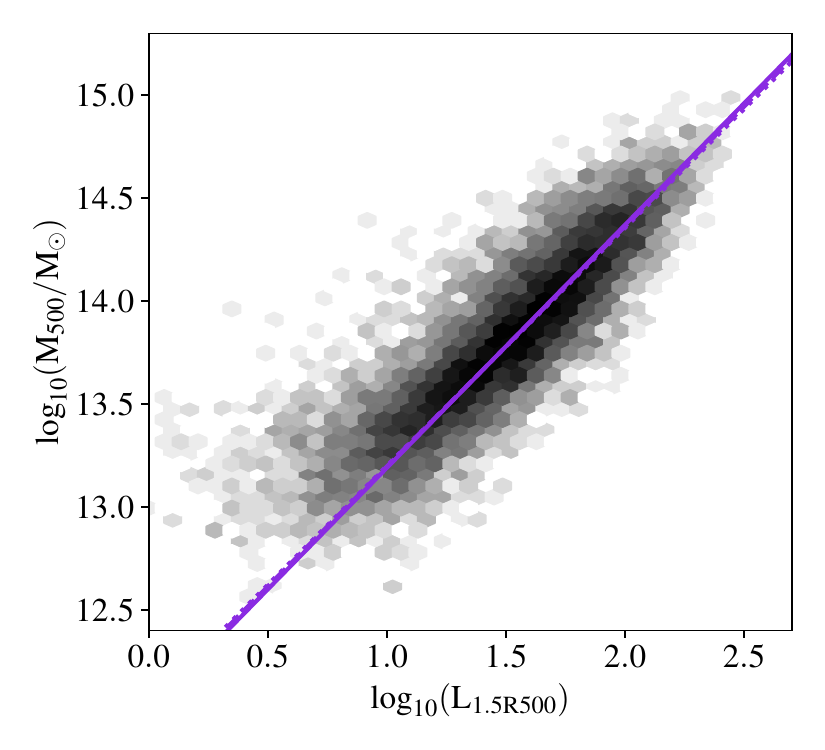}
\caption{Left: Comparison of $L_{1.5R500}$ and $M_{500}$ for the cross-matched comparison sample, with best-fitting relation  (for the full sample and BCG centres) shown as a purple solid line. The spectroscopic subsample and LUMW-centre full sample fits are plotted as dashed and dotted lines, but these are nearly indistinguishable. $L_{\rm 1.5R500}$ has units of $L_{*}(z)$, as discussed in the text.}
    \label{fig:massrel2}
\end{figure}

\subsection{Halo mass calibration}

Figure~\ref{fig:massrel2} shows the relation between $L_{\rm 1.5R500}$ and $M_{500}$ for the cross-matched sample\footnote{For the Yang21 sample, halo mass $M_{\rm h}$, which corresponds to $M_{\rm 180m}$ (the mass within a radius of overdensity $180 \times$ the mean density) in units of $h^{-1}$, was converted to $M_{500}$, assuming the median redshift and a typical halo concentration parameter of $c = 4$, resulting in $M_{500} = 0.74M_{\rm h}$}. The plotted line corresponds to the best-fitting relation obtained using {\sc linmix} \citet{kelly07}, which has the form:
\begin{equation}
    \log_{10}{M_{500} / {10^{14} M_{\odot}}} = (1.17\pm0.01) \log_{10}{L_{\rm 1.5R500}} - 1.97\pm0.01
\end{equation}
with a scatter of $\sigma_{\rm logM} = 0.07$.

The scatter in the $L_{\rm 1.5R500}$--$M_{500}$ relation increases towards the low-mass end, and we cannot calibrate for halo mass below $M_{500} \sim 10^{13}\,\text{M}_{\odot}$ (corresponding to $L_{\rm 1.5R500} \lesssim 5$). 

An additional caveat is that, in general, optical-brightness based richness estimators cannot reliably distinguish between structures that are virialised and galaxy overdensities that are not. In the analysis that follows, we present results both in terms of the directly measured optical richness, $L_{\rm 1.5R500}$ and the inferred halo mass, for ease of interpretation. However, we emphasise that our catalogue is primarily a resource for statistical investigations of the properties of subpopulations and samples of interests. For individual objects, the halo mass estimates should be used with caution at the low-mass end and for objects with a substantial offset between the BCG and luminosity-weighted centres, which may be more likely to correspond to regions associated with cosmic web filaments.

\section{Results}
\label{sec:science}
 
In the Sections that follow we briefly discuss the full environmental sample with $z<1$, before focusing on the radio-loud AGN population, for which we define several subsamples. Table~\ref{tab:subsamples} summarises the main subsamples referred to in the text that follows. Details of the associated publicly released catalogues are provided in Appendix~\ref{app:cats}.

\begin{table*}
    \begin{tabular}{p{0.2\textwidth}|p{0.1\textwidth}|p{0.4\textwidth}}
    \hline
    Sample & N & Description\\
    \hline
    Full environments sample &1,755,191& All sources with measured environmental richness ($L_{\rm 1Mpc}$)\\
    Calibration sample & 11,278&Sample cross-matched with Yang21 catalogue for validation and $R_{500}$ and $M_{500}$ estimation\\
    All Radio-loud AGN & 383,802 & RLAGN subsample \\
    Spectroscopic RLAGN & 98,518& The subset of all RLAGN with spectroscopic redshifts \\
    Good centre RLAGN & 172,454 & The subset of all RLAGN with well-defined environment centres ($\texttt{flag\_cen}>0$)\\
    Luminosity-complete RLAGN & 111,578 & The subset of all RLAGN with $0.2 < z < 0.8$ and $L_{\rm 144MHz} > 3 \times 10^{24}\,\text{W}\,\text{Hz}^{1}$\\
    \hline
    \end{tabular}
    \caption{Samples referred to in the text. The second column lists the sample size and the final column provides a description.}
    \label{tab:subsamples}
\end{table*}

\begin{figure*}
    \includegraphics[width=0.9\textwidth]{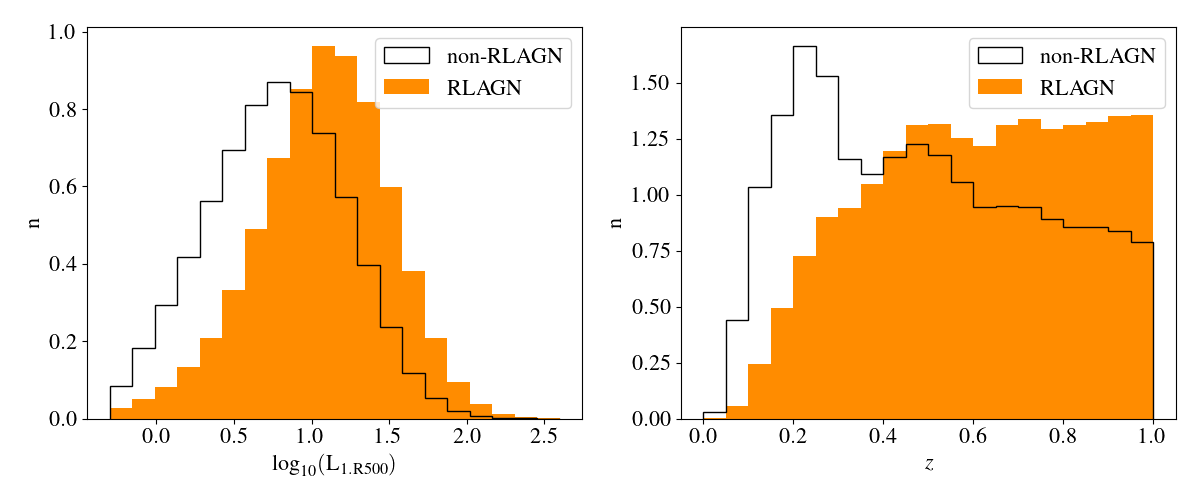}
    \includegraphics[width=0.9\textwidth]{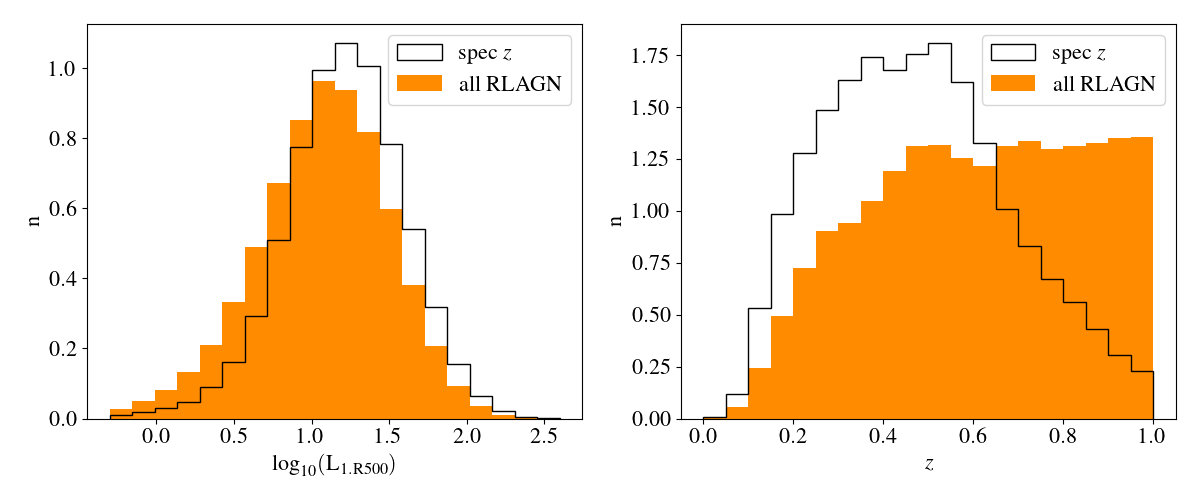}
    \includegraphics[width=0.9\textwidth]{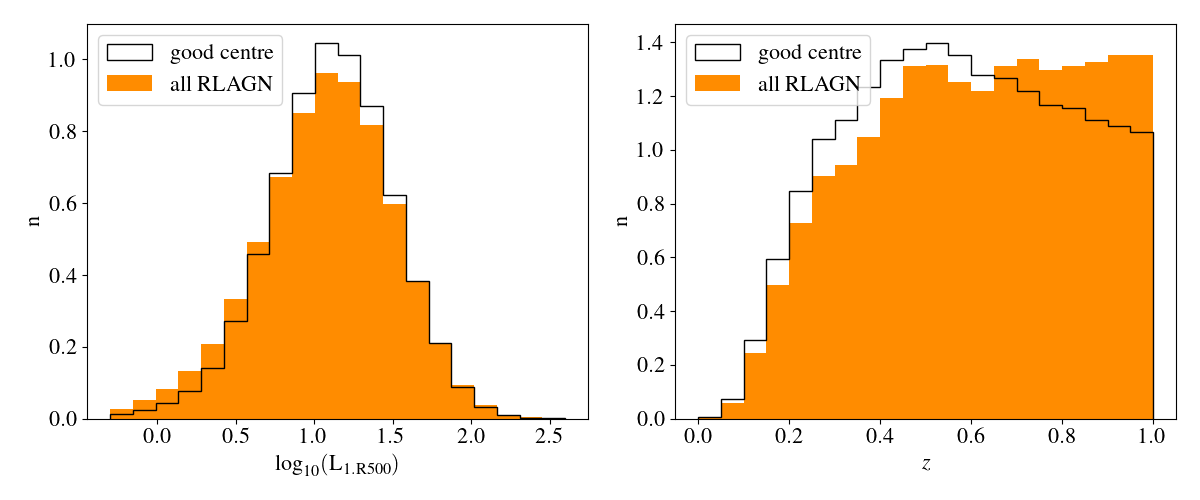}
    \caption{The ${\rm L}_{\rm 1.5R500}$ distribution (l) and redshift distribution (r) for subsets of the sample. Units are as for previous Figures. From top to bottom comparisons are shown between: the RLAGN and non-RLAGN subsamples; the RLAGN with spectroscopic redshift and the full RLAGN sample; and the RLAGN with reliable group centres (${\texttt{flag\_cen}}>0$) and the full sample. The distributions are plotted as probability density functions, normalised to 1.}
    \label{fig:allenvs}
\end{figure*}

Figure~\ref{fig:allenvs} shows the global properties of the sample. In the top panel the sample is separated into RLAGN and non-RLAGN, based on the radio-excess AGN selection of \citet{hardcastle25}. We find a substantial difference in the overall large-scale environmental properties of the radio-loud AGN and non-AGN (mostly star-forming galaxies) in the LoTSS sample. It is important to note that the redshift distributions for the RLAGN and non-RLAGN subsets are very different, as shown in the right-hand panel, with the majority of non-AGN radio sources at $z<0.2$. We do not carry out any further analysis on the non-RLAGN sample in this work; however, we include the full sample of environments in our released catalogue to enable further investigations of the environments of the star-forming galaxy population.

The middle panel compares the properties of the RLAGN sample with spectroscopic redshifts will the full RLAGN sample, and the bottom panel compares the subsample with the most reliable group centres (defined as having either the BCG and LUMW positions within a projected distance of 200 kpc of each other\footnote{The threshold in projected distance was chosen based on an estimate on the uncertainty in the LUMW centre for the typical richness}, or the LoTSS optical ID within 200 kpc of the BCG) with the full sample. Unsurprisingly, the redshift distribution for the spectroscopic subsample is substantially different to that of the full RLAGN sample. The richness distributions are also found to differ, with spectroscopic RLAGN inhabiting systematically richer environments (median $L_{\rm 1.5R500}$ 34 per cent higher). We attribute this to their systematically higher stellar masses, as discussed later. 

The proportion of systems with well-defined centres decreases at the highest redshifts and there is a slight difference in the richness distribution for the less reliably centred systems, in the sense that these include a slightly higher proportion of lower richness systems. The median value of $L_{\rm 1.5R500}$ is around 6 per cent higher for the good centre subsample. These differences are likely due both to difficulties in determining the centre of poorer systems and the most distant systems reliably and to a higher proportion of unrelaxed low density environments in the sample without good central positions.

The analysis in the remainder of this paper is based on the RLAGN sample including both the spectroscopic and photometric subsamples, and without applying any environmental quality or centre quality filters. For key results and conclusions we show comparisons with the spectroscopic and good quality centre subsamples. The centre and redshift filtering does not alter any of the results and conclusions presented in the sections that follow, with the exception of some differences in satellite fraction and properties, as discussed in Section~\ref{sec:loc}.

\begin{figure*}
    \includegraphics[width=\textwidth]{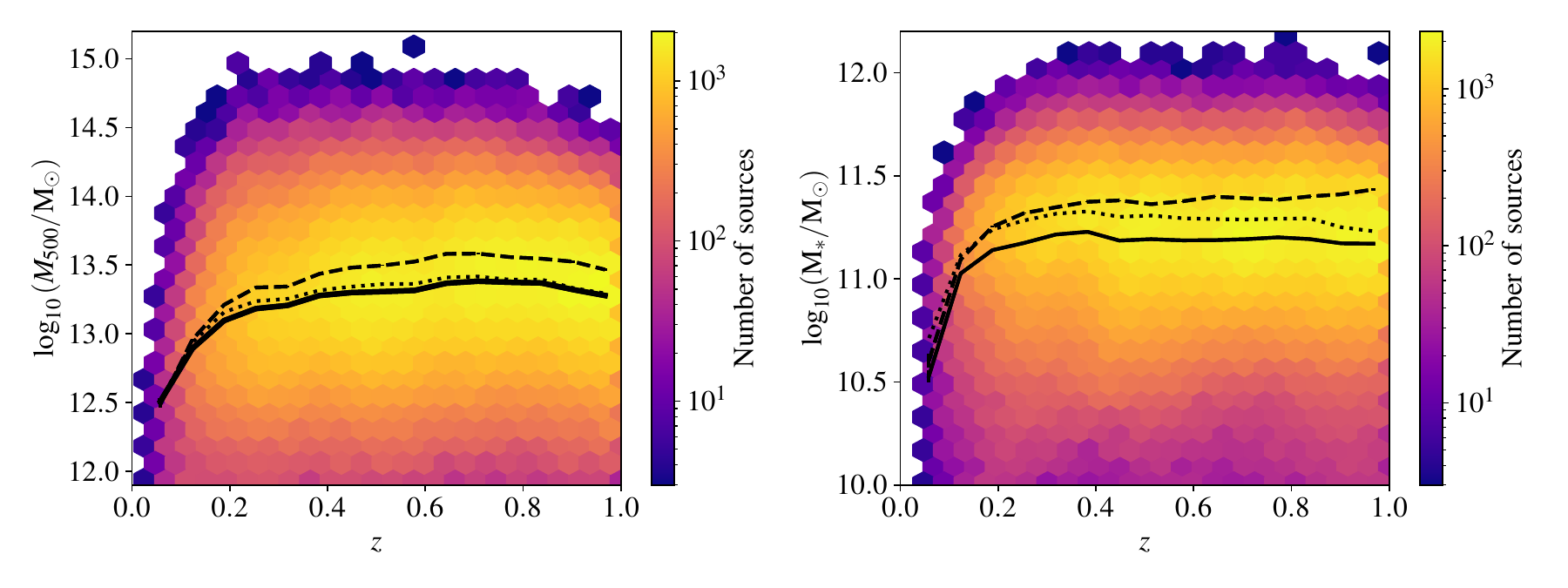}
    \caption{The halo mass (left) and host-galaxy stellar mass distributions (right) for the full sample. For both plots, the solid line shows the median value as a function of $z$ for the full sample, the dashed line shows the median for the subsample with spectroscopic redshifts, and the dotted line shows the subsample with good centres. Bootstrap erors on the median values are smaller than the line thickness due to the very large number of objects in each redshift bin.}
    \label{fig:richness}
\end{figure*}

Figure~\ref{fig:richness} shows the distributions of environmental richness and of host-galaxy stellar mass versus redshift for the RLAGN sample (using the stellar mass estimates of \citealt{hardcastle23}). The range of environmental richness and stellar mass at each redshift is intrinsically broad, as expected. The solid, dashed and  dotted lines show the median values at each redshift for the full RLAGN sample, spectroscopic subsample and ``good centre'' subsample, respectively. In Figure~\ref{fig:richness} and throughout the paper, errors on median binned quantities correspond to 90 per cent confidence intervals obtained via bootstrap sampling, drawing 1000 random samples with replacement. The plotted uncertainties on the medians in Figure~\ref{fig:richness} are typically smaller than the line thickness because of the very large numbers of objects in each redshift bin. At each redshift, the spectroscopic RLAGN in our sample have a slightly higher median environmental richness than the full sample. As indicated by the corresponding plot for stellar mass, this difference in large-scale environment is a direct consequence of the selection effects of the spectroscopic sample: the spectroscopic sample is increasingly biased to higher stellar mass systems at higher redshifts, and in the redshift range probed preferentially targets luminous red galaxies (LRGs) that preferentially occupy denser environments. The ``good centre'' subsample is nearly indistinguishable from the full sample in the left-hand panel, but has systematically higher stellar masses (by $\sim 0.1$ dex over most of the redshift range). This is likely to be due to a higher proportion of BCG-hosted RLAGN relative to non-BCG hosted AGN in the ``good centre'' subsample as a result of the selection criterion based on correspondence between the RLAGN and the BCG centre position.

%{\color{red} We note that the proportion of ``good quality'' environmental richness estimates is lower for the non-RLAGN than for the RLAGN [quantify?], which is due to the typically lower richness leading to larger fractional uncertainty on $L_{\rm 1 Mpc}$ as well as less certain central positions. } The left-hand panel of Figure~\ref{fig:richness} shows that the median richness for the RLAGN (solid line) has very slight redshift dependence in the range $0.2 < z \leq 0.8$, consistent with the expected completeness of the optical catalogue for bright cluster members. We focus on this redshift range for our subsequent analysis.

\subsection{Redshift trends and sample selection}
\label{sec:zselec}

\begin{figure*}
    \includegraphics[width=0.48\textwidth]{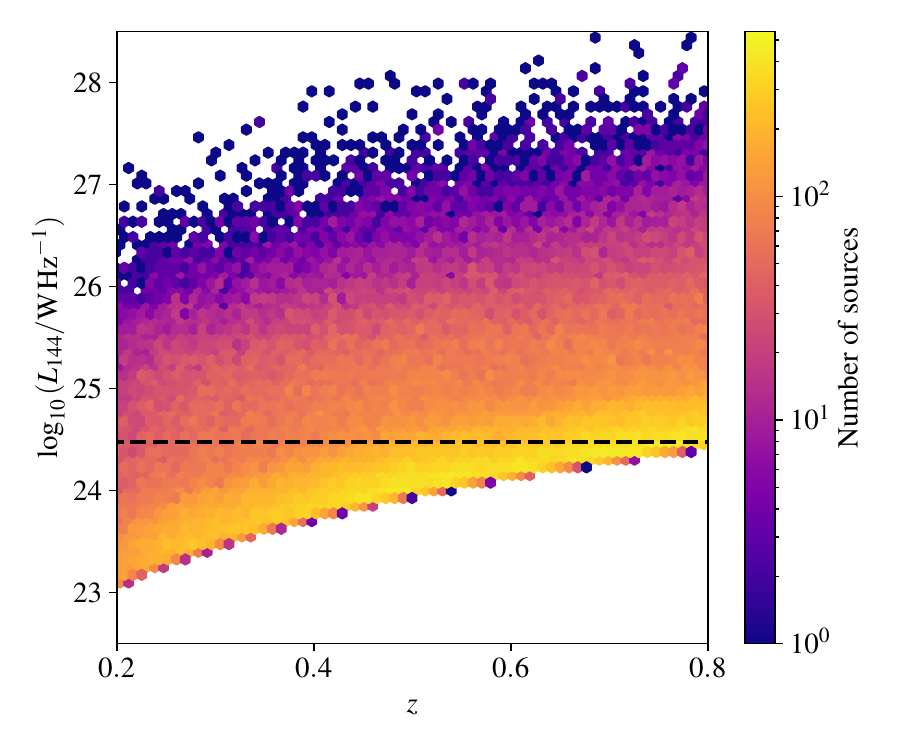}
    \includegraphics[width=0.48\textwidth]{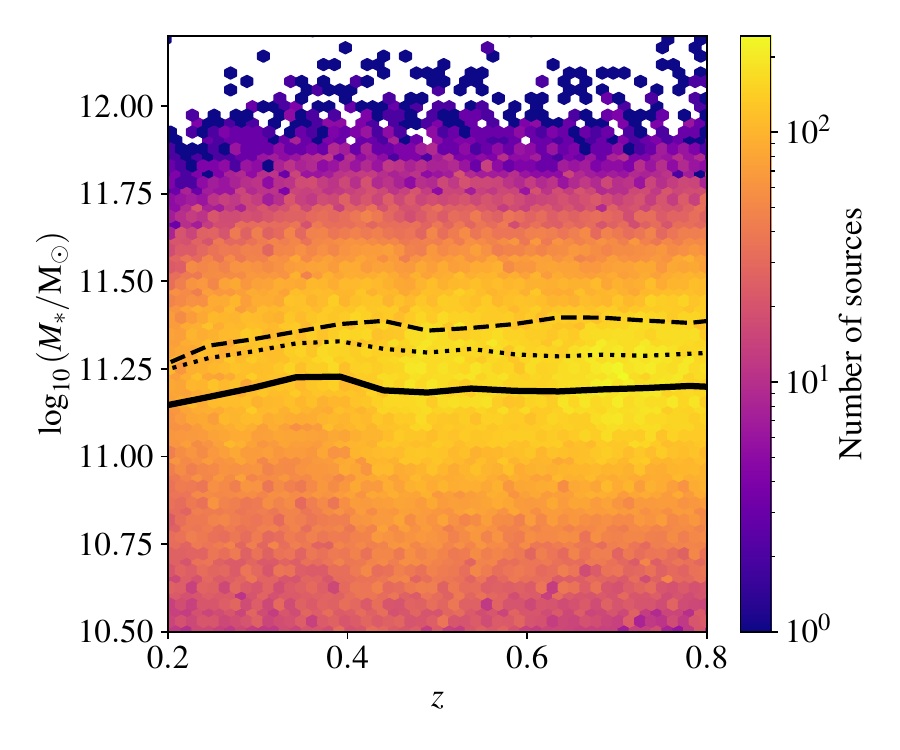}
    \caption{Left: the distribution with redshift of radio luminosity for the RLAGN sample, with the horizontal dashed line indicating the limit above which the sample is complete across the plotted $z$ range. 
    Right: the distribution of host-galaxy stellar mass for the subsample of RLAGN with $L_{\rm 144MHz} > 3 \times 10^{24}\,\text{W}\,\text{Hz}^{-1}$. The solid line indicates the median value in bins of redshift, with errors on the median plotted, but smaller than the linewidth. The dashed and dotted lines are as for Figure~\ref{fig:richness}.}
    \label{fig:zdist}
\end{figure*}

We next explore the redshift dependence of the radio properties of the RLAGN sample. The left-hand panel of Figure~\ref{fig:zdist} shows the distribution of radio luminosity, $L_{\rm 144MHz}$, with redshift. The horizontal dashed line, at a luminosity of $L_{\rm 144MHz} = 3 \times 10^{24}\,\text{W}\,\text{Hz}^{-1}$, indicates the luminosity above which the RLAGN sample can be considered complete across the $0.2 < z \leq 0.8$ range. 

Considering only this luminosity-complete subsample of RLAGN, the right-hand panel of Figure~\ref{fig:zdist} shows the host-galaxy stellar mass distribution for the subsample with $L_{\rm 144MHz} > 3 \times 10^{24}\,\text{W}\,\text{Hz}^{-1}$ and $0.2 < z \leq 0.8$, and shows that the $M_{*}$ distribution for the full sample has no significant dependence on $z$ in this range. As expected based on Figure~\ref{fig:richness}, the subsample with good centres and the spectroscopic subsample both have systematically slightly higher masses. We nevertheless mitigate carefully against any residual host-galaxy redshift selection effects through carrying out our main analyses in a series of redshift slices. For the analysis that follows we use only the luminosity-complete RLAGN sample with $L_{\rm 144MHz} > 3 \times 10^{24}\,\text{W}\,\text{Hz}^{-1}$ and $0.2 < z \leq 0.8$, with one exception: we also define luminosity-complete subsamples for each individual redshift slice to enable us to extend our analysis of environmental trends to make best use of the available data at the low-redshift end. These subsamples are only used for Figures~\ref{fig:lsrich} and \ref{fig:lsrich2}. All Figures note in their caption which subsample is used.

\begin{figure}
\includegraphics[width=\columnwidth]{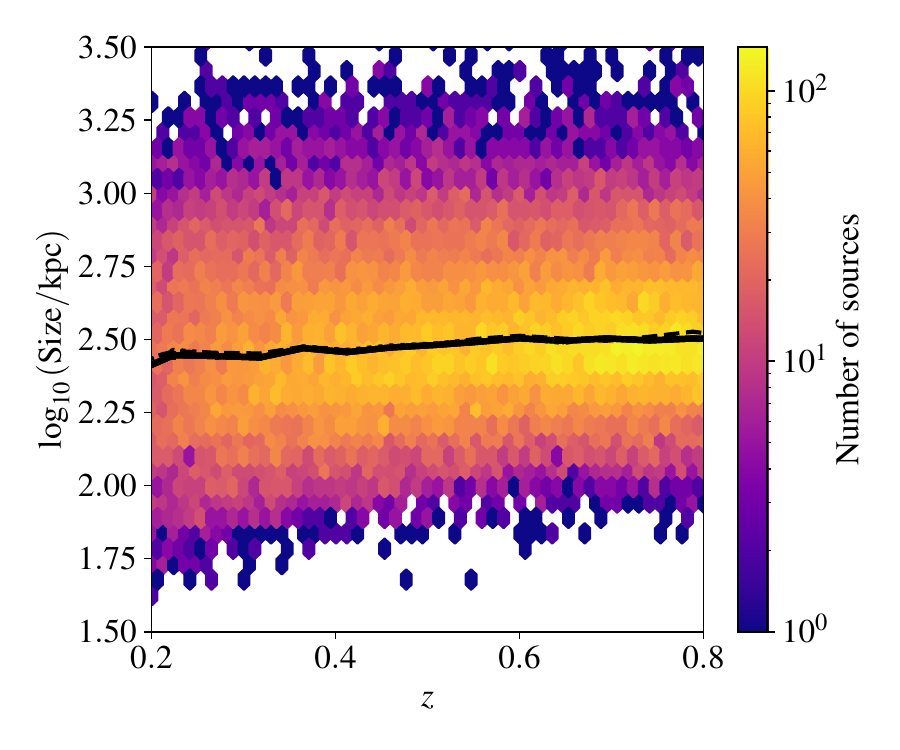} 
\caption{The distribution of (projected) radio source size with redshift, for the $0.2 < z \leq 0.8$, luminosity-complete subsample of RLAGN. The solid black line indicates the median source size at a given redshift. Errors on the median are smaller than the linewidth. The spectroscopic and good centre subsamples are also plotted as dashed and dotted lines, but their size distributions are indistinguishable from the full sample.}
\label{fig:z_size}
\end{figure}

%\begin{figure*}
%\includegraphics[width=0.9\textwidth]{specfraction_mass_z_3e24.pdf} 
%\caption{Left: The fraction of the full RLAGN sample included in the spectroscopic sample as a function of redshift, for the subsample with $L_{\rm 144MHz} > 3 \times 10^{24}\,\text{W}\,\text{Hz}^{-1}$; right: a comparison of the stellar-mass properties of the spectroscopic sample and the full RLAGN sample for the same luminosity range. The shaded regions encompass 68 per cent of the sources.}
%\label{fig:mstar_selec}
%\end{figure*}

Finally, we also consider the impact of redshift selection effects on the observed distribution of source sizes for the resolved subset of our sample, which comprises $40$ per cent of the sources above $3 \times 10^{24}\,\text{W}\,\text{Hz}^{-1}$ in the range $0.2 < z < 0.8$. Figure~\ref{fig:z_size} shows that the median radio source size for the luminosity-complete RLAGN sample does not change significantly across the redshift range, but the lower size bound of the distribution increases with redshift. We therefore consider that our analysis is unlikely to be affected by any substantial biases related to source size selection effects. However, we emphasise that the minimum measured angular sizes in the sample are limited by resolution, while surface brightness sensitivity limits will systematically lead to lower size (and total flux) estimates at high redshift for morphologies in which brightness decreases along the source (e.g. FRIs). Physical source sizes at higher redshift may also be smaller due to increased inverse-Compton losses to the cosmic microwave radiation decreasing the brightness of outer source regions, and/or due to changes in typical environment. 

\subsection{Environmental properties of the RLAGN sample}
\label{sec:envagn}
We now consider the relationship between radio and environmental properties. For the full RLAGN sample with $z < 1$, we find a median halo mass of $M_{500} = 2.0 \times 10^{13}\,\text{M}_{\odot}$\footnote{We do not report an uncertainty here, as the 90 per cent confidence interval on the median, obtained via the bootstrap method, is negligibly small, so that uncertainty on the median for the underlying population will be dominated by any systematics arising from sample construction.}. For the results that follow, we use the luminosity-complete RLAGN sample with $L_{144} > 3 \times 10^{24}\,\text{W}\,\text{Hz}^{-1}$ in the range $0.2 < z \leq 0.8$, for which the median inferred halo mass is $M_{500} \sim 3 \times 10^{13}\,\text{M}_{\odot}$\footnote{As above, we do not report an uncertainty here -- see previous footnote}. We present the results in this Section and those that follow in terms of $M_{500}$, for ease of interpretation and comparison with other work, but note the caveats on the calibration between optical richness and halo mass in Section~\ref{sec:optrich}. Our conclusions relate mainly to relative environmental richness, and so an alternative calibration could be applied without affecting conclusions relating to environmental trends. 

\begin{figure*}
\includegraphics[width=\textwidth]{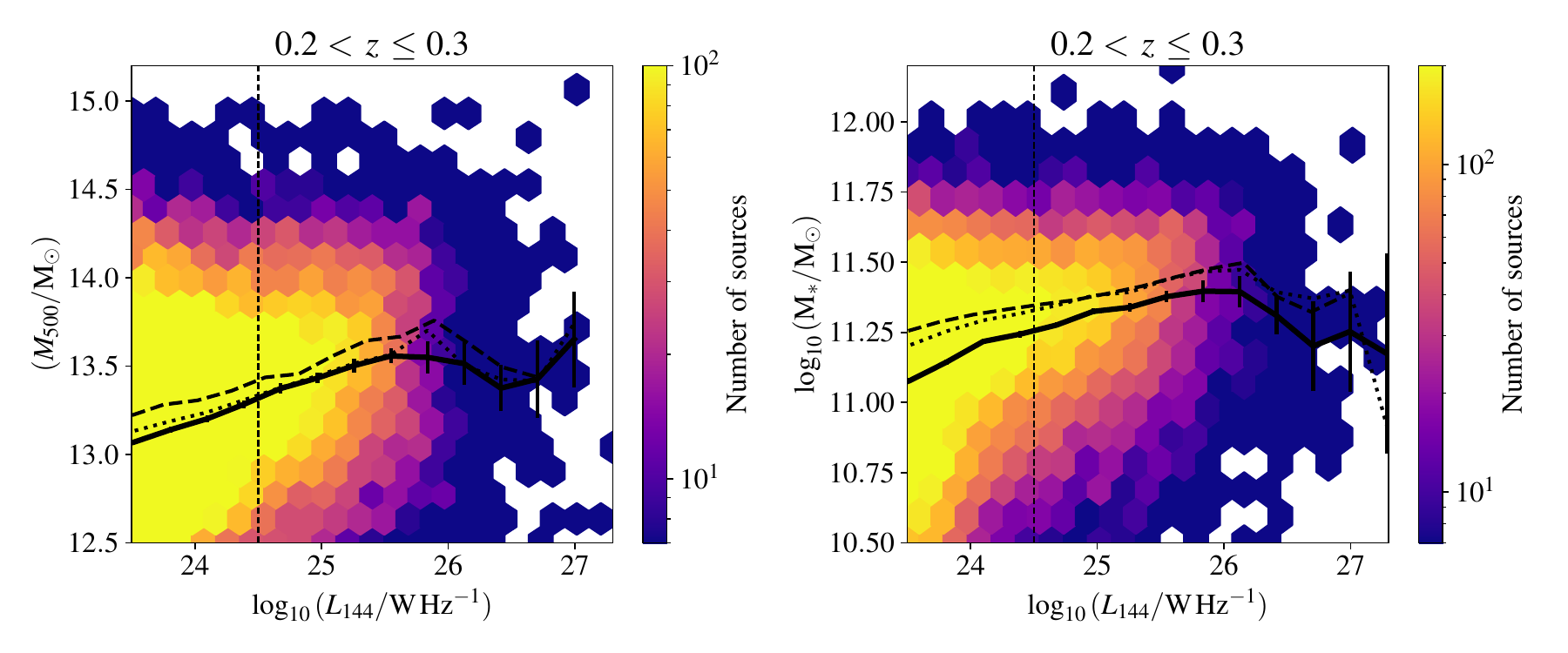}
\includegraphics[width=\textwidth]{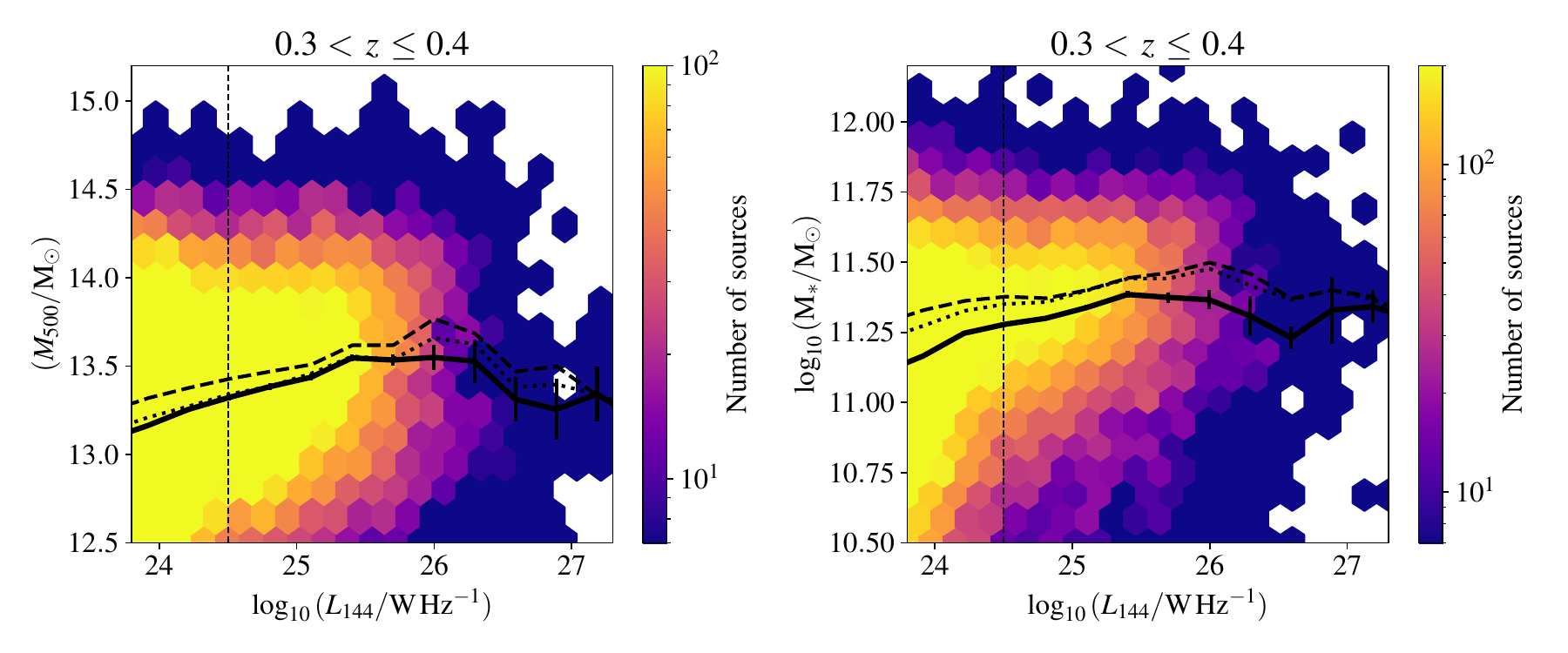}
\includegraphics[width=\textwidth]
{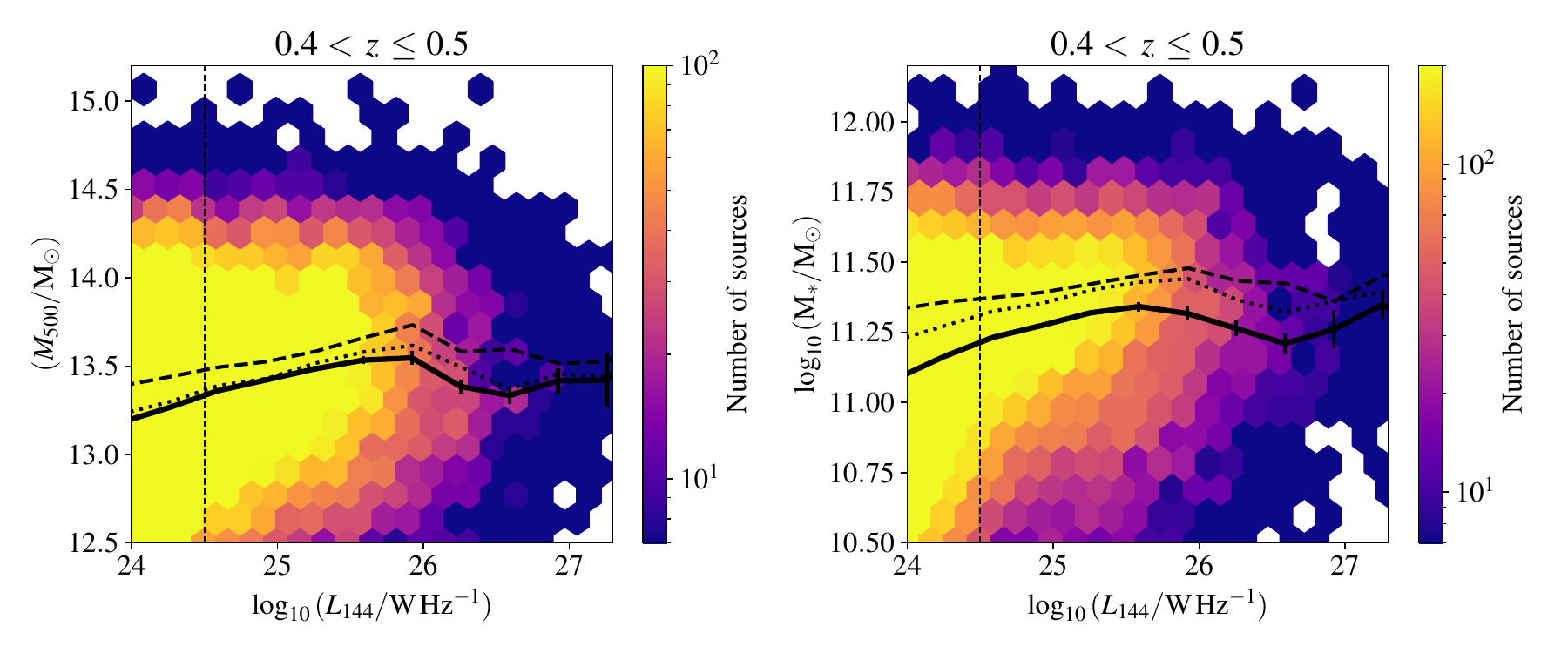}
    \caption{The relation between radio luminosity and halo mass (left column) and host-galaxy stellar mass (right column) for luminosity-complete RLAGN subsamples in bins of redshift between $0.2 < z< 0.5$. Only bins containing at least 3 sources are plotted. Solid lines indicate median values of each parameter, with 90 percent bootstrap confidence ranges on the plotted median for each bin (in some cases smaller than the line width). The dashed and dotted lines are the medians for the spectroscopic and `good centre' subsamples, respectively.}
    \label{fig:lsrich}
\end{figure*}

\begin{figure*}
\includegraphics[width=\textwidth]{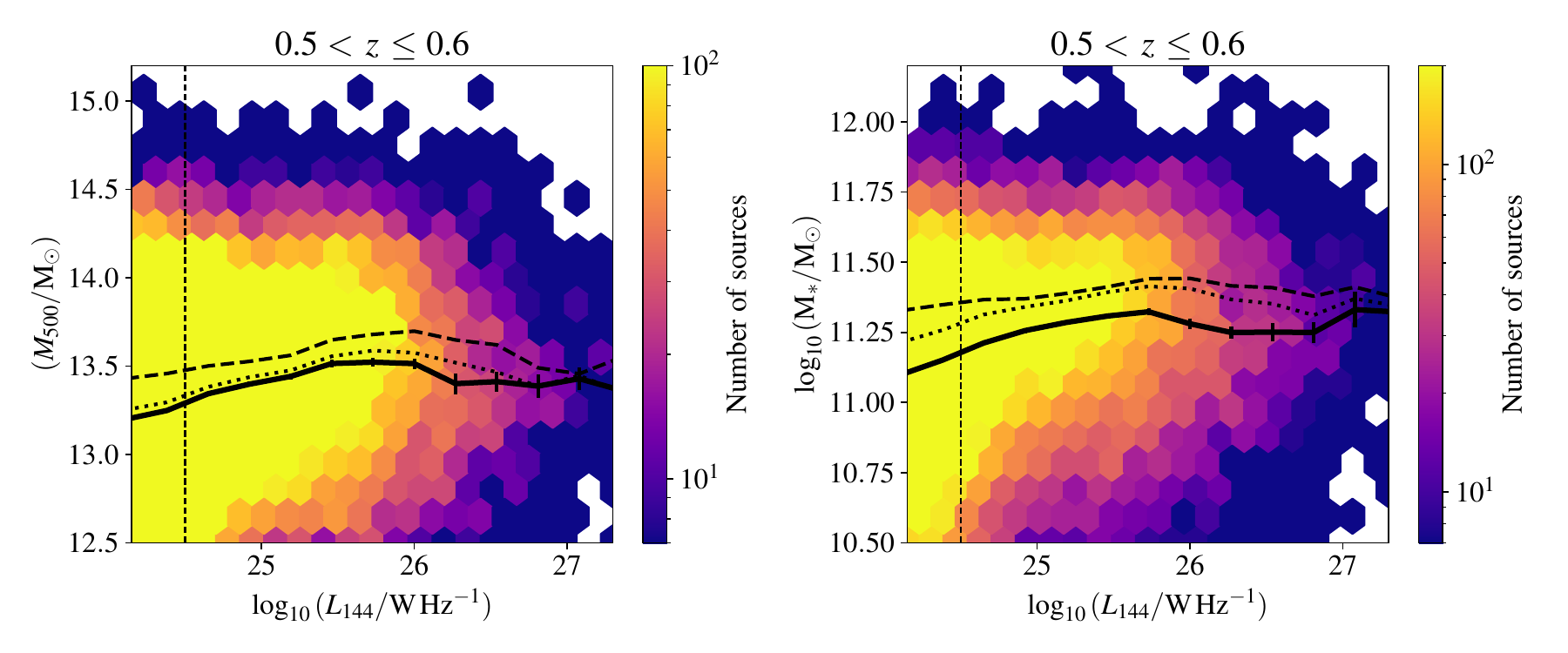}
\includegraphics[width=\textwidth]{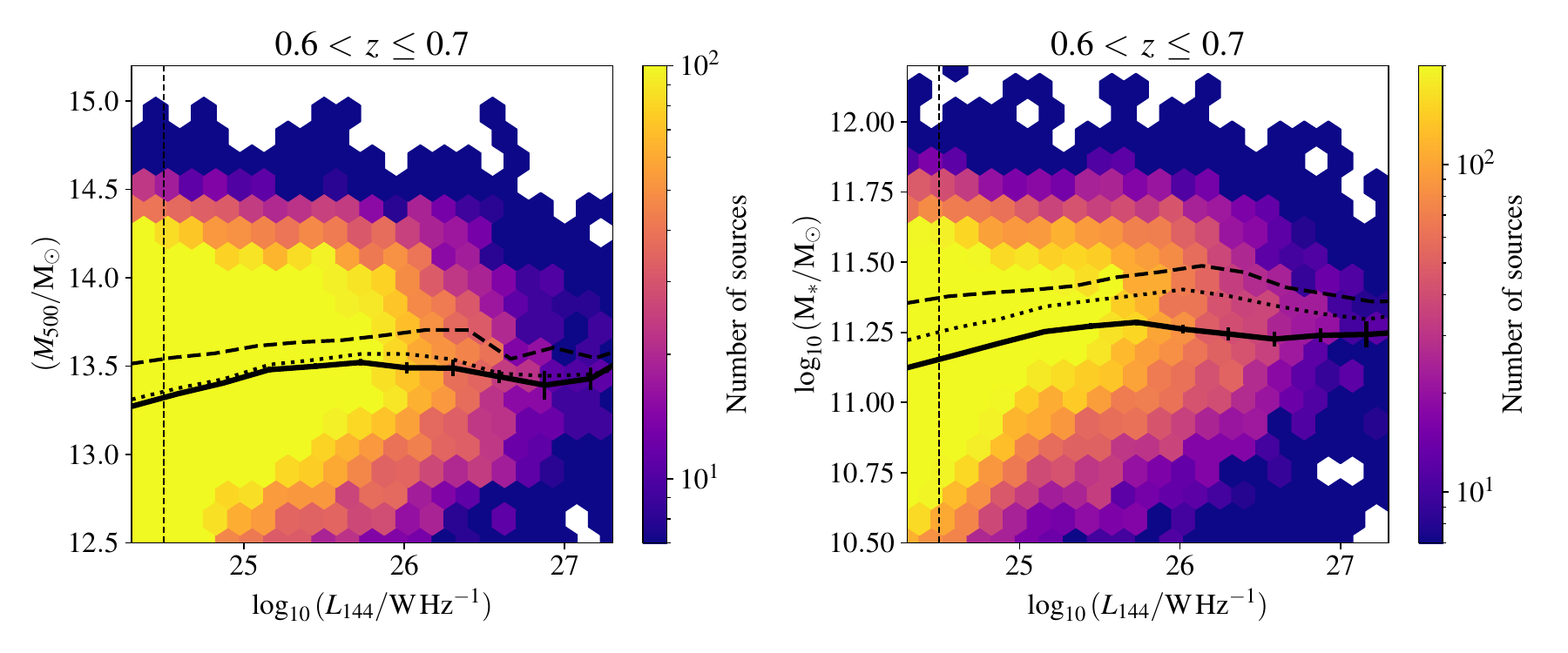}
\includegraphics[width=\textwidth]{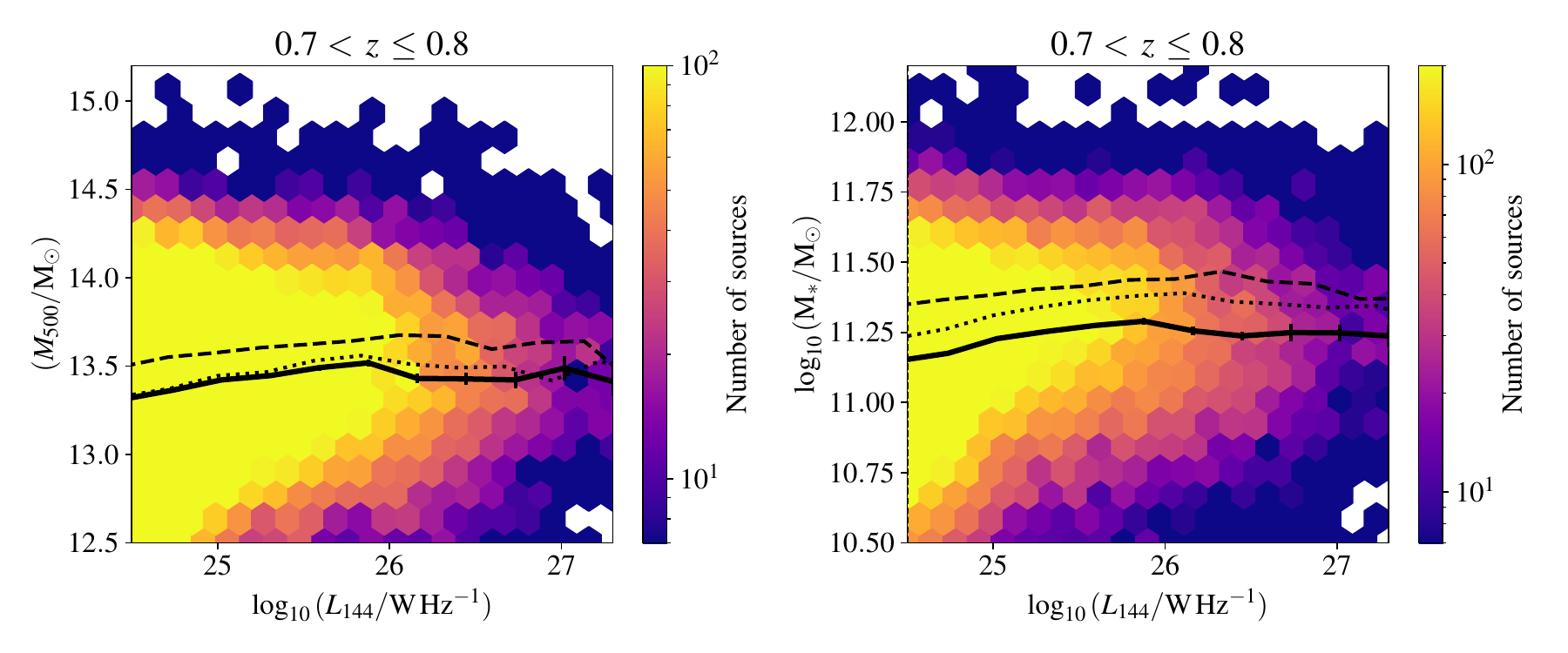}
    \caption{As for Figure~\ref{fig:lsrich}, but for $0.5 < z < 0.8$.}
    \label{fig:lsrich2}
\end{figure*}

Figures~\ref{fig:lsrich} and~\ref{fig:lsrich2} show the distributions of halo mass as a function of radio luminosity for a range of redshift slices between $0.2$ and $0.8$, together with the corresponding distributions of host-galaxy stellar mass. In each case, the median halo mass (or stellar mass) is plotted as a function of radio luminosity, and in each case we show only radio luminosity above the flux limit at the upper redshift bound. Median trends with redshift are also shown for the spectroscopic and `good centre' subsamples. The same trends are present in all three subsamples, with expected small systematic offsets in line with the slight differences in typical halo and stellar masses noted in previous sections.

%\begin{figure}
%    \includegraphics[width=\columnwidth]{mass_hist.pdf}
%   \caption{The distribution of inferred halo mass for the sample of RLAGN with $L_{\rm 144MHz} > 3 \times 10^{24}\,\text{W}\,\text{Hz}^{-1}$ and $0.2 < z \leq 0.8$.}
%    \label{fig:massdist}
%\end{figure}

The plots show that, despite a relatively narrow concentration in host-galaxy masses, radio galaxies of a given luminosity can be found in a very wide range of large-scale environments. There is a clear trend in median environmental richness with radio luminosity, which is most evident at redshifts $z < 0.6$ (the first four rows of the two Figures). There is a
similar trend in median stellar mass with radio luminosity (note that the error on the median is typically smaller than the linewidth). In the same redshift range, at around $L_{144} \sim 10^{26}\,\text{W}\,\text{Hz}^{-1}$ there is evidence for a downturn or flattening in these trends. This relation is flatter, but remains present, in the highest redshift bins. 

\begin{figure*}
\includegraphics[width=0.75\textwidth]{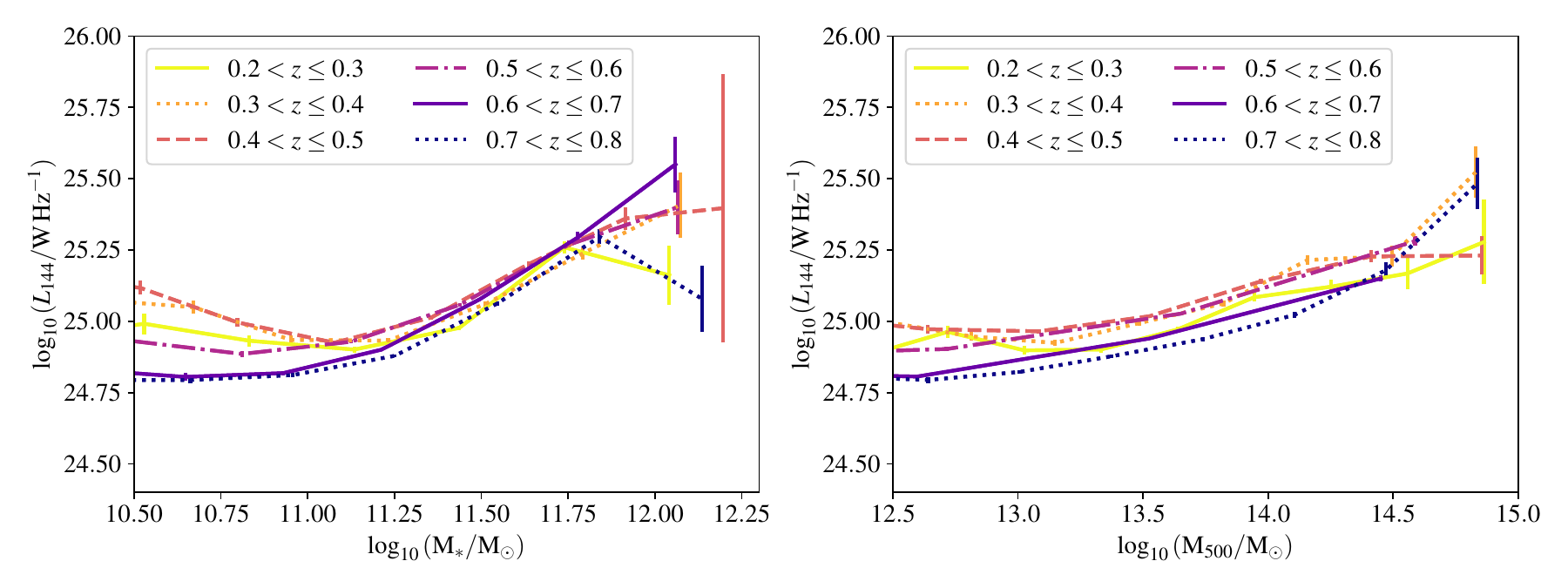}
\includegraphics[width=0.75\textwidth]{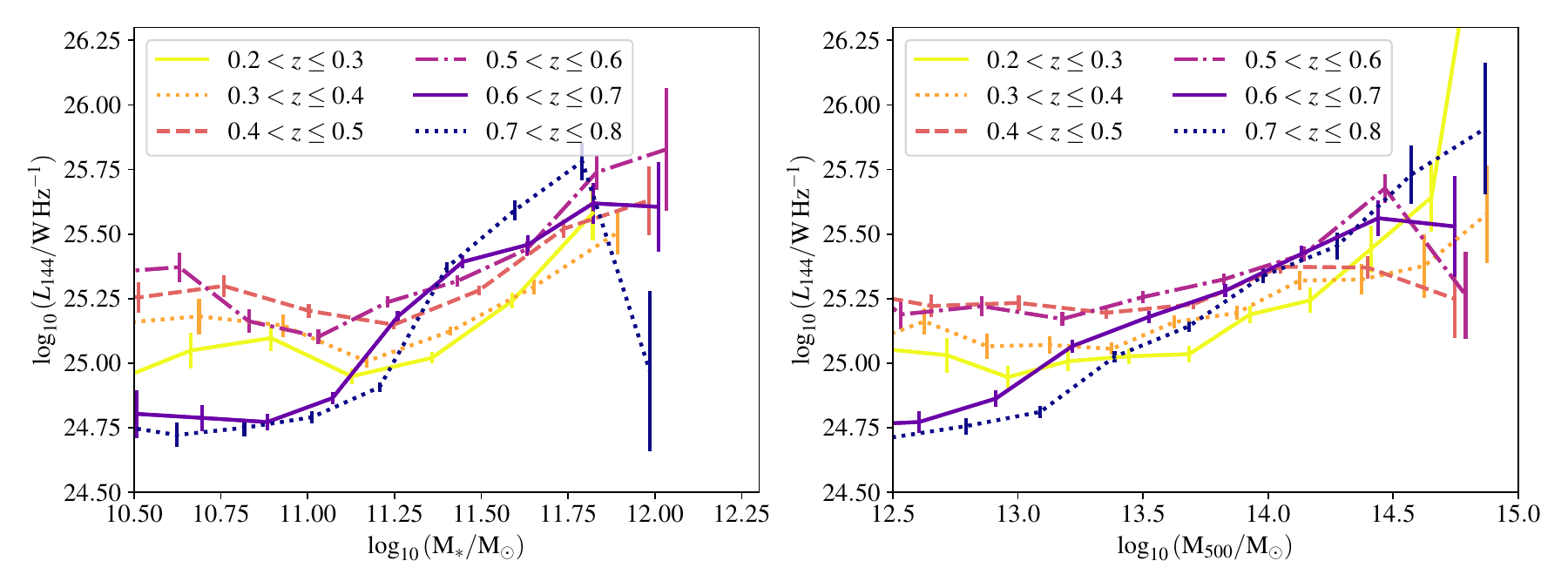}
\includegraphics[width=0.75\textwidth]{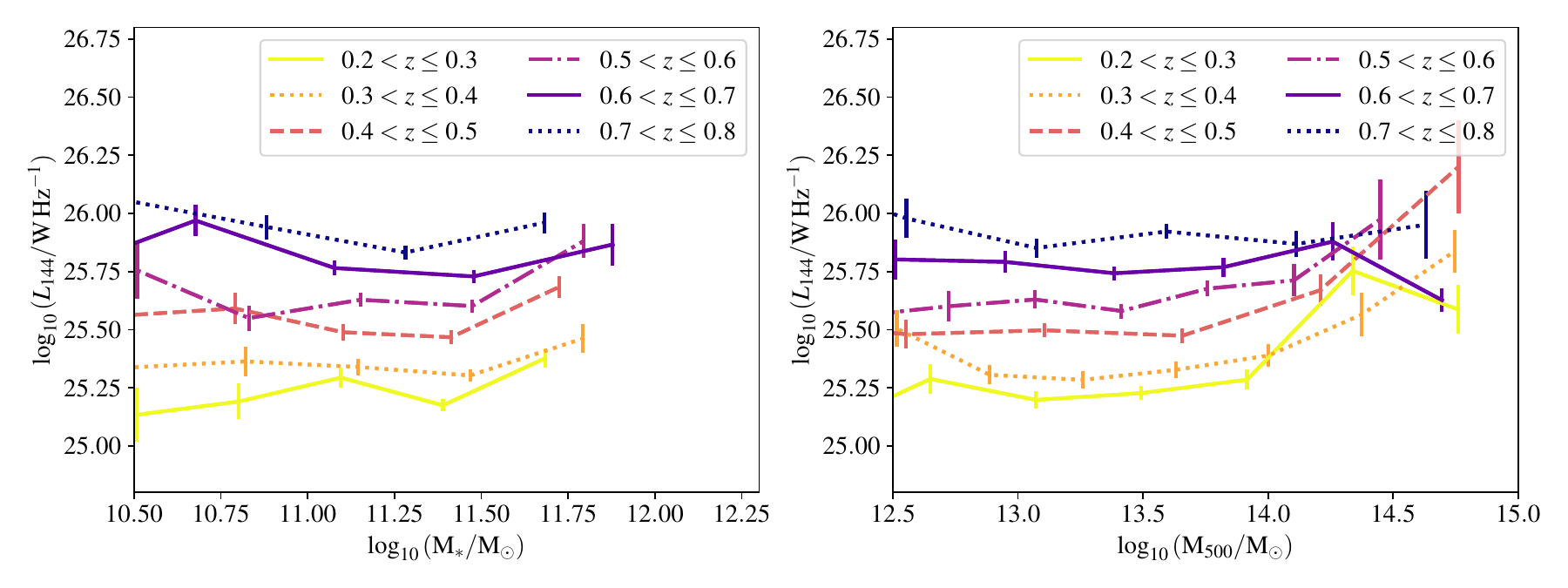}
    \caption{Median radio luminosity at fixed stellar mass (left) and halo mass (right) for the luminosity-complete RLAGN sample. From top to bottom results are plotted for the RLAGN sample with no size filter, for sources with largest linear size between 200 and 300 kpc, and for sizes above 700 kpc.}
    \label{fig:medltrends}
\end{figure*}

Unlike the median richness as a function of radio luminosity, the median radio luminosity for a fixed halo or stellar mass is affected by the potential for missing sources below the LoTSS flux and surface brightness limits. However, we can nevertheless look for trends in typical RLAGN radio luminosity as a function of host and environmental properties using the luminosity-complete redshift subsamples. The top panel of Figure~\ref{fig:medltrends} shows the median radio luminosity at fixed stellar mass and halo mass in redshift bins. It is evident that the typical radio luminosity increases substantially with both host galaxy and halo mass for all redshift bins. Lower panels show the same analysis for RLAGN in different size ranges, with the second row corresponding to typical ``mature'' radio galaxies with group/cluster scale radio structures, and the final row corresponding to giant radio galaxies. The trend in radio luminosity with host and environment mass is strongest for the mature radio galaxies, but disappears for the giant radio galaxies. We discuss the interpretation of these results in Section~\ref{sec:discussion}.

%Finally, we investigated whether there is any relationship between source size and environmental richness for our sample, but do not find conclusive evidence for any such relation.


\subsection{Cluster location of RLAGN}
\label{sec:loc}
So far in this analysis we have not taken into account the location of the RLAGN within its large-scale environment. As discussed in Section~\ref{sec:science}, around 50\% of our sample have good quality central positions ($\texttt{flag\_cen}>0$). For the remainder of systems, the offset of the LoTSS AGN from the group/cluster centre is not well determined.

We first considered only the subsample with $\texttt{flag\_cen}>0$. If we use a threshold of 100 kpc in projected physical offset of the LoTSS source from the BCG centre to separate the sample into central and satellite galaxies, we find a satellite fraction of $\sim 15$ per cent, broadly similar to that found in the recent analysis of \citet{petter24} for low and intermediate redshift radio galaxies from LoTSS. The choice of 100\,\text{kpc} as the separation threshold is intended to provide a conservative threshold for identifying a sample of centrally located RLAGN, accounting for significant uncertainty in the centres of the halo mass distributions. We note that decreasing the threshold to 50 kpc makes only a small difference, increasing the satellite fraction to 16.5 per cent. However, if we also include the systems with poorly defined centres, the inferred satellite fraction via this method is $\sim 50$ percent. While the central offset distances for the LoTSS AGN not in the good centre subsample are poorly determined, it is likely that a larger proportion of this subsample is not located at the densest point of their local environment. The true satellite fraction for our full sample is therefore poorly determined but is likely to lie between 15 and 50 per cent. Considering only the more reliably identified satellite subsample of the ``good centre'' sample, we find that only a very small proportion, $\sim 3$ per cent, are found in haloes where the BCG also hosts an RLAGN.

\begin{figure*}
    \includegraphics[width=0.9\textwidth]{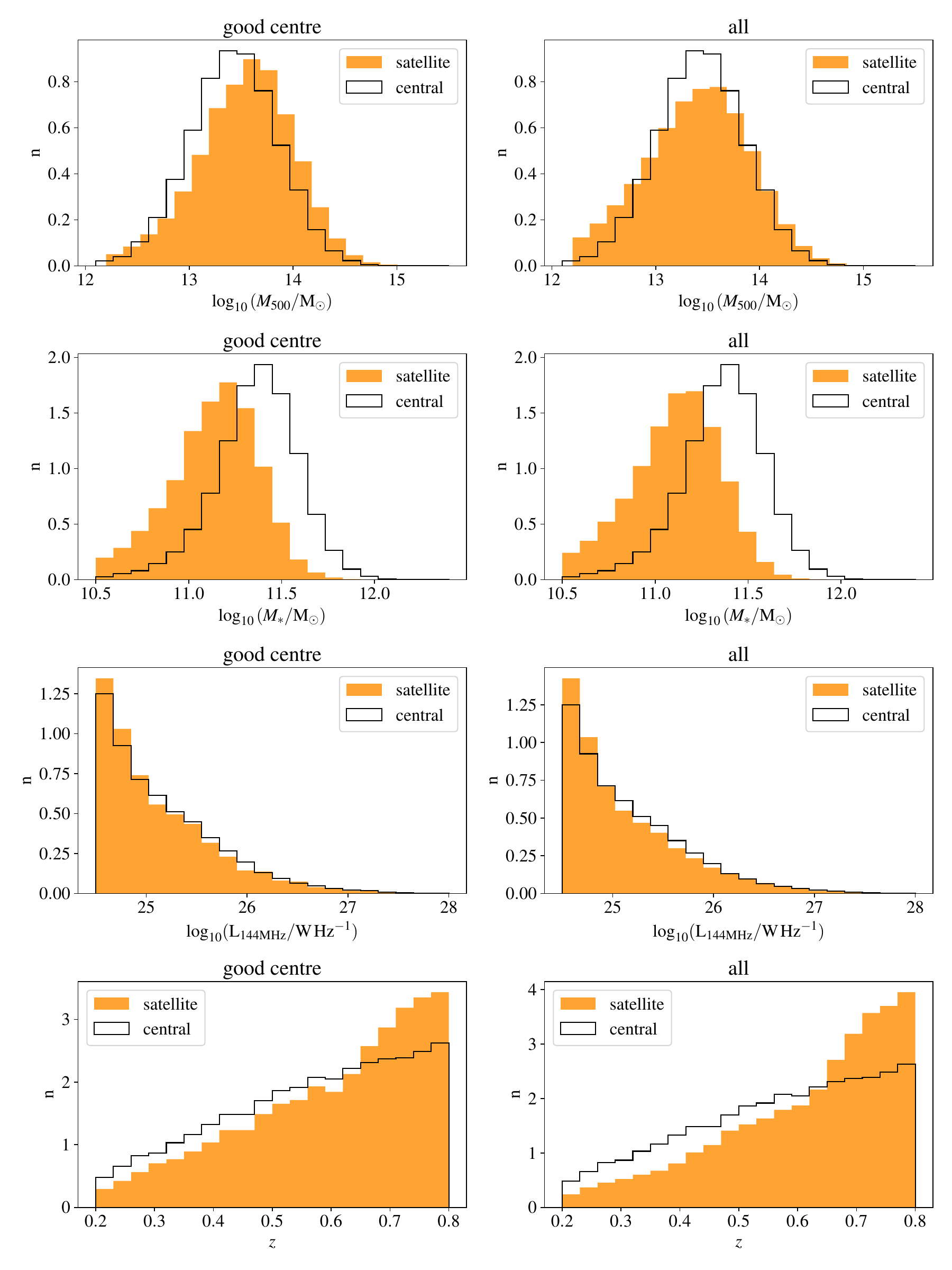}
    \caption{Probability density distributions of halo mass, stellar mass, redshift and radio luminosity for satellite and central systems of the luminosity-complete RLAGN sample. The left hand column shows the RLAGN with reliable group centres (${\texttt{flag\_cen}}>0$) while the right-hand panel shows the full sample.}
    \label{fig:centralsats}
\end{figure*}

Despite the uncertainty on the satellite fraction for the overall population, we considered it worthwhile to investigate the distribution of properties for the satellite and central populations. Figure~\ref{fig:centralsats} shows the distributions of halo mass, stellar mass, redshift and radio luminosity for the central and satellite subsamples, for both the systems with good centre and the full sample. The results presented here are not sensitive to reducing the threshold for satellite/central separation, e.g. to 50\,{\rm kpc}. The properties of the central subsample are unchanged between the two subsamples, but the distribution of halo mass shifts to slightly lower masses (a decrease of in median $M_{500}$ of 44 per cent) for the full sample. There are several possible reasons for this, including increasing uncertainty in the luminosity-weighted central position when there are fewer member galaxies, and the likelihood that some of these environments correspond to filaments with no distinct centre.

For the sample with reliable centres, the median halo mass is 32 per cent higher for satellites compared to centrals, whereas if the full sample is considered the result changes so that the median satellite has a halo mass 10 per cent {\it lower} than for the central-hosted galaxies. The result for the full sample is likely to be affected by significantly lower reliability in separating satellites and centrals. We therefore cannot draw a strong conclusion about the relative large-scale environmental properties of central and satellite-hosted RLAGN, but the result for the more reliable subsample is consistent with expectations given a larger number of potential satellite hosts of sufficient mass in richer environments.

We find a strong difference in the stellar mass distributions for the satellite and central galaxies, with satellite RLAGN hosts having significantly lower typical stellar mass. This conclusion is not affected when the subsample with less reliable centres is included. The median stellar masses for the satellite population are within 7 per cent for the two subsamples, with the central host masses being 71 per cent and 84 per cent higher than the satellites for the good centre and full samples, respectively.

There is little difference in the radio luminosity distributions for the central and satellite hosts. This may reflect the luminosity cut we have applied, which excludes lower luminosity RLAGN. The redshift distributions of the subsamples are different, with a higher proportion of RLAGN classified as satellites at high redshift. This may reflect a decrease in the accuracy of separating satellite and central galaxies in the more distant systems.

The results shown in Figure~\ref{fig:centralsats} are in line with expectations, and will enable the behaviour of satellite-hosted RLAGN to be accounted for in feedback investigations with this sample. There is scope to examine the satellite and central subsamples of this catalogue further in future work to investigate differences in their life cycles.

\section{Discussion}
\label{sec:discussion}

In the previous sections we have constructed and examined the largest sample of group and cluster environments of extragalactic radio sources to date, focusing on a subsample of RLAGN in the range $0.2 < z \leq 0.8$. In the sections that follow, we place our results in the context of previous studies, and consider their implications for radio-loud AGN physics and galaxy feedback.

\subsection{Environmental richness, radio luminosity and jet evolution}
\label{sec:discrich}
In Section~\ref{sec:envagn} we noted that the typical halo mass of LoTSS RLAGN at $z<1$ is $M_{500} \sim 2\,$-$\,3 \times 10^{13}\,\text{M}_{\odot}$ (depending on the exact redshift range considered), in broad agreement with previous studies demonstrating that radio-loud AGN across a range of redshifts are preferentially found in galaxy groups \citep[e.g.][]{best04, magliocchetti04, hickox09,mandelbaum09, ineson13,ineson15,ching17, magliocchetti18,petter24}.

We find that radio-loud AGN of the same luminosity can occupy environments spanning two orders of magnitude in halo mass, or alternatively that environments of a particular mass can host radio-loud AGN spanning four or more orders of magnitude in radio luminosity. Broadly then, we must conclude that radio luminosity and group/cluster environment are not tightly linked. We do, however, find that -- most evidently at $z < 0.6$ -- the median environmental richness increases gently with radio luminosity up to a luminosity of $L_{\rm 144MHz} \sim 10^{26}\,\text{W}\,\text{Hz}^{-1}$ before flattening or turning over. The trends in source properties with environment are consistent with previous results from X-ray studies based on much smaller samples. \citet{ineson15} found a relationship between radio luminosity and X-ray luminosity for the low-excitation subsample of their radio-selected sample at two redshifts. \citet{pasini20,pasini22} also found evidence for a relationship between BCG radio luminosity and group X-ray luminosity for two X-ray-selected samples of groups, while \citet{hogan15} also found evidence for an X-ray-dependent upper envelope of radio luminosity for a large sample of BCGs. Our results are also consistent with the recent work of \citet{pan26}, who found that FRI radio galaxies in LoTSS DR2 (which dominate at lower luminosities) show an increasing trend in cluster match fraction with luminosity, while FRIIs (which dominate at higher luminosities) have a lower cluster match fraction than FRIs.

From the results shown in Figures~\ref{fig:lsrich} and \ref{fig:lsrich2} it is not obvious whether the relationship of radio luminosity with environmental richness or with host-galaxy stellar mass should be considered more fundamental. A primary relation with host-galaxy stellar mass could result from an underlying relation between jet power and black-hole mass; however, \citet{sabater19} find that stellar mass is a stronger driver of RLAGN activity than black-hole mass in the local Universe and argue that this may be driven by the fuelling available from the larger-scale environment. 

\begin{figure}
    \includegraphics[width=\columnwidth]{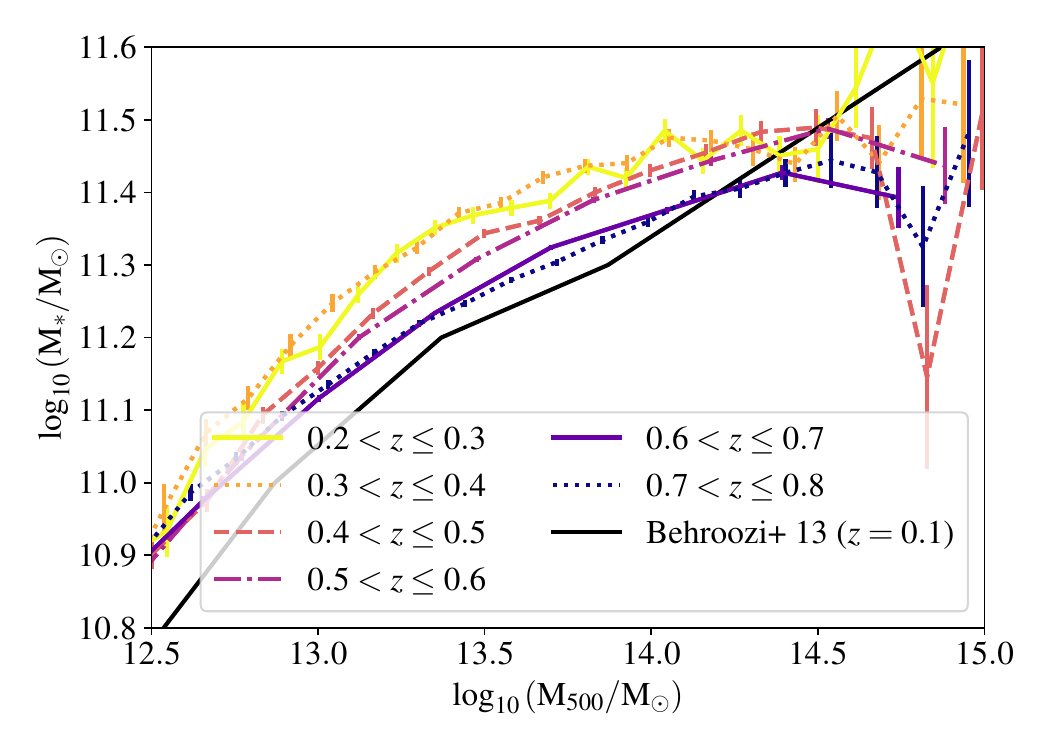}
    \caption{Median stellar mass in bins of $M_{500}$, for a series of redshift slices of the luminosity-complete RLAGN sample. Black solid line shows the mean $z=0.1$ relation from \citet{behroozi13}.}
    \label{fig:mstarmenv}
\end{figure}

We considered whether the relationship between the slopes of the large-scale environment and galaxy mass trends seen in Figure~\ref{fig:lsrich} are consistent with the known stellar-mass--halo-mass relation. Taking the $0.2 < z \leq 0.3$ redshift slice as an example, the median inferred halo mass increases by a factor of $\sim 2.5$ in the luminosity range $24 < \log_{10}{(L_{\rm 144MHz})} < 26$, while the median host-galaxy stellar mass increases by only $\sim 40$ per cent. However, as the stellar-mass--halo-mass relation for galaxies is shallow in the group/cluster regime \citep[e.g.][]{behroozi13}, this steeper relation with halo mass compared to host-galaxy stellar mass would be expected if the RLAGN host population is dominated by typical brightest group or cluster galaxies. Figure~\ref{fig:mstarmenv} shows the relation between median $M_{*}$ and $M_{500}$ for our subsample. The shallow observed slope of $\alpha = 0.25\pm0.1$, where $M_{*} \propto M_{500}^{\alpha}$, is in reasonable agreement with theoretical predictions at low redshift \citep[e.g.][]{behroozi13} (shown as the solid line in Figure~\ref{fig:mstarmenv}), but the typical stellar mass is systematically higher at all redshifts than the typical stellar mass of galaxies in haloes, except at the highest halo masses. This is not surprising given the known preference for RLAGN to have high stellar mass and be hosted by BCGs.

\begin{figure*}
\includegraphics[width=0.4\textwidth]{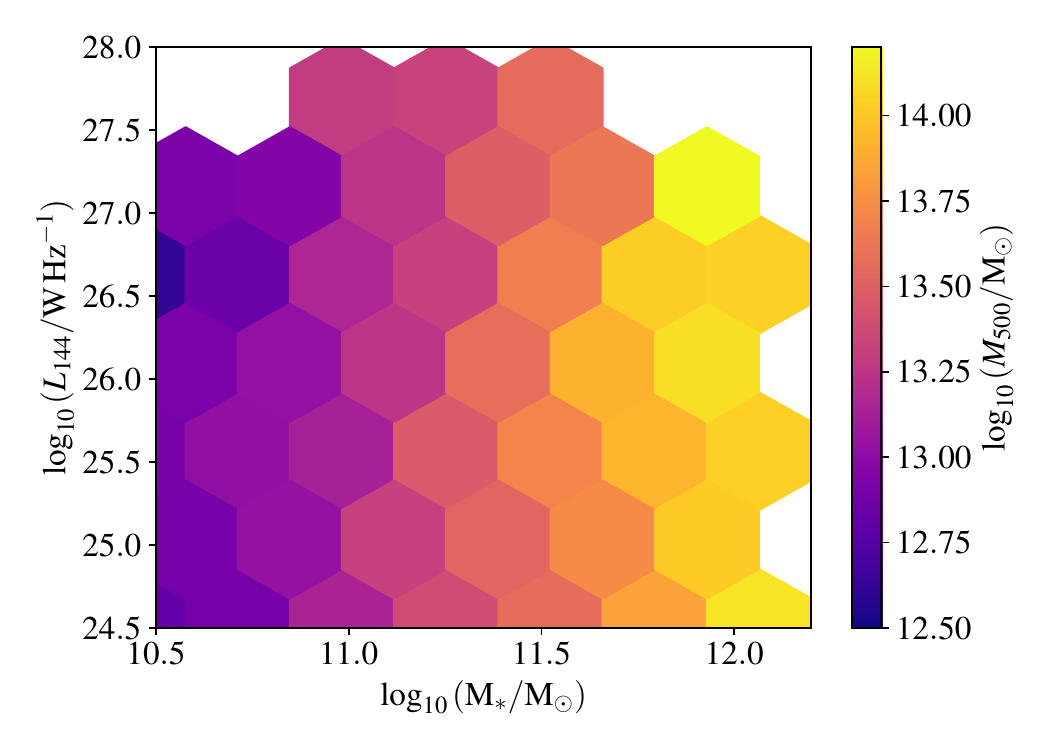}
\includegraphics[width=0.4\textwidth]{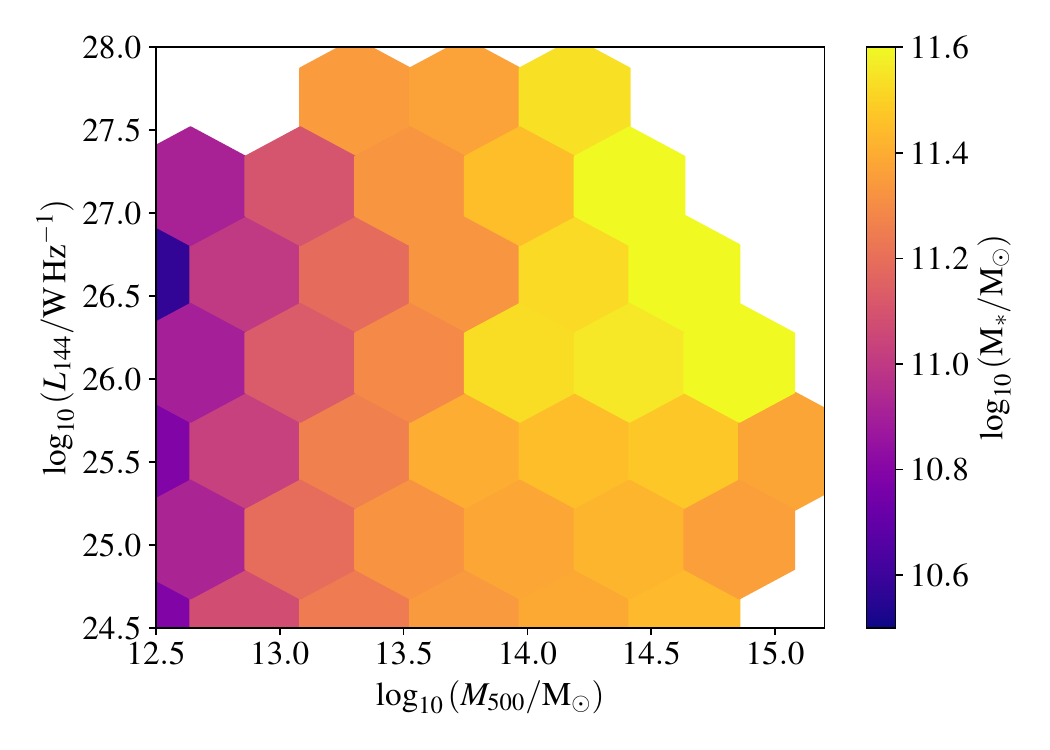}
    \caption{Median halo mass in bins of stellar mass vs radio luminosity, with median radio luminosity overplotted, coloured by $M_{500}$ (left), and median stellar mass in bins of halo mass vs radio luminosity, with median radio luminosity overplotted, coloured by $M_{*}$ (right), for the single redshift bin of the luminosity-complete RLAGN sample with $0.4 < z < 0.5$. Each coloured bin contains a minimum of three sources.} %From top to bottom results are plotted {for the full luminosity-complete RLAGN sample}, for sources with largest linear size above 100 kpc, for size between 200 and 300 kpc, and for sizes above 700 kpc. Solid, dashed and dotted lines correspond to the full, spectroscopic and ``good centre'' subsamples, respectively.}
    \label{fig:mlenvs}
\end{figure*}

We next explored whether stellar mass is related to radio luminosity for systems of fixed halo mass, and whether halo mass is related to radio luminosity for systems of fixed stellar mass. Figure~\ref{fig:mlenvs} shows the results for a single redshift slice in the middle of the redshift range. If halo mass had a significant influence on radio luminosity for systems of the same stellar mass we would expect to see a vertical colour gradient in the left-hand panel. This is not present: in general halo mass increases systematically from left to right, following the stellar mass. The right-hand panel also shows a horizontal gradient, indicating that for a fixed radio luminosity, the typical host-galaxy stellar mass increases with halo mass. However, above the median halo mass, there is also evidence of a vertical gradient, hinting at presence of a relation with stellar mass at fixed halo mass. At low and intermediate halo masses this effect is less evident. 

Further work is needed to disentangle the contributing roles of host-galaxy and halo mass to the resulting radio properties. Our results demonstrate that RLAGN of a given luminosity can be found in a wide range of large-scale environments, with the stellar mass of the host galaxy playing a stronger role than halo mass in determining radio luminosity.

\subsection{Is the canonical FR break luminosity significant for the relation between radio luminosity/power and environment?}

One feature of Figure~\ref{fig:lsrich} is worth further exploration: the apparent decoupling of environment (both median halo mass and stellar mass) with radio luminosity above $L_{\rm 144MHz} \sim 10^{26}\,\text{W}\,\text{Hz}^{-1}$, which occurs at around the canonical Fanaroff-Riley break luminosity \citep{fanaroff74}. We discuss this result and its interpretation in the following Section.

The three redshift subsamples below $z<0.5$ whose environmental trends with radio luminosity are shown in Fig.~\ref{fig:lsrich} together comprise a very large sample of $\sim 96,000$ RLAGN and environments in a fairly well studied redshift range. The well-constrained positive trends in both halo mass and host-galaxy stellar mass with radio luminosity in Figure~\ref{fig:lsrich} therefore demonstrate that the typical environment of RLAGN in the traditional FRI luminosity range is linked to radio luminosity, as discussed above. This behaviour is also present above $z<0.5$ (Figure~\ref{fig:lsrich2}), but the higher luminosity completeness limits for the higher redshift bins mean that only part of the luminosity range where this correlation is present at lower redshift can be examined.

Previous studies have suggested the possibility of a difference in the large-scale environments of Fanaroff-Riley class I (FRI) or II (FRII) RLAGN \cite[e.g.][]{croston19, hardcastle20,magliocchetti22,pan26}, in the sense observed in our sample. It is therefore particularly intriguing that Figure~\ref{fig:lsrich} suggests a disruption of the radio-luminosity/environment trend at around the canonical FR break luminosity. 

\begin{table}
    \begin{tabular}{l|c|c|cc}
    \hline
    Redshift&Quantity&$L_{144}$ range&$\rho$&$p$\\
    \hline
    0.2 - 0.3&$M_{*}$&$< 10^{26}$&0.988&$<0.001$\\
    0.2 - 0.3&$M_{*}$&$> 10^{26}$&0.400&0.6\\
    0.2 - 0.3&$M_{500}$&$< 10^{26}$&1.00&$<0.001$\\
    0.2 - 0.3&$M_{500}$&$> 10^{26}$&-0.800&0.2\\
    0.3 - 0.4&$M_{*}$&$< 10^{26}$&0.984&$<0.001$\\
    0.3 - 0.4&$M_{*}$&$> 10^{26}$&-0.700&0.188\\
    0.3 - 0.4&$M_{500}$&$< 10^{26}$&0.933&$<0.001$\\
    0.3 - 0.4&$M_{500}$&$> 10^{26}$&0.200&0.747\\
    0.4 - 0.5&$M_{*}$&$< 10^{26}$&1.00&$<0.001$\\
    0.4 - 0.5&$M_{*}$&$> 10^{26}$&0.086&0.872\\
    0.4 - 0.5&$M_{500}$&$< 10^{26}$&0.893&0.0068\\
    0.4 - 0.5&$M_{500}$&$> 10^{26}$&0.771&0.0724\\
    0.5 - 0.6&$M_{*}$&$< 10^{26}$&1.00&$<0.001$\\
    0.5 - 0.6&$M_{*}$&$> 10^{26}$&-0.600&0.208\\
    0.5 - 0.6&$M_{500}$&$< 10^{26}$&1.00&$<0.001$\\
    0.5 - 0.6&$M_{500}$&$> 10^{26}$&0.543&0.266\\
    0.6 - 0.7&$M_{*}$&$< 10^{26}$&1.00&$<0.001$\\
    0.6 - 0.7&$M_{*}$&$> 10^{26}$&0.548&0.16\\
    0.6 - 0.7&$M_{500}$&$< 10^{26}$&1.00&$<0.001$\\
    0.6 - 0.7&$M_{500}$&$> 10^{26}$&0.500&0.207\\
    0.7 - 0.8&$M_{*}$&$< 10^{26}$&1.00&$<0.001$\\
    0.7 - 0.8&$M_{*}$&$> 10^{26}$&0.643&0.0856\\
    0.7 - 0.8&$M_{500}$&$< 10^{26}$&1.00&$<0.001$\\
    0.7 - 0.8&$M_{500}$&$> 10^{26}$&0.595&0.12\\
    \hline
    \end{tabular}
    \caption{Results of Spearman rank tests for luminosity--environment relations above and below $L_{144} = 10^{26}\,\text{W}\,\text{Hz}^{-1}$.}
    \label{tab:spearman}
\end{table}

To confirm the robustness of this conclusion, we carried out a Spearman rank correlation test for the median quantities plotted on the two axes of each pair of plots in Figures~\ref{fig:lsrich} and \ref{fig:lsrich2}, above and below $L_{144} = 10^{26}\,\text{W}\,\text{Hz}^{-1}$. The corresponding values of Spearman $\rho$ and probability, $p$, of obtaining this value in the absence of an underlying correlation are shown in Table~\ref{tab:spearman}. For all of the relations in the range $L_{144} < 10^{26}\,\text{W}\,\text{Hz}^{-1}$ the null hypothesis probability of no correlation can be ruled out at $>99.9$ per cent confidence range, with the exception of the $M_{500}$ relation for $0.4 <z < 0.5$, where the confidence level is $>99.3$ per cent. In contrast, for the upper luminosity range there is either no evidence of a significant correlation, or there is weak evidence (at $\sim 80$ per cent confidence or lower) for an anti-correlation.

One explanation for why the luminosity trend appears to stop at around the FR break luminosity could be related to jet evolution, with FRIIs requiring less rich environments to avoid jet disruption and remain collimated to large distances, although we note the presence of a substantial population of FRII morphology sources at lower radio luminosity \citep{mingo19,barkus26}. Another contributing factor could be the impact of differing particle content on the relation between jet power and radio luminosity \citep[e.g.][]{croston18}. If more luminous and/or FRII radio galaxies have lower proton/ion content, then their jet powers may be similar to lower luminosity FRIs that are transporting proportionally more kinetic energy. If the relation between environmental richness (or host-galaxy mass) and radio luminosity is driven by an underlying relation with jet power, then differing particle content at high luminosities could lead to a flattening in the relation with radio luminosity.

\begin{figure*}
    \includegraphics[width=\textwidth]{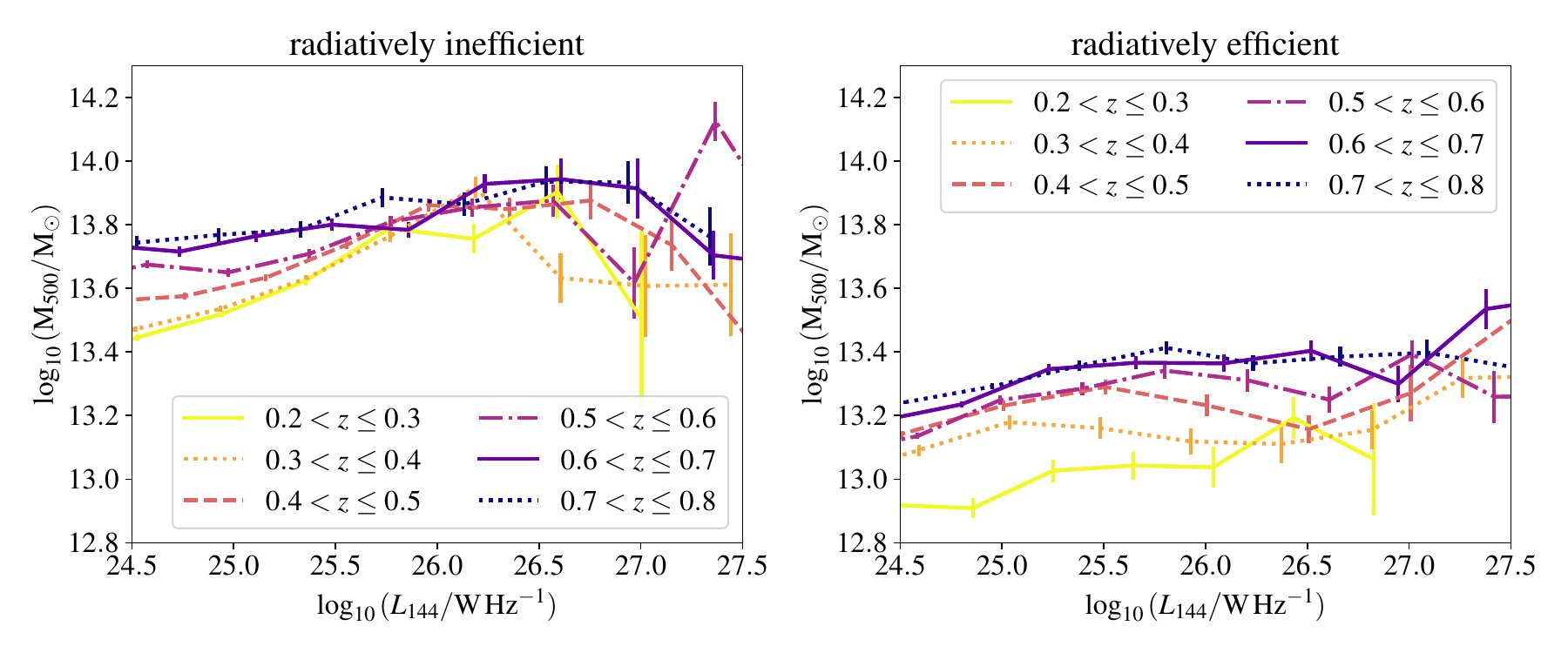}
    \includegraphics[width=\textwidth]{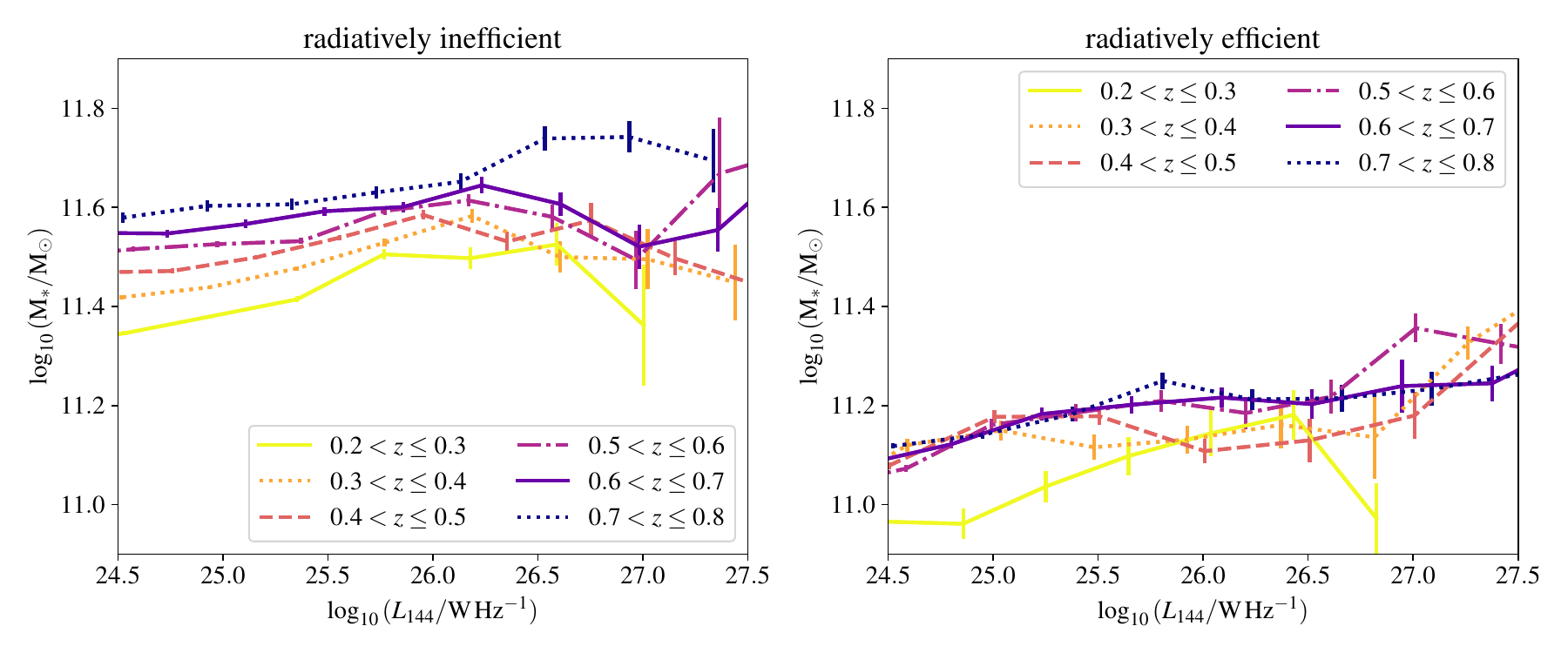}
    \caption{Halo mass and stellar mass as a function of radio luminosity for the radiatively inefficient (left) and efficient (right) accretion mode subsamples of the luminosity-complete RLAGN sample. }
    \label{fig:lergherg2}
\end{figure*}

A further possible explanation is related to the higher proportion of radiatively efficient AGN at high luminosities \citep[e.g.][]{hardcastle25}, which typically have lower mass hosts and may be fuelled in a more stochastic way in which jet output is less tightly linked to environment on galaxy or group/cluster scale \citep[e.g.][]{ineson15,hardcastle20}. We used the classifications of \citet{hardcastle25} to test whether the turnover in typical halo mass with luminosity could be related to accretion mode. Figure~\ref{fig:lergherg2} shows that there is a large systematic difference in the typical halo mass as well as the known difference in typical stellar mass for populations of the same radio luminosity at the same redshift in this sample \citep{hardcastle25}, with radiatively efficient (RE) RLAGN typically occupying substantially lower mass host galaxies (by around 0.3 -- 0.6 dex) and halos at all redshifts (by around 0.4 -- 0.8 dex). Interestingly, we find that the flattening/turnover in halo mass at high luminosities is present for the radiatively inefficient (RI) subsamples for most redshift ranges, but is less clear for the RE sources. The fact that the decoupling of radio luminosity from environment at high luminosities is present in the RI systems appears to favour an explanation linked to jet physics rather than accretion mode. 

\subsection{Implications for radio-galaxy physics and jet power}

As noted in the previous Section, we find that RLAGN of similar radio luminosities can occur in a very wide range of environments. 
Although we identify a relation between radio luminosity and both group/cluster environment and stellar mass, the wide variation in radio properties produced from similar environmental conditions (on both host-galaxy and group/cluster scales) strongly suggest that additional factors must be relevant for jet powering. We return to the relation between radio luminosity and jet power later, but assuming that radio luminosity is a rough proxy for jet power, then one possibility could be that substantial differences in fuelling occur across the population for galaxies of similar stellar and halo mass, resulting in a wide range of jet powers and luminosities. However, our sample is dominated by low accretion rate (radiatively inefficient) AGN over the relevant luminosity ranges, and so it is not clear if this explanation can account for the wide range of luminosities. It is therefore likely that other factors, such as black-hole spin \cite[e.g.][]{mcnamara11,hardcastle20} and/or localised differences in magnetic flux close to the black hole, contribute to producing this range in jet output, for what appear to be similar local environmental conditions (see also \citealt{yue26} for a discussion in the context of quasar environments at higher redshift).

If low-frequency radio luminosity were a good proxy for time-averaged jet power, then our results would also suggest that -- at least in the redshift range $0.2 < z \leq 0.8$ -- the amount of power being transferred from radio galaxies to their group/cluster environments is {\it not}, in general, well matched to the cooling losses from that environment, despite the success of global comparisons between RLAGN heating and group/cluster cooling rates \citep{hardcastle19,kondapally23}. An obvious explanation is that, although global environmental measures such as halo mass or bolometric X-ray luminosity are useful for assessing AGN cosmic heating, the group and cluster population are heterogeneous, and the cooling rates in the central regions of systems that are dynamically less relaxed are much lower than for relaxed halos. The sample we have constructed will be used as a starting point for further detailed investigations of the relationship between jet activity and group/cluster evolutionary state (e.g. Pierce et al in prep.).

We also know that there are many factors affecting the translation between (lifetime-averaged) jet power and radio luminosity both for individual sources and for particular subgroups \citep[e.g.][]{hardcastle19}. The LoTSS low-frequency selection means that the sample will include remnant sources whose jet is no longer active, and whose luminosity may therefore be declining; however, remnants are thought to make up only $10-15$ per cent of the overall population \citep[e.g.][]{mahatma18,jurlin21}. Another important factor is the ratio of non-radiating to synchrotron-emitting particles, which is likely to have a strong environmental dependence because of the role of jet disruption and entrainment \citep[e.g.][]{bicknell95,laing02,croston14}. Part of the solution to the possible mismatch (from the perspective of AGN feedback models) between jet output and environmental richness may therefore be that factors such as variation in particle content (or radio-lobe internal conditions more generally) and/or radiative loss effects could be correlated with environment in a way that masks some underlying coupling between jet output and group/cluster properties. We intend to explore further the variation in inferred particle content for the present sample in future work.

\section{Conclusions}
\label{sec:conclusions}
We have constructed the largest catalogue to date of environmental properties for extragalactic radio sources, comprising environmental estimates for over a million radio sources at $z<1$ from LoTSS DR2, including $383,802$ radio-loud AGN. We have used the new catalogue to investigate in detail the properties of the RLAGN population in the redshift range $0.2 < z < 0.8$ with radio luminosities of $L_{\rm 144 MHz} > 3 \times 10^{24}\,\text{W}\,\text{Hz}^{-1}$ (111,505 objects), exploring carefully the redshift dependence of identified trends between environment and radio properties.

Our main conclusions are:
\begin{itemize}
\item Moderate to high-luminosity RLAGN ($L_{\rm 144MHz} > 3 \times 10^{24}\,\text{W}\,\text{Hz}^{-1}$) occupy environments that span a very wide range of environmental richness, from poor groups to rich clusters. 
\item The median environment for a RLAGN at $z<1$ is a galaxy group with halo mass of $M_{500} \sim 3 \times 10^{13}\,\text{M}_{\odot}$.  
\item Over a range of redshift slices, the median environmental richness and host-galaxy stellar mass increase with radio luminosity up to around the canonical Fanaroff-Riley break luminosity, with a subsequent decoupling at the highest luminosities.
\item A trend is also present at fixed redshift between median radio luminosity and both host-galaxy stellar mass and large-scale environment. This trend is particularly strong for extended (mature) radio galaxies of matched physical size, but absent in this sample for giant radio galaxies.
\item We find no evidence that halo mass influences typical RLAGN radio luminosity at fixed stellar mass. In richer group/cluster environments, stellar mass appears linked to radio luminosity at fixed halo mass, but this connection is more complex in poorer environments. 
\item The environments of radiatively efficient (high-excitation) radio galaxies are systematically poorer than those of radiatively inefficient (low-excitation) radio galaxies at all redshifts examined, as expected given their different host-galaxy properties, and consistent with earlier work.
\item The decoupling of environmental richness from radio luminosity above the canonical FR break luminosity does not appear to be linked to accretion mode, and may instead relate to differences in jet physics and the relation between radio luminosity and jet power at high luminosity.
\item Despite the presence of trends in median radio properties with environment and host-galaxy mass, a wide range of environmental conditions can produce sources of a given radio luminosity, which points to a role for black-hole spin as well as mass in determining jet properties. 
\end{itemize}

We anticipate that the new catalogue will be of use for a wide range of studies, including ongoing investigations into extreme sources, and comparisons with morphology and accretion properties. It will provide a firm baseline for environmental and jet feedback investigations at higher redshift and for exploring wider questions in galaxy evolution. We emphasise, however, that it serves primarily as a resource for statistical investigations of the properties of subpopulations and samples of interests; for individual objects halo mass estimates based on optical richness should be used with caution, particularly at the low-mass end. As new spectroscopic redshift datasets become available we aim to expand and improve the catalogue for lower-mass host galaxies and higher redshift systems. In future, {\it Euclid} galaxy redshift catalogues offer excellent prospects of extending this work at higher redshifts.

\section*{Acknowledgements}

JHC acknowledges the support of UK Research \& Innovation (UKRI) Science and Technology Facilities Council (STFC) under grants [ST/T000295/1] and [ST/X001164/1]. MJH thanks the UK STFC for support [ST/V000624/1, ST/Y001249/1]. KJD acknowledges support from the STFC through an Ernest Rutherford Fellowship (grant number ST/W003120/1). The authors would like to thank Judith Ineson and Yifei Gong for helpful comments on the manuscript and an intermediate version of the catalogue, and the referee for feedback that has substantially improved the paper.

LOFAR \citep{vanhaarlem13} is the Low Frequency Array designed and constructed by
ASTRON. It has observing, data processing, and data storage facilities in several countries,
which are owned by various parties (each with their own funding sources), and that are
collectively operated by the ILT foundation under a joint scientific policy. The ILT resources
have benefited from the following recent major funding sources: CNRS-INSU, Observatoire de
Paris and Université d'Orléans, France; BMBF, MIWF-NRW, MPG, Germany; Science
Foundation Ireland (SFI), Department of Business, Enterprise and Innovation (DBEI), Ireland;
NWO, The Netherlands; The Science and Technology Facilities Council, UK; Ministry of
Science and Higher Education, Poland; The Istituto Nazionale di Astrofisica (INAF), Italy.
This research made use of the Dutch national e-infrastructure with support of the SURF
Cooperative (e-infra 180169) and the LOFAR e-infra group. The Jülich LOFAR Long Term
Archive and the German LOFAR network are both coordinated and operated by the Jülich
Supercomputing Centre (JSC), and computing resources on the supercomputer JUWELS at JSC
were provided by the Gauss Centre for Supercomputing e.V. (grant CHTB00) through the John
von Neumann Institute for Computing (NIC).

This research made use of the University of Hertfordshire high-performance computing facility
and the LOFAR-UK computing facility located at the University of Hertfordshire and supported
by STFC [ST/P000096/1], and of the Italian LOFAR IT computing infrastructure supported and
operated by INAF, and by the Physics Department of Turin university (under an agreement with
Consorzio Interuniversitario per la Fisica Spaziale) at the C3S Supercomputing Centre, Italy.

This work made use of Astropy:\footnote{http://www.astropy.org} a community-developed core Python package and an ecosystem of tools and resources for astronomy \citep{astropy:2013, astropy:2018, astropy:2022}.

The Legacy Surveys consist of three individual and complementary projects: the Dark Energy Camera Legacy Survey (DECaLS; Proposal ID \#2014B-0404; PIs: David Schlegel and Arjun Dey), the Beijing-Arizona Sky Survey (BASS; NOAO Prop. ID \#2015A-0801; PIs: Zhou Xu and Xiaohui Fan), and the Mayall z-band Legacy Survey (MzLS; Prop. ID \#2016A-0453; PI: Arjun Dey). DECaLS, BASS and MzLS together include data obtained, respectively, at the Blanco telescope, Cerro Tololo Inter-American Observatory, NSF’s NOIRLab; the Bok telescope, Steward Observatory, University of Arizona; and the Mayall telescope, Kitt Peak National Observatory, NOIRLab. Pipeline processing and analyses of the data were supported by NOIRLab and the Lawrence Berkeley National Laboratory (LBNL). The Legacy Surveys project is honored to be permitted to conduct astronomical research on Iolkam Du’ag (Kitt Peak), a mountain with particular significance to the Tohono O’odham Nation.

NOIRLab is operated by the Association of Universities for Research in Astronomy (AURA) under a cooperative agreement with the National Science Foundation. LBNL is managed by the Regents of the University of California under contract to the U.S. Department of Energy.

This project used data obtained with the Dark Energy Camera (DECam), which was constructed by the Dark Energy Survey (DES) collaboration. Funding for the DES Projects has been provided by the U.S. Department of Energy, the U.S. National Science Foundation, the Ministry of Science and Education of Spain, the Science and Technology Facilities Council of the United Kingdom, the Higher Education Funding Council for England, the National Center for Supercomputing Applications at the University of Illinois at Urbana-Champaign, the Kavli Institute of Cosmological Physics at the University of Chicago, Center for Cosmology and Astro-Particle Physics at the Ohio State University, the Mitchell Institute for Fundamental Physics and Astronomy at Texas A\&M University, Financiadora de Estudos e Projetos, Fundacao Carlos Chagas Filho de Amparo, Financiadora de Estudos e Projetos, Fundacao Carlos Chagas Filho de Amparo a Pesquisa do Estado do Rio de Janeiro, Conselho Nacional de Desenvolvimento Cientifico e Tecnologico and the Ministerio da Ciencia, Tecnologia e Inovacao, the Deutsche Forschungsgemeinschaft and the Collaborating Institutions in the Dark Energy Survey. The Collaborating Institutions are Argonne National Laboratory, the University of California at Santa Cruz, the University of Cambridge, Centro de Investigaciones Energeticas, Medioambientales y Tecnologicas-Madrid, the University of Chicago, University College London, the DES-Brazil Consortium, the University of Edinburgh, the Eidgenossische Technische Hochschule (ETH) Zurich, Fermi National Accelerator Laboratory, the University of Illinois at Urbana-Champaign, the Institut de Ciencies de l’Espai (IEEC/CSIC), the Institut de Fisica d’Altes Energies, Lawrence Berkeley National Laboratory, the Ludwig Maximilians Universitat Munchen and the associated Excellence Cluster Universe, the University of Michigan, NSF’s NOIRLab, the University of Nottingham, the Ohio State University, the University of Pennsylvania, the University of Portsmouth, SLAC National Accelerator Laboratory, Stanford University, the University of Sussex, and Texas A\&M University.

BASS is a key project of the Telescope Access Program (TAP), which has been funded by the National Astronomical Observatories of China, the Chinese Academy of Sciences (the Strategic Priority Research Program “The Emergence of Cosmological Structures” Grant \#XDB09000000), and the Special Fund for Astronomy from the Ministry of Finance. The BASS is also supported by the External Cooperation Program of Chinese Academy of Sciences (Grant \#114A11KYSB20160057), and Chinese National Natural Science Foundation (Grant \#12120101003, \#11433005).

The Legacy Survey team makes use of data products from the Near-Earth Object Wide-field Infrared Survey Explorer (NEOWISE), which is a project of the Jet Propulsion Laboratory/California Institute of Technology. NEOWISE is funded by the National Aeronautics and Space Administration.

The Legacy Surveys imaging of the DESI footprint is supported by the Director, Office of Science, Office of High Energy Physics of the U.S. Department of Energy under Contract No. DE-AC02-05CH1123, by the National Energy Research Scientific Computing Center, a DOE Office of Science User Facility under the same contract; and by the U.S. National Science Foundation, Division of Astronomical Sciences under Contract No. AST-0950945 to NOAO.
%%%%%%%%%%%%%%%%%%%%%%%%%%%%%%%%%%%%%%%%%%%%%%%%%%
\section*{Data Availability}

The radio-source environmental catalogues resulting from this work will be made available from \url{www.lofar-surveys.org/dr2_release.html} on publication. 



\bibliographystyle{mnras}
\bibliography{jhc} % if your bibtex file is called example.bib

@ARTICLE{sabater19,
       author = {{Sabater}, J. and {Best}, P.~N. and {Hardcastle}, M.~J. and {Shimwell}, T.~W. and {Tasse}, C. and {Williams}, W.~L. and {Br{\"u}ggen}, M. and {Cochrane}, R.~K. and {Croston}, J.~H. and {de Gasperin}, F. and {Duncan}, K.~J. and {G{\"u}rkan}, G. and {Mechev}, A.~P. and {Morabito}, L.~K. and {Prandoni}, I. and {R{\"o}ttgering}, H.~J.~A. and {Smith}, D.~J.~B. and {Harwood}, J.~J. and {Mingo}, B. and {Mooney}, S. and {Saxena}, A.},
        title = "{The LoTSS view of radio AGN in the local Universe. The most massive galaxies are always switched on}",
      journal = {\aap},
         year = 2019,
        month = feb,
       volume = {622},
          eid = {A17},
        pages = {A17},
          doi = {10.1051/0004-6361/201833883},
archivePrefix = {arXiv},
       eprint = {1811.05528},
 primaryClass = {astro-ph.GA},
       adsurl = {https://ui.adsabs.harvard.edu/abs/2019A&A...622A..17S}
}

@ARTICLE{fabian12,
       author = {{Fabian}, A.~C.},
        title = "{Observational Evidence of Active Galactic Nuclei Feedback}",
      journal = {\araa},
         year = 2012,
        month = sep,
       volume = {50},
        pages = {455-489},
          doi = {10.1146/annurev-astro-081811-125521},
archivePrefix = {arXiv},
       eprint = {1204.4114},
 primaryClass = {astro-ph.CO},
       adsurl = {https://ui.adsabs.harvard.edu/abs/2012ARA&A..50..455F}
}

@ARTICLE{hardcastle20,
       author = {{Hardcastle}, M.~J. and {Croston}, J.~H.},
        title = "{Radio galaxies and feedback from AGN jets}",
      journal = {\nar},
         year = 2020,
        month = jun,
       volume = {88},
          eid = {101539},
        pages = {101539},
          doi = {10.1016/j.newar.2020.101539},
archivePrefix = {arXiv},
       eprint = {2003.06137},
 primaryClass = {astro-ph.HE},
       adsurl = {https://ui.adsabs.harvard.edu/abs/2020NewAR..8801539H}
}

@ARTICLE{harrison24,
       author = {{Harrison}, Chris M. and {Ramos Almeida}, Cristina},
        title = "{Observational Tests of Active Galactic Nuclei Feedback: An Overview of Approaches and Interpretation}",
      journal = {Galaxies},
         year = 2024,
        month = apr,
       volume = {12},
       number = {2},
          eid = {17},
        pages = {17},
          doi = {10.3390/galaxies12020017},
archivePrefix = {arXiv},
       eprint = {2404.08050},
 primaryClass = {astro-ph.GA},
       adsurl = {https://ui.adsabs.harvard.edu/abs/2024Galax..12...17H}
}

@ARTICLE{bourne23,
       author = {{Bourne}, Martin A. and {Yang}, Hsiang-Yi Karen},
        title = "{Recent Progress in Modeling the Macro- and Micro-Physics of Radio Jet Feedback in Galaxy Clusters}",
      journal = {Galaxies},
         year = 2023,
        month = jun,
       volume = {11},
       number = {3},
          eid = {73},
        pages = {73},
          doi = {10.3390/galaxies11030073},
archivePrefix = {arXiv},
       eprint = {2305.00019},
 primaryClass = {astro-ph.HE},
       adsurl = {https://ui.adsabs.harvard.edu/abs/2023Galax..11...73B}
}

@ARTICLE{oppenheimer21,
       author = {{Oppenheimer}, Benjamin D. and {Babul}, Arif and {Bah{\'e}}, Yannick and {Butsky}, Iryna S. and {McCarthy}, Ian G.},
        title = "{Simulating Groups and the IntraGroup Medium: The Surprisingly Complex and Rich Middle Ground between Clusters and Galaxies}",
      journal = {Universe},
         year = 2021,
        month = jun,
       volume = {7},
       number = {7},
          eid = {209},
        pages = {209},
          doi = {10.3390/universe7070209},
archivePrefix = {arXiv},
       eprint = {2106.13257},
 primaryClass = {astro-ph.GA},
       adsurl = {https://ui.adsabs.harvard.edu/abs/2021Univ....7..209O}
}

@ARTICLE{magliocchetti22,
       author = {{Magliocchetti}, Manuela},
        title = "{Hosts and environments: a (large-scale) radio history of AGN and star-forming galaxies}",
      journal = {\aapr},
         year = 2022,
        month = dec,
       volume = {30},
       number = {1},
          eid = {6},
        pages = {6},
          doi = {10.1007/s00159-022-00142-1},
archivePrefix = {arXiv},
       eprint = {2206.15286},
 primaryClass = {astro-ph.CO},
       adsurl = {https://ui.adsabs.harvard.edu/abs/2022A&ARv..30....6M}
}

@ARTICLE{ching17,
       author = {{Ching}, J.~H.~Y. and {Croom}, S.~M. and {Sadler}, E.~M. and {Robotham}, A.~S.~G. and {Brough}, S. and {Baldry}, I.~K. and {Bland-Hawthorn}, J. and {Colless}, M. and {Driver}, S.~P. and {Holwerda}, B.~W. and {Hopkins}, A.~M. and {Jarvis}, M.~J. and {Johnston}, H.~M. and {Kelvin}, L.~S. and {Liske}, J. and {Loveday}, J. and {Norberg}, P. and {Pracy}, M.~B. and {Steele}, O. and {Thomas}, D. and {Wang}, L.},
        title = "{Galaxy And Mass Assembly (GAMA): the environments of high- and low-excitation radio galaxies}",
      journal = {\mnras},
         year = 2017,
        month = aug,
       volume = {469},
       number = {4},
        pages = {4584-4599},
          doi = {10.1093/mnras/stx1173},
archivePrefix = {arXiv},
       eprint = {1705.04502},
 primaryClass = {astro-ph.GA},
       adsurl = {https://ui.adsabs.harvard.edu/abs/2017MNRAS.469.4584C}
}

@ARTICLE{croston08,
       author = {{Croston}, J.~H. and {Hardcastle}, M.~J. and {Birkinshaw}, M. and {Worrall}, D.~M. and {Laing}, R.~A.},
        title = "{An XMM-Newton study of the environments, particle content and impact of low-power radio galaxies}",
      journal = {\mnras},
         year = 2008,
        month = may,
       volume = {386},
       number = {3},
        pages = {1709-1728},
          doi = {10.1111/j.1365-2966.2008.13162.x},
archivePrefix = {arXiv},
       eprint = {0802.4297},
 primaryClass = {astro-ph},
       adsurl = {https://ui.adsabs.harvard.edu/abs/2008MNRAS.386.1709C}
}

@ARTICLE{ineson13,
       author = {{Ineson}, J. and {Croston}, J.~H. and {Hardcastle}, M.~J. and {Kraft}, R.~P. and {Evans}, D.~A. and {Jarvis}, M.},
        title = "{Radio-loud Active Galactic Nucleus: Is There a Link between Luminosity and Cluster Environment?}",
      journal = {\apj},
         year = 2013,
        month = jun,
       volume = {770},
       number = {2},
          eid = {136},
        pages = {136},
          doi = {10.1088/0004-637X/770/2/136},
archivePrefix = {arXiv},
       eprint = {1305.1050},
 primaryClass = {astro-ph.CO},
       adsurl = {https://ui.adsabs.harvard.edu/abs/2013ApJ...770..136I}
}

@ARTICLE{ineson15,
       author = {{Ineson}, J. and {Croston}, J.~H. and {Hardcastle}, M.~J. and {Kraft}, R.~P. and {Evans}, D.~A. and {Jarvis}, M.},
        title = "{The link between accretion mode and environment in radio-loud active galaxies}",
      journal = {\mnras},
         year = 2015,
        month = nov,
       volume = {453},
       number = {3},
        pages = {2682-2706},
          doi = {10.1093/mnras/stv1807},
archivePrefix = {arXiv},
       eprint = {1508.01033},
 primaryClass = {astro-ph.GA},
       adsurl = {https://ui.adsabs.harvard.edu/abs/2015MNRAS.453.2682I}
}

@ARTICLE{magliocchetti04,
       author = {{Magliocchetti}, Manuela and {Maddox}, Steve J. and {Hawkins}, Ed and {Peacock}, John A. and {Bland-Hawthorn}, Joss and {Bridges}, Terry and {Cannon}, Russell and {Cole}, Shaun and {Colless}, Matthew and {Collins}, Chris and {Couch}, Warrick and {Dalton}, Gavin and {de Propris}, Roberto and {Driver}, Simon P. and {Efstathiou}, George and {Ellis}, Richard S. and {Frenk}, Carlos S. and {Glazebrook}, Karl and {Jackson}, Carole A. and {Jones}, Bryn and {Lahav}, Ofer and {Lewis}, Ian and {Lumsden}, Stuart and {Norberg}, Peder and {Peterson}, Bruce A. and {Sutherland}, Will and {Taylor}, Keith and {2dFGRS Team}},
        title = "{The 2dF galaxy redshift survey: clustering properties of radio galaxies}",
      journal = {\mnras},
         year = 2004,
        month = jun,
       volume = {350},
       number = {4},
        pages = {1485-1494},
          doi = {10.1111/j.1365-2966.2004.07751.x},
archivePrefix = {arXiv},
       eprint = {astro-ph/0312160},
 primaryClass = {astro-ph},
       adsurl = {https://ui.adsabs.harvard.edu/abs/2004MNRAS.350.1485M}
}

@ARTICLE{hickox09,
       author = {{Hickox}, Ryan C. and {Jones}, Christine and {Forman}, William R. and {Murray}, Stephen S. and {Kochanek}, Christopher S. and {Eisenstein}, Daniel and {Jannuzi}, Buell T. and {Dey}, Arjun and {Brown}, Michael J.~I. and {Stern}, Daniel and {Eisenhardt}, Peter R. and {Gorjian}, Varoujan and {Brodwin}, Mark and {Narayan}, Ramesh and {Cool}, Richard J. and {Kenter}, Almus and {Caldwell}, Nelson and {Anderson}, Michael E.},
        title = "{Host Galaxies, Clustering, Eddington Ratios, and Evolution of Radio, X-Ray, and Infrared-Selected AGNs}",
      journal = {\apj},
         year = 2009,
        month = may,
       volume = {696},
       number = {1},
        pages = {891-919},
          doi = {10.1088/0004-637X/696/1/891},
archivePrefix = {arXiv},
       eprint = {0901.4121},
 primaryClass = {astro-ph.GA},
       adsurl = {https://ui.adsabs.harvard.edu/abs/2009ApJ...696..891H}
}

@ARTICLE{petter24,
       author = {{Petter}, Grayson C. and {Hickox}, Ryan C. and {Morabito}, Leah K. and {Alexander}, David M.},
        title = "{Environments of Luminous Low-frequency Radio Galaxies Since Cosmic Noon: Jet-mode Feedback Dominates in Groups}",
      journal = {\apj},
         year = 2024,
        month = sep,
       volume = {972},
       number = {2},
          eid = {184},
        pages = {184},
          doi = {10.3847/1538-4357/ad6849},
archivePrefix = {arXiv},
       eprint = {2407.18744},
 primaryClass = {astro-ph.GA},
       adsurl = {https://ui.adsabs.harvard.edu/abs/2024ApJ...972..184P}
}

@ARTICLE{laing02,
       author = {{Laing}, R.~A. and {Bridle}, A.~H.},
        title = "{Dynamical models for jet deceleration in the radio galaxy 3C 31}",
      journal = {\mnras},
         year = 2002,
        month = nov,
       volume = {336},
       number = {4},
        pages = {1161-1180},
          doi = {10.1046/j.1365-8711.2002.05873.x},
archivePrefix = {arXiv},
       eprint = {astro-ph/0207427},
 primaryClass = {astro-ph},
       adsurl = {https://ui.adsabs.harvard.edu/abs/2002MNRAS.336.1161L}
}

@ARTICLE{bourne19,
       author = {{Bourne}, Martin A. and {Sijacki}, Debora and {Puchwein}, Ewald},
        title = "{AGN jet feedback on a moving mesh: lobe energetics and X-ray properties in a realistic cluster environment}",
      journal = {\mnras},
         year = 2019,
        month = nov,
       volume = {490},
       number = {1},
        pages = {343-349},
          doi = {10.1093/mnras/stz2604},
archivePrefix = {arXiv},
       eprint = {1901.11030},
 primaryClass = {astro-ph.GA},
       adsurl = {https://ui.adsabs.harvard.edu/abs/2019MNRAS.490..343B}
}

@ARTICLE{croston14,
       author = {{Croston}, J.~H. and {Hardcastle}, M.~J.},
        title = "{The particle content of low-power radio galaxies in groups and clusters}",
      journal = {\mnras},
         year = 2014,
        month = mar,
       volume = {438},
       number = {4},
        pages = {3310-3321},
          doi = {10.1093/mnras/stt2436},
archivePrefix = {arXiv},
       eprint = {1312.5183},
 primaryClass = {astro-ph.HE},
       adsurl = {https://ui.adsabs.harvard.edu/abs/2014MNRAS.438.3310C}
}

@ARTICLE{hardcastle14,
       author = {{Hardcastle}, M.~J. and {Krause}, M.~G.~H.},
        title = "{Numerical modelling of the lobes of radio galaxies in cluster environments - II. Magnetic field configuration and observability}",
      journal = {\mnras},
         year = 2014,
        month = sep,
       volume = {443},
       number = {2},
        pages = {1482-1499},
          doi = {10.1093/mnras/stu1229},
archivePrefix = {arXiv},
       eprint = {1406.5300},
 primaryClass = {astro-ph.HE},
       adsurl = {https://ui.adsabs.harvard.edu/abs/2014MNRAS.443.1482H}
}

@ARTICLE{best04,
       author = {{Best}, P.~N.},
        title = "{The environmental dependence of radio-loud AGN activity and star formation in the 2dFGRS}",
      journal = {\mnras},
         year = 2004,
        month = jun,
       volume = {351},
       number = {1},
        pages = {70-82},
          doi = {10.1111/j.1365-2966.2004.07752.x},
archivePrefix = {arXiv},
       eprint = {astro-ph/0402523},
 primaryClass = {astro-ph},
       adsurl = {https://ui.adsabs.harvard.edu/abs/2004MNRAS.351...70B}
}

@ARTICLE{croston19,
       author = {{Croston}, J.~H. and {Hardcastle}, M.~J. and {Mingo}, B. and {Best}, P.~N. and {Sabater}, J. and {Shimwell}, T.~M. and {Williams}, W.~L. and {Duncan}, K.~J. and {R{\"o}ttgering}, H.~J.~A. and {Brienza}, M. and {G{\"u}rkan}, G. and {Ineson}, J. and {Miley}, G.~K. and {Morabito}, L.~M. and {O'Sullivan}, S.~P. and {Prandoni}, I.},
        title = "{The environments of radio-loud AGN from the LOFAR Two-Metre Sky Survey (LoTSS)}",
      journal = {\aap},
         year = 2019,
        month = feb,
       volume = {622},
          eid = {A10},
        pages = {A10},
          doi = {10.1051/0004-6361/201834019},
archivePrefix = {arXiv},
       eprint = {1811.07949},
 primaryClass = {astro-ph.GA},
       adsurl = {https://ui.adsabs.harvard.edu/abs/2019A&A...622A..10C}
}

@ARTICLE{pasini20,
       author = {{Pasini}, T. and {Br{\"u}ggen}, M. and {de Gasperin}, F. and {B{\^\i}rzan}, L. and {O'Sullivan}, E. and {Finoguenov}, A. and {Jarvis}, M. and {Gitti}, M. and {Brighenti}, F. and {Whittam}, I.~H. and {Collier}, J.~D. and {Heywood}, I. and {Gozaliasl}, G.},
        title = "{The relation between the diffuse X-ray luminosity and the radio power of the central AGN in galaxy groups}",
      journal = {\mnras},
         year = 2020,
        month = sep,
       volume = {497},
       number = {2},
        pages = {2163-2174},
          doi = {10.1093/mnras/staa2049},
archivePrefix = {arXiv},
       eprint = {2007.04999},
 primaryClass = {astro-ph.GA},
       adsurl = {https://ui.adsabs.harvard.edu/abs/2020MNRAS.497.2163P}
}

@ARTICLE{owen76,
       author = {{Owen}, F.~N. and {Rudnick}, L.},
        title = "{Radio sources with wide-angle tails in Abell clusters of galaxies.}",
      journal = {\apjl},
         year = 1976,
        month = apr,
       volume = {205},
        pages = {L1-L4},
          doi = {10.1086/182077},
       adsurl = {https://ui.adsabs.harvard.edu/abs/1976ApJ...205L...1O}
}

@ARTICLE{odea85,
       author = {{O'Dea}, C.~P. and {Owen}, F.~N.},
        title = "{The global properties of a representative sample of 51 narrow-angle-tail radio sources in the directions of Abell clusters.}",
      journal = {\aj},
         year = 1985,
        month = jun,
       volume = {90},
        pages = {954-972},
          doi = {10.1086/113802},
       adsurl = {https://ui.adsabs.harvard.edu/abs/1985AJ.....90..954O}
}

@ARTICLE{gendre13,
       author = {{Gendre}, M.~A. and {Best}, P.~N. and {Wall}, J.~V. and {Ker}, L.~M.},
        title = "{The relation between morphology, accretion modes and environmental factors in local radio AGN}",
      journal = {\mnras},
         year = 2013,
        month = apr,
       volume = {430},
       number = {4},
        pages = {3086-3101},
          doi = {10.1093/mnras/stt116},
archivePrefix = {arXiv},
       eprint = {1301.1526},
 primaryClass = {astro-ph.CO},
       adsurl = {https://ui.adsabs.harvard.edu/abs/2013MNRAS.430.3086G}
}

@ARTICLE{shimwell19,
       author = {{Shimwell}, T.~W. and {Tasse}, C. and {Hardcastle}, M.~J. and {Mechev}, A.~P. and {Williams}, W.~L. and {Best}, P.~N. and {R{\"o}ttgering}, H.~J.~A. and {Callingham}, J.~R. and {Dijkema}, T.~J. and {de Gasperin}, F. and {Hoang}, D.~N. and {Hugo}, B. and {Mirmont}, M. and {Oonk}, J.~B.~R. and {Prandoni}, I. and {Rafferty}, D. and {Sabater}, J. and {Smirnov}, O. and {van Weeren}, R.~J. and {White}, G.~J. and {Atemkeng}, M. and {Bester}, L. and {Bonnassieux}, E. and {Br{\"u}ggen}, M. and {Brunetti}, G. and {Chy{\.z}y}, K.~T. and {Cochrane}, R. and {Conway}, J.~E. and {Croston}, J.~H. and {Danezi}, A. and {Duncan}, K. and {Haverkorn}, M. and {Heald}, G.~H. and {Iacobelli}, M. and {Intema}, H.~T. and {Jackson}, N. and {Jamrozy}, M. and {Jarvis}, M.~J. and {Lakhoo}, R. and {Mevius}, M. and {Miley}, G.~K. and {Morabito}, L. and {Morganti}, R. and {Nisbet}, D. and {Orr{\'u}}, E. and {Perkins}, S. and {Pizzo}, R.~F. and {Schrijvers}, C. and {Smith}, D.~J.~B. and {Vermeulen}, R. and {Wise}, M.~W. and {Alegre}, L. and {Bacon}, D.~J. and {van Bemmel}, I.~M. and {Beswick}, R.~J. and {Bonafede}, A. and {Botteon}, A. and {Bourke}, S. and {Brienza}, M. and {Calistro Rivera}, G. and {Cassano}, R. and {Clarke}, A.~O. and {Conselice}, C.~J. and {Dettmar}, R.~J. and {Drabent}, A. and {Dumba}, C. and {Emig}, K.~L. and {En{\ss}lin}, T.~A. and {Ferrari}, C. and {Garrett}, M.~A. and {G{\'e}nova-Santos}, R.~T. and {Goyal}, A. and {G{\"u}rkan}, G. and {Hale}, C. and {Harwood}, J.~J. and {Heesen}, V. and {Hoeft}, M. and {Horellou}, C. and {Jackson}, C. and {Kokotanekov}, G. and {Kondapally}, R. and {Kunert-Bajraszewska}, M. and {Mahatma}, V. and {Mahony}, E.~K. and {Mandal}, S. and {McKean}, J.~P. and {Merloni}, A. and {Mingo}, B. and {Miskolczi}, A. and {Mooney}, S. and {Nikiel-Wroczy{\'n}ski}, B. and {O'Sullivan}, S.~P. and {Quinn}, J. and {Reich}, W. and {Roskowi{\'n}ski}, C. and {Rowlinson}, A. and {Savini}, F. and {Saxena}, A. and {Schwarz}, D.~J. and {Shulevski}, A. and {Sridhar}, S.~S. and {Stacey}, H.~R. and {Urquhart}, S. and {van der Wiel}, M.~H.~D. and {Varenius}, E. and {Webster}, B. and {Wilber}, A.},
        title = "{The LOFAR Two-metre Sky Survey. II. First data release}",
      journal = {\aap},
         year = 2019,
        month = feb,
       volume = {622},
          eid = {A1},
        pages = {A1},
          doi = {10.1051/0004-6361/201833559},
archivePrefix = {arXiv},
       eprint = {1811.07926},
 primaryClass = {astro-ph.GA},
       adsurl = {https://ui.adsabs.harvard.edu/abs/2019A&A...622A...1S}
}

@ARTICLE{shimwell22,
       author = {{Shimwell}, T.~W. and {Hardcastle}, M.~J. and {Tasse}, C. and {Best}, P.~N. and {R{\"o}ttgering}, H.~J.~A. and {Williams}, W.~L. and {Botteon}, A. and {Drabent}, A. and {Mechev}, A. and {Shulevski}, A. and {van Weeren}, R.~J. and {Bester}, L. and {Br{\"u}ggen}, M. and {Brunetti}, G. and {Callingham}, J.~R. and {Chy{\.z}y}, K.~T. and {Conway}, J.~E. and {Dijkema}, T.~J. and {Duncan}, K. and {de Gasperin}, F. and {Hale}, C.~L. and {Haverkorn}, M. and {Hugo}, B. and {Jackson}, N. and {Mevius}, M. and {Miley}, G.~K. and {Morabito}, L.~K. and {Morganti}, R. and {Offringa}, A. and {Oonk}, J.~B.~R. and {Rafferty}, D. and {Sabater}, J. and {Smith}, D.~J.~B. and {Schwarz}, D.~J. and {Smirnov}, O. and {O'Sullivan}, S.~P. and {Vedantham}, H. and {White}, G.~J. and {Albert}, J.~G. and {Alegre}, L. and {Asabere}, B. and {Bacon}, D.~J. and {Bonafede}, A. and {Bonnassieux}, E. and {Brienza}, M. and {Bilicki}, M. and {Bonato}, M. and {Calistro Rivera}, G. and {Cassano}, R. and {Cochrane}, R. and {Croston}, J.~H. and {Cuciti}, V. and {Dallacasa}, D. and {Danezi}, A. and {Dettmar}, R.~J. and {Di Gennaro}, G. and {Edler}, H.~W. and {En{\ss}lin}, T.~A. and {Emig}, K.~L. and {Franzen}, T.~M.~O. and {Garc{\'\i}a-Vergara}, C. and {Grange}, Y.~G. and {G{\"u}rkan}, G. and {Hajduk}, M. and {Heald}, G. and {Heesen}, V. and {Hoang}, D.~N. and {Hoeft}, M. and {Horellou}, C. and {Iacobelli}, M. and {Jamrozy}, M. and {Jeli{\'c}}, V. and {Kondapally}, R. and {Kukreti}, P. and {Kunert-Bajraszewska}, M. and {Magliocchetti}, M. and {Mahatma}, V. and {Ma{\l}ek}, K. and {Mandal}, S. and {Massaro}, F. and {Meyer-Zhao}, Z. and {Mingo}, B. and {Mostert}, R.~I.~J. and {Nair}, D.~G. and {Nakoneczny}, S.~J. and {Nikiel-Wroczy{\'n}ski}, B. and {Orr{\'u}}, E. and {Pajdosz-{\'S}mierciak}, U. and {Pasini}, T. and {Prandoni}, I. and {van Piggelen}, H.~E. and {Rajpurohit}, K. and {Retana-Montenegro}, E. and {Riseley}, C.~J. and {Rowlinson}, A. and {Saxena}, A. and {Schrijvers}, C. and {Sweijen}, F. and {Siewert}, T.~M. and {Timmerman}, R. and {Vaccari}, M. and {Vink}, J. and {West}, J.~L. and {Wo{\l}owska}, A. and {Zhang}, X. and {Zheng}, J.},
        title = "{The LOFAR Two-metre Sky Survey. V. Second data release}",
      journal = {\aap},
         year = 2022,
        month = mar,
       volume = {659},
          eid = {A1},
        pages = {A1},
          doi = {10.1051/0004-6361/202142484},
archivePrefix = {arXiv},
       eprint = {2202.11733},
 primaryClass = {astro-ph.GA},
       adsurl = {https://ui.adsabs.harvard.edu/abs/2022A&A...659A...1S}
}

@ARTICLE{duncan22,
       author = {{Duncan}, Kenneth J.},
        title = "{All-purpose, all-sky photometric redshifts for the Legacy Imaging Surveys Data Release 8}",
      journal = {\mnras},
         year = 2022,
        month = may,
       volume = {512},
       number = {3},
        pages = {3662-3683},
          doi = {10.1093/mnras/stac608},
archivePrefix = {arXiv},
       eprint = {2203.01949},
 primaryClass = {astro-ph.GA},
       adsurl = {https://ui.adsabs.harvard.edu/abs/2022MNRAS.512.3662D}
}

@ARTICLE{hardcastle23,
       author = {{Hardcastle}, M.~J. and {Horton}, M.~A. and {Williams}, W.~L. and {Duncan}, K.~J. and {Alegre}, L. and {Barkus}, B. and {Croston}, J.~H. and {Dickinson}, H. and {Osinga}, E. and {R{\"o}ttgering}, H.~J.~A. and {Sabater}, J. and {Shimwell}, T.~W. and {Smith}, D.~J.~B. and {Best}, P.~N. and {Botteon}, A. and {Br{\"u}ggen}, M. and {Drabent}, A. and {de Gasperin}, F. and {G{\"u}rkan}, G. and {Hajduk}, M. and {Hale}, C.~L. and {Hoeft}, M. and {Jamrozy}, M. and {Kunert-Bajraszewska}, M. and {Kondapally}, R. and {Magliocchetti}, M. and {Mahatma}, V.~H. and {Mostert}, R.~I.~J. and {O'Sullivan}, S.~P. and {Pajdosz-{\'S}mierciak}, U. and {Petley}, J. and {Pierce}, J.~C.~S. and {Prandoni}, I. and {Schwarz}, D.~J. and {Shulewski}, A. and {Siewert}, T.~M. and {Stott}, J.~P. and {Tang}, H. and {Vaccari}, M. and {Zheng}, X. and {Bailey}, T. and {Desbled}, S. and {Goyal}, A. and {Gonano}, V. and {Hanset}, M. and {Kurtz}, W. and {Lim}, S.~M. and {Mielle}, L. and {Molloy}, C.~S. and {Roth}, R. and {Terentev}, I.~A. and {Torres}, M.},
        title = "{The LOFAR Two-Metre Sky Survey. VI. Optical identifications for the second data release}",
      journal = {\aap},
         year = 2023,
        month = oct,
       volume = {678},
          eid = {A151},
        pages = {A151},
          doi = {10.1051/0004-6361/202347333},
archivePrefix = {arXiv},
       eprint = {2309.00102},
 primaryClass = {astro-ph.GA},
       adsurl = {https://ui.adsabs.harvard.edu/abs/2023A&A...678A.151H}
}

@ARTICLE{wen15,
       author = {{Wen}, Z.~L. and {Han}, J.~L.},
        title = "{Calibration of the Optical Mass Proxy for Clusters of Galaxies and an Update of the WHL12 Cluster Catalog}",
      journal = {\apj},
         year = 2015,
        month = jul,
       volume = {807},
       number = {2},
          eid = {178},
        pages = {178},
          doi = {10.1088/0004-637X/807/2/178},
archivePrefix = {arXiv},
       eprint = {1506.04503},
 primaryClass = {astro-ph.GA},
       adsurl = {https://ui.adsabs.harvard.edu/abs/2015ApJ...807..178W}
}

@ARTICLE{blanton07,
       author = {{Blanton}, Michael R. and {Roweis}, Sam},
        title = "{K-Corrections and Filter Transformations in the Ultraviolet, Optical, and Near-Infrared}",
      journal = {\aj},
         year = 2007,
        month = feb,
       volume = {133},
       number = {2},
        pages = {734-754},
          doi = {10.1086/510127},
archivePrefix = {arXiv},
       eprint = {astro-ph/0606170},
 primaryClass = {astro-ph},
       adsurl = {https://ui.adsabs.harvard.edu/abs/2007AJ....133..734B}
}

@ARTICLE{dey19,
       author = {{Dey}, Arjun and {Schlegel}, David J. and {Lang}, Dustin and {Blum}, Robert and {Burleigh}, Kaylan and {Fan}, Xiaohui and {Findlay}, Joseph R. and {Finkbeiner}, Doug and {Herrera}, David and {Juneau}, St{\'e}phanie and {Landriau}, Martin and {Levi}, Michael and {McGreer}, Ian and {Meisner}, Aaron and {Myers}, Adam D. and {Moustakas}, John and {Nugent}, Peter and {Patej}, Anna and {Schlafly}, Edward F. and {Walker}, Alistair R. and {Valdes}, Francisco and {Weaver}, Benjamin A. and {Y{\`e}che}, Christophe and {Zou}, Hu and {Zhou}, Xu and {Abareshi}, Behzad and {Abbott}, T.~M.~C. and {Abolfathi}, Bela and {Aguilera}, C. and {Alam}, Shadab and {Allen}, Lori and {Alvarez}, A. and {Annis}, James and {Ansarinejad}, Behzad and {Aubert}, Marie and {Beechert}, Jacqueline and {Bell}, Eric F. and {BenZvi}, Segev Y. and {Beutler}, Florian and {Bielby}, Richard M. and {Bolton}, Adam S. and {Brice{\~n}o}, C{\'e}sar and {Buckley-Geer}, Elizabeth J. and {Butler}, Karen and {Calamida}, Annalisa and {Carlberg}, Raymond G. and {Carter}, Paul and {Casas}, Ricard and {Castander}, Francisco J. and {Choi}, Yumi and {Comparat}, Johan and {Cukanovaite}, Elena and {Delubac}, Timoth{\'e}e and {DeVries}, Kaitlin and {Dey}, Sharmila and {Dhungana}, Govinda and {Dickinson}, Mark and {Ding}, Zhejie and {Donaldson}, John B. and {Duan}, Yutong and {Duckworth}, Christopher J. and {Eftekharzadeh}, Sarah and {Eisenstein}, Daniel J. and {Etourneau}, Thomas and {Fagrelius}, Parker A. and {Farihi}, Jay and {Fitzpatrick}, Mike and {Font-Ribera}, Andreu and {Fulmer}, Leah and {G{\"a}nsicke}, Boris T. and {Gaztanaga}, Enrique and {George}, Koshy and {Gerdes}, David W. and {Gontcho}, Satya Gontcho A. and {Gorgoni}, Claudio and {Green}, Gregory and {Guy}, Julien and {Harmer}, Diane and {Hernandez}, M. and {Honscheid}, Klaus and {Huang}, Lijuan Wendy and {James}, David J. and {Jannuzi}, Buell T. and {Jiang}, Linhua and {Joyce}, Richard and {Karcher}, Armin and {Karkar}, Sonia and {Kehoe}, Robert and {Kneib}, Jean-Paul and {Kueter-Young}, Andrea and {Lan}, Ting-Wen and {Lauer}, Tod R. and {Le Guillou}, Laurent and {Le Van Suu}, Auguste and {Lee}, Jae Hyeon and {Lesser}, Michael and {Perreault Levasseur}, Laurence and {Li}, Ting S. and {Mann}, Justin L. and {Marshall}, Robert and {Mart{\'\i}nez-V{\'a}zquez}, C.~E. and {Martini}, Paul and {du Mas des Bourboux}, H{\'e}lion and {McManus}, Sean and {Meier}, Tobias Gabriel and {M{\'e}nard}, Brice and {Metcalfe}, Nigel and {Mu{\~n}oz-Guti{\'e}rrez}, Andrea and {Najita}, Joan and {Napier}, Kevin and {Narayan}, Gautham and {Newman}, Jeffrey A. and {Nie}, Jundan and {Nord}, Brian and {Norman}, Dara J. and {Olsen}, Knut A.~G. and {Paat}, Anthony and {Palanque-Delabrouille}, Nathalie and {Peng}, Xiyan and {Poppett}, Claire L. and {Poremba}, Megan R. and {Prakash}, Abhishek and {Rabinowitz}, David and {Raichoor}, Anand and {Rezaie}, Mehdi and {Robertson}, A.~N. and {Roe}, Natalie A. and {Ross}, Ashley J. and {Ross}, Nicholas P. and {Rudnick}, Gregory and {Safonova}, Sasha and {Saha}, Abhijit and {S{\'a}nchez}, F. Javier and {Savary}, Elodie and {Schweiker}, Heidi and {Scott}, Adam and {Seo}, Hee-Jong and {Shan}, Huanyuan and {Silva}, David R. and {Slepian}, Zachary and {Soto}, Christian and {Sprayberry}, David and {Staten}, Ryan and {Stillman}, Coley M. and {Stupak}, Robert J. and {Summers}, David L. and {Sien Tie}, Suk and {Tirado}, H. and {Vargas-Maga{\~n}a}, Mariana and {Vivas}, A. Katherina and {Wechsler}, Risa H. and {Williams}, Doug and {Yang}, Jinyi and {Yang}, Qian and {Yapici}, Tolga and {Zaritsky}, Dennis and {Zenteno}, A. and {Zhang}, Kai and {Zhang}, Tianmeng and {Zhou}, Rongpu and {Zhou}, Zhimin},
        title = "{Overview of the DESI Legacy Imaging Surveys}",
      journal = {\aj},
         year = 2019,
        month = may,
       volume = {157},
       number = {5},
          eid = {168},
        pages = {168},
          doi = {10.3847/1538-3881/ab089d},
archivePrefix = {arXiv},
       eprint = {1804.08657},
 primaryClass = {astro-ph.IM},
       adsurl = {https://ui.adsabs.harvard.edu/abs/2019AJ....157..168D}
}

@ARTICLE{bulbul24,
       author = {{Bulbul}, E. and {Liu}, A. and {Kluge}, M. and {Zhang}, X. and {Sanders}, J.~S. and {Bahar}, Y.~E. and {Ghirardini}, V. and {Artis}, E. and {Seppi}, R. and {Garrel}, C. and {Ramos-Ceja}, M.~E. and {Comparat}, J. and {Balzer}, F. and {B{\"o}ckmann}, K. and {Br{\"u}ggen}, M. and {Clerc}, N. and {Dennerl}, K. and {Dolag}, K. and {Freyberg}, M. and {Grandis}, S. and {Gruen}, D. and {Kleinebreil}, F. and {Krippendorf}, S. and {Lamer}, G. and {Merloni}, A. and {Migkas}, K. and {Nandra}, K. and {Pacaud}, F. and {Predehl}, P. and {Reiprich}, T.~H. and {Schrabback}, T. and {Veronica}, A. and {Weller}, J. and {Zelmer}, S.},
        title = "{The SRG/eROSITA All-Sky Survey. The first catalog of galaxy clusters and groups in the Western Galactic Hemisphere}",
      journal = {\aap},
         year = 2024,
        month = may,
       volume = {685},
          eid = {A106},
        pages = {A106},
          doi = {10.1051/0004-6361/202348264},
archivePrefix = {arXiv},
       eprint = {2402.08452},
 primaryClass = {astro-ph.CO},
       adsurl = {https://ui.adsabs.harvard.edu/abs/2024A&A...685A.106B}
}

@ARTICLE{yang21,
       author = {{Yang}, Xiaohu and {Xu}, Haojie and {He}, Min and {Gu}, Yizhou and {Katsianis}, Antonios and {Meng}, Jiacheng and {Shi}, Feng and {Zou}, Hu and {Zhang}, Youcai and {Liu}, Chengze and {Wang}, Zhaoyu and {Dong}, Fuyu and {Lu}, Yi and {Li}, Qingyang and {Chen}, Yangyao and {Wang}, Huiyuan and {Mo}, Houjun and {Fu}, Jian and {Guo}, Hong and {Leauthaud}, Alexie and {Luo}, Yu and {Zhang}, Jun and {Zu}, Ying},
        title = "{An Extended Halo-based Group/Cluster Finder: Application to the DESI Legacy Imaging Surveys DR8}",
      journal = {\apj},
         year = 2021,
        month = mar,
       volume = {909},
       number = {2},
          eid = {143},
        pages = {143},
          doi = {10.3847/1538-4357/abddb2},
archivePrefix = {arXiv},
       eprint = {2012.14998},
 primaryClass = {astro-ph.GA},
       adsurl = {https://ui.adsabs.harvard.edu/abs/2021ApJ...909..143Y}
}

@ARTICLE{zhou21,
       author = {{Zhou}, Rongpu and {Newman}, Jeffrey A. and {Mao}, Yao-Yuan and {Meisner}, Aaron and {Moustakas}, John and {Myers}, Adam D. and {Prakash}, Abhishek and {Zentner}, Andrew R. and {Brooks}, David and {Duan}, Yutong and {Landriau}, Martin and {Levi}, Michael E. and {Prada}, Francisco and {Tarle}, Gregory},
        title = "{The clustering of DESI-like luminous red galaxies using photometric redshifts}",
      journal = {\mnras},
         year = 2021,
        month = mar,
       volume = {501},
       number = {3},
        pages = {3309-3331},
          doi = {10.1093/mnras/staa3764},
archivePrefix = {arXiv},
       eprint = {2001.06018},
 primaryClass = {astro-ph.CO},
       adsurl = {https://ui.adsabs.harvard.edu/abs/2021MNRAS.501.3309Z}
}

@ARTICLE{mandelbaum09,
       author = {{Mandelbaum}, Rachel and {Li}, Cheng and {Kauffmann}, Guinevere and {White}, Simon D.~M.},
        title = "{Halo masses for optically selected and for radio-loud AGN from clustering and galaxy-galaxy lensing}",
      journal = {\mnras},
         year = 2009,
        month = feb,
       volume = {393},
       number = {2},
        pages = {377-392},
          doi = {10.1111/j.1365-2966.2008.14235.x},
archivePrefix = {arXiv},
       eprint = {0806.4089},
 primaryClass = {astro-ph},
       adsurl = {https://ui.adsabs.harvard.edu/abs/2009MNRAS.393..377M}
}

@ARTICLE{magliocchetti18,
       author = {{Magliocchetti}, M. and {Popesso}, P. and {Brusa}, M. and {Salvato}, M.},
        title = "{The environmental properties of radio-emitting AGN}",
      journal = {\mnras},
         year = 2018,
        month = aug,
       volume = {478},
       number = {3},
        pages = {3848-3854},
          doi = {10.1093/mnras/sty1309},
archivePrefix = {arXiv},
       eprint = {1805.06233},
 primaryClass = {astro-ph.GA},
       adsurl = {https://ui.adsabs.harvard.edu/abs/2018MNRAS.478.3848M}
}

@ARTICLE{pasini22,
       author = {{Pasini}, T. and {Br{\"u}ggen}, M. and {Hoang}, D.~N. and {Ghirardini}, V. and {Bulbul}, E. and {Klein}, M. and {Liu}, A. and {Shimwell}, T.~W. and {Hardcastle}, M.~J. and {Williams}, W.~L. and {Botteon}, A. and {Gastaldello}, F. and {van Weeren}, R.~J. and {Merloni}, A. and {de Gasperin}, F. and {Bahar}, Y.~E. and {Pacaud}, F. and {Ramos-Ceja}, M.},
        title = "{The eROSITA Final Equatorial-Depth Survey (eFEDS). LOFAR view of brightest cluster galaxies and AGN feedback}",
      journal = {\aap},
         year = 2022,
        month = may,
       volume = {661},
          eid = {A13},
        pages = {A13},
          doi = {10.1051/0004-6361/202141211},
archivePrefix = {arXiv},
       eprint = {2106.14524},
 primaryClass = {astro-ph.CO},
       adsurl = {https://ui.adsabs.harvard.edu/abs/2022A&A...661A..13P}
}

@ARTICLE{hogan15,
       author = {{Hogan}, M.~T. and {Edge}, A.~C. and {Hlavacek-Larrondo}, J. and {Grainge}, K.~J.~B. and {Hamer}, S.~L. and {Mahony}, E.~K. and {Russell}, H.~R. and {Fabian}, A.~C. and {McNamara}, B.~R. and {Wilman}, R.~J.},
        title = "{A comprehensive study of the radio properties of brightest cluster galaxies}",
      journal = {\mnras},
         year = 2015,
        month = oct,
       volume = {453},
       number = {2},
        pages = {1201-1222},
          doi = {10.1093/mnras/stv1517},
archivePrefix = {arXiv},
       eprint = {1507.03019},
 primaryClass = {astro-ph.GA},
       adsurl = {https://ui.adsabs.harvard.edu/abs/2015MNRAS.453.1201H}
}

@ARTICLE{mahatma18,
       author = {{Mahatma}, V.~H. and {Hardcastle}, M.~J. and {Williams}, W.~L. and {Brienza}, M. and {Br{\"u}ggen}, M. and {Croston}, J.~H. and {Gurkan}, G. and {Harwood}, J.~J. and {Kunert-Bajraszewska}, M. and {Morganti}, R. and {R{\"o}ttgering}, H.~J.~A. and {Shimwell}, T.~W. and {Tasse}, C.},
        title = "{Remnant radio-loud AGN in the Herschel-ATLAS field}",
      journal = {\mnras},
         year = 2018,
        month = apr,
       volume = {475},
       number = {4},
        pages = {4557-4578},
          doi = {10.1093/mnras/sty025},
archivePrefix = {arXiv},
       eprint = {1801.01067},
 primaryClass = {astro-ph.GA},
       adsurl = {https://ui.adsabs.harvard.edu/abs/2018MNRAS.475.4557M}
}

@ARTICLE{jurlin21,
       author = {{Jurlin}, N. and {Brienza}, M. and {Morganti}, R. and {Wadadekar}, Y. and {Ishwara-Chandra}, C.~H. and {Maddox}, N. and {Mahatma}, V.},
        title = "{Multi-frequency characterisation of remnant radio galaxies in the Lockman Hole field}",
      journal = {\aap},
         year = 2021,
        month = sep,
       volume = {653},
          eid = {A110},
        pages = {A110},
          doi = {10.1051/0004-6361/202040102},
archivePrefix = {arXiv},
       eprint = {2106.13161},
 primaryClass = {astro-ph.GA},
       adsurl = {https://ui.adsabs.harvard.edu/abs/2021A&A...653A.110J}
}

@ARTICLE{bicknell95,
       author = {{Bicknell}, Geoffrey V.},
        title = "{Relativistic Jets and the Fanaroff-Riley Classification of Radio Galaxies}",
      journal = {\apjs},
         year = 1995,
        month = nov,
       volume = {101},
        pages = {29},
          doi = {10.1086/192232},
archivePrefix = {arXiv},
       eprint = {astro-ph/9406064},
 primaryClass = {astro-ph},
       adsurl = {https://ui.adsabs.harvard.edu/abs/1995ApJS..101...29B}
}

@ARTICLE{mingo19,
       author = {{Mingo}, B. and {Croston}, J.~H. and {Hardcastle}, M.~J. and {Best}, P.~N. and {Duncan}, K.~J. and {Morganti}, R. and {Rottgering}, H.~J.~A. and {Sabater}, J. and {Shimwell}, T.~W. and {Williams}, W.~L. and {Brienza}, M. and {Gurkan}, G. and {Mahatma}, V.~H. and {Morabito}, L.~K. and {Prandoni}, I. and {Bondi}, M. and {Ineson}, J. and {Mooney}, S.},
        title = "{Revisiting the Fanaroff-Riley dichotomy and radio-galaxy morphology with the LOFAR Two-Metre Sky Survey (LoTSS)}",
      journal = {\mnras},
         year = 2019,
        month = sep,
       volume = {488},
       number = {2},
        pages = {2701-2721},
          doi = {10.1093/mnras/stz1901},
archivePrefix = {arXiv},
       eprint = {1907.03726},
 primaryClass = {astro-ph.GA},
       adsurl = {https://ui.adsabs.harvard.edu/abs/2019MNRAS.488.2701M}
}

@ARTICLE{predehl21,
       author = {{Predehl}, P. and {Andritschke}, R. and {Arefiev}, V. and {Babyshkin}, V. and {Batanov}, O. and {Becker}, W. and {B{\"o}hringer}, H. and {Bogomolov}, A. and {Boller}, T. and {Borm}, K. and {Bornemann}, W. and {Br{\"a}uninger}, H. and {Br{\"u}ggen}, M. and {Brunner}, H. and {Brusa}, M. and {Bulbul}, E. and {Buntov}, M. and {Burwitz}, V. and {Burkert}, W. and {Clerc}, N. and {Churazov}, E. and {Coutinho}, D. and {Dauser}, T. and {Dennerl}, K. and {Doroshenko}, V. and {Eder}, J. and {Emberger}, V. and {Eraerds}, T. and {Finoguenov}, A. and {Freyberg}, M. and {Friedrich}, P. and {Friedrich}, S. and {F{\"u}rmetz}, M. and {Georgakakis}, A. and {Gilfanov}, M. and {Granato}, S. and {Grossberger}, C. and {Gueguen}, A. and {Gureev}, P. and {Haberl}, F. and {H{\"a}lker}, O. and {Hartner}, G. and {Hasinger}, G. and {Huber}, H. and {Ji}, L. and {Kienlin}, A. v. and {Kink}, W. and {Korotkov}, F. and {Kreykenbohm}, I. and {Lamer}, G. and {Lomakin}, I. and {Lapshov}, I. and {Liu}, T. and {Maitra}, C. and {Meidinger}, N. and {Menz}, B. and {Merloni}, A. and {Mernik}, T. and {Mican}, B. and {Mohr}, J. and {M{\"u}ller}, S. and {Nandra}, K. and {Nazarov}, V. and {Pacaud}, F. and {Pavlinsky}, M. and {Perinati}, E. and {Pfeffermann}, E. and {Pietschner}, D. and {Ramos-Ceja}, M.~E. and {Rau}, A. and {Reiffers}, J. and {Reiprich}, T.~H. and {Robrade}, J. and {Salvato}, M. and {Sanders}, J. and {Santangelo}, A. and {Sasaki}, M. and {Scheuerle}, H. and {Schmid}, C. and {Schmitt}, J. and {Schwope}, A. and {Shirshakov}, A. and {Steinmetz}, M. and {Stewart}, I. and {Str{\"u}der}, L. and {Sunyaev}, R. and {Tenzer}, C. and {Tiedemann}, L. and {Tr{\"u}mper}, J. and {Voron}, V. and {Weber}, P. and {Wilms}, J. and {Yaroshenko}, V.},
        title = "{The eROSITA X-ray telescope on SRG}",
      journal = {\aap},
         year = 2021,
        month = mar,
       volume = {647},
          eid = {A1},
        pages = {A1},
          doi = {10.1051/0004-6361/202039313},
archivePrefix = {arXiv},
       eprint = {2010.03477},
 primaryClass = {astro-ph.HE},
       adsurl = {https://ui.adsabs.harvard.edu/abs/2021A&A...647A...1P}
}

@ARTICLE{vanhaarlem13,
       author = {{van Haarlem}, M.~P. and {Wise}, M.~W. and {Gunst}, A.~W. and {Heald}, G. and {McKean}, J.~P. and {Hessels}, J.~W.~T. and {de Bruyn}, A.~G. and {Nijboer}, R. and {Swinbank}, J. and {Fallows}, R. and {Brentjens}, M. and {Nelles}, A. and {Beck}, R. and {Falcke}, H. and {Fender}, R. and {H{\"o}randel}, J. and {Koopmans}, L.~V.~E. and {Mann}, G. and {Miley}, G. and {R{\"o}ttgering}, H. and {Stappers}, B.~W. and {Wijers}, R.~A.~M.~J. and {Zaroubi}, S. and {van den Akker}, M. and {Alexov}, A. and {Anderson}, J. and {Anderson}, K. and {van Ardenne}, A. and {Arts}, M. and {Asgekar}, A. and {Avruch}, I.~M. and {Batejat}, F. and {B{\"a}hren}, L. and {Bell}, M.~E. and {Bell}, M.~R. and {van Bemmel}, I. and {Bennema}, P. and {Bentum}, M.~J. and {Bernardi}, G. and {Best}, P. and {B{\^\i}rzan}, L. and {Bonafede}, A. and {Boonstra}, A. -J. and {Braun}, R. and {Bregman}, J. and {Breitling}, F. and {van de Brink}, R.~H. and {Broderick}, J. and {Broekema}, P.~C. and {Brouw}, W.~N. and {Br{\"u}ggen}, M. and {Butcher}, H.~R. and {van Cappellen}, W. and {Ciardi}, B. and {Coenen}, T. and {Conway}, J. and {Coolen}, A. and {Corstanje}, A. and {Damstra}, S. and {Davies}, O. and {Deller}, A.~T. and {Dettmar}, R. -J. and {van Diepen}, G. and {Dijkstra}, K. and {Donker}, P. and {Doorduin}, A. and {Dromer}, J. and {Drost}, M. and {van Duin}, A. and {Eisl{\"o}ffel}, J. and {van Enst}, J. and {Ferrari}, C. and {Frieswijk}, W. and {Gankema}, H. and {Garrett}, M.~A. and {de Gasperin}, F. and {Gerbers}, M. and {de Geus}, E. and {Grie{\ss}meier}, J. -M. and {Grit}, T. and {Gruppen}, P. and {Hamaker}, J.~P. and {Hassall}, T. and {Hoeft}, M. and {Holties}, H.~A. and {Horneffer}, A. and {van der Horst}, A. and {van Houwelingen}, A. and {Huijgen}, A. and {Iacobelli}, M. and {Intema}, H. and {Jackson}, N. and {Jelic}, V. and {de Jong}, A. and {Juette}, E. and {Kant}, D. and {Karastergiou}, A. and {Koers}, A. and {Kollen}, H. and {Kondratiev}, V.~I. and {Kooistra}, E. and {Koopman}, Y. and {Koster}, A. and {Kuniyoshi}, M. and {Kramer}, M. and {Kuper}, G. and {Lambropoulos}, P. and {Law}, C. and {van Leeuwen}, J. and {Lemaitre}, J. and {Loose}, M. and {Maat}, P. and {Macario}, G. and {Markoff}, S. and {Masters}, J. and {McFadden}, R.~A. and {McKay-Bukowski}, D. and {Meijering}, H. and {Meulman}, H. and {Mevius}, M. and {Middelberg}, E. and {Millenaar}, R. and {Miller-Jones}, J.~C.~A. and {Mohan}, R.~N. and {Mol}, J.~D. and {Morawietz}, J. and {Morganti}, R. and {Mulcahy}, D.~D. and {Mulder}, E. and {Munk}, H. and {Nieuwenhuis}, L. and {van Nieuwpoort}, R. and {Noordam}, J.~E. and {Norden}, M. and {Noutsos}, A. and {Offringa}, A.~R. and {Olofsson}, H. and {Omar}, A. and {Orr{\'u}}, E. and {Overeem}, R. and {Paas}, H. and {Pandey-Pommier}, M. and {Pandey}, V.~N. and {Pizzo}, R. and {Polatidis}, A. and {Rafferty}, D. and {Rawlings}, S. and {Reich}, W. and {de Reijer}, J. -P. and {Reitsma}, J. and {Renting}, G.~A. and {Riemers}, P. and {Rol}, E. and {Romein}, J.~W. and {Roosjen}, J. and {Ruiter}, M. and {Scaife}, A. and {van der Schaaf}, K. and {Scheers}, B. and {Schellart}, P. and {Schoenmakers}, A. and {Schoonderbeek}, G. and {Serylak}, M. and {Shulevski}, A. and {Sluman}, J. and {Smirnov}, O. and {Sobey}, C. and {Spreeuw}, H. and {Steinmetz}, M. and {Sterks}, C.~G.~M. and {Stiepel}, H. -J. and {Stuurwold}, K. and {Tagger}, M. and {Tang}, Y. and {Tasse}, C. and {Thomas}, I. and {Thoudam}, S. and {Toribio}, M.~C. and {van der Tol}, B. and {Usov}, O. and {van Veelen}, M. and {van der Veen}, A. -J. and {ter Veen}, S. and {Verbiest}, J.~P.~W. and {Vermeulen}, R. and {Vermaas}, N. and {Vocks}, C. and {Vogt}, C. and {de Vos}, M. and {van der Wal}, E. and {van Weeren}, R. and {Weggemans}, H. and {Weltevrede}, P. and {White}, S. and {Wijnholds}, S.~J. and {Wilhelmsson}, T. and {Wucknitz}, O. and {Yatawatta}, S. and {Zarka}, P. and {Zensus}, A. and {van Zwieten}, J.},
        title = "{LOFAR: The LOw-Frequency ARray}",
      journal = {\aap},
         year = 2013,
        month = aug,
       volume = {556},
          eid = {A2},
        pages = {A2},
          doi = {10.1051/0004-6361/201220873},
archivePrefix = {arXiv},
       eprint = {1305.3550},
 primaryClass = {astro-ph.IM},
       adsurl = {https://ui.adsabs.harvard.edu/abs/2013A&A...556A...2V}
}

@ARTICLE{astropy:2022,
       author = {{Astropy Collaboration} and {Price-Whelan}, Adrian M. and {Lim}, Pey Lian and {Earl}, Nicholas and {Starkman}, Nathaniel and {Bradley}, Larry and {Shupe}, David L. and {Patil}, Aarya A. and {Corrales}, Lia and {Brasseur}, C.~E. and {N{\"o}the}, Maximilian and {Donath}, Axel and {Tollerud}, Erik and {Morris}, Brett M. and {Ginsburg}, Adam and {Vaher}, Eero and {Weaver}, Benjamin A. and {Tocknell}, James and {Jamieson}, William and {van Kerkwijk}, Marten H. and {Robitaille}, Thomas P. and {Merry}, Bruce and {Bachetti}, Matteo and {G{\"u}nther}, H. Moritz and {Aldcroft}, Thomas L. and {Alvarado-Montes}, Jaime A. and {Archibald}, Anne M. and {B{\'o}di}, Attila and {Bapat}, Shreyas and {Barentsen}, Geert and {Baz{\'a}n}, Juanjo and {Biswas}, Manish and {Boquien}, M{\'e}d{\'e}ric and {Burke}, D.~J. and {Cara}, Daria and {Cara}, Mihai and {Conroy}, Kyle E. and {Conseil}, Simon and {Craig}, Matthew W. and {Cross}, Robert M. and {Cruz}, Kelle L. and {D'Eugenio}, Francesco and {Dencheva}, Nadia and {Devillepoix}, Hadrien A.~R. and {Dietrich}, J{\"o}rg P. and {Eigenbrot}, Arthur Davis and {Erben}, Thomas and {Ferreira}, Leonardo and {Foreman-Mackey}, Daniel and {Fox}, Ryan and {Freij}, Nabil and {Garg}, Suyog and {Geda}, Robel and {Glattly}, Lauren and {Gondhalekar}, Yash and {Gordon}, Karl D. and {Grant}, David and {Greenfield}, Perry and {Groener}, Austen M. and {Guest}, Steve and {Gurovich}, Sebastian and {Handberg}, Rasmus and {Hart}, Akeem and {Hatfield-Dodds}, Zac and {Homeier}, Derek and {Hosseinzadeh}, Griffin and {Jenness}, Tim and {Jones}, Craig K. and {Joseph}, Prajwel and {Kalmbach}, J. Bryce and {Karamehmetoglu}, Emir and {Ka{\l}uszy{\'n}ski}, Miko{\l}aj and {Kelley}, Michael S.~P. and {Kern}, Nicholas and {Kerzendorf}, Wolfgang E. and {Koch}, Eric W. and {Kulumani}, Shankar and {Lee}, Antony and {Ly}, Chun and {Ma}, Zhiyuan and {MacBride}, Conor and {Maljaars}, Jakob M. and {Muna}, Demitri and {Murphy}, N.~A. and {Norman}, Henrik and {O'Steen}, Richard and {Oman}, Kyle A. and {Pacifici}, Camilla and {Pascual}, Sergio and {Pascual-Granado}, J. and {Patil}, Rohit R. and {Perren}, Gabriel I. and {Pickering}, Timothy E. and {Rastogi}, Tanuj and {Roulston}, Benjamin R. and {Ryan}, Daniel F. and {Rykoff}, Eli S. and {Sabater}, Jose and {Sakurikar}, Parikshit and {Salgado}, Jes{\'u}s and {Sanghi}, Aniket and {Saunders}, Nicholas and {Savchenko}, Volodymyr and {Schwardt}, Ludwig and {Seifert-Eckert}, Michael and {Shih}, Albert Y. and {Jain}, Anany Shrey and {Shukla}, Gyanendra and {Sick}, Jonathan and {Simpson}, Chris and {Singanamalla}, Sudheesh and {Singer}, Leo P. and {Singhal}, Jaladh and {Sinha}, Manodeep and {Sip{\H{o}}cz}, Brigitta M. and {Spitler}, Lee R. and {Stansby}, David and {Streicher}, Ole and {{\v{S}}umak}, Jani and {Swinbank}, John D. and {Taranu}, Dan S. and {Tewary}, Nikita and {Tremblay}, Grant R. and {de Val-Borro}, Miguel and {Van Kooten}, Samuel J. and {Vasovi{\'c}}, Zlatan and {Verma}, Shresth and {de Miranda Cardoso}, Jos{\'e} Vin{\'\i}cius and {Williams}, Peter K.~G. and {Wilson}, Tom J. and {Winkel}, Benjamin and {Wood-Vasey}, W.~M. and {Xue}, Rui and {Yoachim}, Peter and {Zhang}, Chen and {Zonca}, Andrea and {Astropy Project Contributors}},
        title = "{The Astropy Project: Sustaining and Growing a Community-oriented Open-source Project and the Latest Major Release (v5.0) of the Core Package}",
      journal = {\apj},
         year = 2022,
        month = aug,
       volume = {935},
       number = {2},
          eid = {167},
        pages = {167},
          doi = {10.3847/1538-4357/ac7c74},
archivePrefix = {arXiv},
       eprint = {2206.14220},
 primaryClass = {astro-ph.IM},
       adsurl = {https://ui.adsabs.harvard.edu/abs/2022ApJ...935..167A}
}

@ARTICLE{astropy:2018,
       author = {{Astropy Collaboration} and {Price-Whelan}, A.~M. and {Sip{\H{o}}cz}, B.~M. and {G{\"u}nther}, H.~M. and {Lim}, P.~L. and {Crawford}, S.~M. and {Conseil}, S. and {Shupe}, D.~L. and {Craig}, M.~W. and {Dencheva}, N. and {Ginsburg}, A. and {VanderPlas}, J.~T. and {Bradley}, L.~D. and {P{\'e}rez-Su{\'a}rez}, D. and {de Val-Borro}, M. and {Aldcroft}, T.~L. and {Cruz}, K.~L. and {Robitaille}, T.~P. and {Tollerud}, E.~J. and {Ardelean}, C. and {Babej}, T. and {Bach}, Y.~P. and {Bachetti}, M. and {Bakanov}, A.~V. and {Bamford}, S.~P. and {Barentsen}, G. and {Barmby}, P. and {Baumbach}, A. and {Berry}, K.~L. and {Biscani}, F. and {Boquien}, M. and {Bostroem}, K.~A. and {Bouma}, L.~G. and {Brammer}, G.~B. and {Bray}, E.~M. and {Breytenbach}, H. and {Buddelmeijer}, H. and {Burke}, D.~J. and {Calderone}, G. and {Cano Rodr{\'\i}guez}, J.~L. and {Cara}, M. and {Cardoso}, J.~V.~M. and {Cheedella}, S. and {Copin}, Y. and {Corrales}, L. and {Crichton}, D. and {D'Avella}, D. and {Deil}, C. and {Depagne}, {\'E}. and {Dietrich}, J.~P. and {Donath}, A. and {Droettboom}, M. and {Earl}, N. and {Erben}, T. and {Fabbro}, S. and {Ferreira}, L.~A. and {Finethy}, T. and {Fox}, R.~T. and {Garrison}, L.~H. and {Gibbons}, S.~L.~J. and {Goldstein}, D.~A. and {Gommers}, R. and {Greco}, J.~P. and {Greenfield}, P. and {Groener}, A.~M. and {Grollier}, F. and {Hagen}, A. and {Hirst}, P. and {Homeier}, D. and {Horton}, A.~J. and {Hosseinzadeh}, G. and {Hu}, L. and {Hunkeler}, J.~S. and {Ivezi{\'c}}, {\v{Z}}. and {Jain}, A. and {Jenness}, T. and {Kanarek}, G. and {Kendrew}, S. and {Kern}, N.~S. and {Kerzendorf}, W.~E. and {Khvalko}, A. and {King}, J. and {Kirkby}, D. and {Kulkarni}, A.~M. and {Kumar}, A. and {Lee}, A. and {Lenz}, D. and {Littlefair}, S.~P. and {Ma}, Z. and {Macleod}, D.~M. and {Mastropietro}, M. and {McCully}, C. and {Montagnac}, S. and {Morris}, B.~M. and {Mueller}, M. and {Mumford}, S.~J. and {Muna}, D. and {Murphy}, N.~A. and {Nelson}, S. and {Nguyen}, G.~H. and {Ninan}, J.~P. and {N{\"o}the}, M. and {Ogaz}, S. and {Oh}, S. and {Parejko}, J.~K. and {Parley}, N. and {Pascual}, S. and {Patil}, R. and {Patil}, A.~A. and {Plunkett}, A.~L. and {Prochaska}, J.~X. and {Rastogi}, T. and {Reddy Janga}, V. and {Sabater}, J. and {Sakurikar}, P. and {Seifert}, M. and {Sherbert}, L.~E. and {Sherwood-Taylor}, H. and {Shih}, A.~Y. and {Sick}, J. and {Silbiger}, M.~T. and {Singanamalla}, S. and {Singer}, L.~P. and {Sladen}, P.~H. and {Sooley}, K.~A. and {Sornarajah}, S. and {Streicher}, O. and {Teuben}, P. and {Thomas}, S.~W. and {Tremblay}, G.~R. and {Turner}, J.~E.~H. and {Terr{\'o}n}, V. and {van Kerkwijk}, M.~H. and {de la Vega}, A. and {Watkins}, L.~L. and {Weaver}, B.~A. and {Whitmore}, J.~B. and {Woillez}, J. and {Zabalza}, V. and {Astropy Contributors}},
        title = "{The Astropy Project: Building an Open-science Project and Status of the v2.0 Core Package}",
      journal = {\aj},
         year = 2018,
        month = sep,
       volume = {156},
       number = {3},
          eid = {123},
        pages = {123},
          doi = {10.3847/1538-3881/aabc4f},
archivePrefix = {arXiv},
       eprint = {1801.02634},
 primaryClass = {astro-ph.IM},
       adsurl = {https://ui.adsabs.harvard.edu/abs/2018AJ....156..123A}
}

@ARTICLE{astropy:2013,
       author = {{Astropy Collaboration} and {Robitaille}, Thomas P. and {Tollerud}, Erik J. and {Greenfield}, Perry and {Droettboom}, Michael and {Bray}, Erik and {Aldcroft}, Tom and {Davis}, Matt and {Ginsburg}, Adam and {Price-Whelan}, Adrian M. and {Kerzendorf}, Wolfgang E. and {Conley}, Alexander and {Crighton}, Neil and {Barbary}, Kyle and {Muna}, Demitri and {Ferguson}, Henry and {Grollier}, Fr{\'e}d{\'e}ric and {Parikh}, Madhura M. and {Nair}, Prasanth H. and {Unther}, Hans M. and {Deil}, Christoph and {Woillez}, Julien and {Conseil}, Simon and {Kramer}, Roban and {Turner}, James E.~H. and {Singer}, Leo and {Fox}, Ryan and {Weaver}, Benjamin A. and {Zabalza}, Victor and {Edwards}, Zachary I. and {Azalee Bostroem}, K. and {Burke}, D.~J. and {Casey}, Andrew R. and {Crawford}, Steven M. and {Dencheva}, Nadia and {Ely}, Justin and {Jenness}, Tim and {Labrie}, Kathleen and {Lim}, Pey Lian and {Pierfederici}, Francesco and {Pontzen}, Andrew and {Ptak}, Andy and {Refsdal}, Brian and {Servillat}, Mathieu and {Streicher}, Ole},
        title = "{Astropy: A community Python package for astronomy}",
      journal = {\aap},
         year = 2013,
        month = oct,
       volume = {558},
          eid = {A33},
        pages = {A33},
          doi = {10.1051/0004-6361/201322068},
archivePrefix = {arXiv},
       eprint = {1307.6212},
 primaryClass = {astro-ph.IM},
       adsurl = {https://ui.adsabs.harvard.edu/abs/2013A&A...558A..33A}
}

@ARTICLE{oei22,
       author = {{Oei}, Martijn S.~S.~L. and {van Weeren}, Reinout J. and {Vazza}, Franco and {Leclercq}, Florent and {Gopinath}, Akshatha and {R{\"o}ttgering}, Huub J.~A.},
        title = "{Filamentary baryons and where to find them. A forecast of synchrotron radiation from merger and accretion shocks in the local Cosmic Web}",
      journal = {\aap},
         year = 2022,
        month = jun,
       volume = {662},
          eid = {A87},
        pages = {A87},
          doi = {10.1051/0004-6361/202140364},
archivePrefix = {arXiv},
       eprint = {2203.05365},
 primaryClass = {astro-ph.CO},
       adsurl = {https://ui.adsabs.harvard.edu/abs/2022A&A...662A..87O}
}

@ARTICLE{nandra13,
       author = {{Nandra}, Kirpal and {Barret}, Didier and {Barcons}, Xavier and {Fabian}, Andy and {den Herder}, Jan-Willem and {Piro}, Luigi and {Watson}, Mike and {Adami}, Christophe and {Aird}, James and {Afonso}, Jose Manuel and {Alexander}, Dave and {Argiroffi}, Costanza and {Amati}, Lorenzo and {Arnaud}, Monique and {Atteia}, Jean-Luc and {Audard}, Marc and {Badenes}, Carles and {Ballet}, Jean and {Ballo}, Lucia and {Bamba}, Aya and {Bhardwaj}, Anil and {Stefano Battistelli}, Elia and {Becker}, Werner and {De Becker}, Micha{\"e}l and {Behar}, Ehud and {Bianchi}, Stefano and {Biffi}, Veronica and {B{\^\i}rzan}, Laura and {Bocchino}, Fabrizio and {Bogdanov}, Slavko and {Boirin}, Laurence and {Boller}, Thomas and {Borgani}, Stefano and {Borm}, Katharina and {Bouch{\'e}}, Nicolas and {Bourdin}, Herv{\'e} and {Bower}, Richard and {Braito}, Valentina and {Branchini}, Enzo and {Branduardi-Raymont}, Graziella and {Bregman}, Joel and {Brenneman}, Laura and {Brightman}, Murray and {Br{\"u}ggen}, Marcus and {Buchner}, Johannes and {Bulbul}, Esra and {Brusa}, Marcella and {Bursa}, Michal and {Caccianiga}, Alessandro and {Cackett}, Ed and {Campana}, Sergio and {Cappelluti}, Nico and {Cappi}, Massimo and {Carrera}, Francisco and {Ceballos}, Maite and {Christensen}, Finn and {Chu}, You-Hua and {Churazov}, Eugene and {Clerc}, Nicolas and {Corbel}, Stephane and {Corral}, Amalia and {Comastri}, Andrea and {Costantini}, Elisa and {Croston}, Judith and {Dadina}, Mauro and {D'Ai}, Antonino and {Decourchelle}, Anne and {Della Ceca}, Roberto and {Dennerl}, Konrad and {Dolag}, Klaus and {Done}, Chris and {Dovciak}, Michal and {Drake}, Jeremy and {Eckert}, Dominique and {Edge}, Alastair and {Ettori}, Stefano and {Ezoe}, Yuichiro and {Feigelson}, Eric and {Fender}, Rob and {Feruglio}, Chiara and {Finoguenov}, Alexis and {Fiore}, Fabrizio and {Galeazzi}, Massimiliano and {Gallagher}, Sarah and {Gandhi}, Poshak and {Gaspari}, Massimo and {Gastaldello}, Fabio and {Georgakakis}, Antonis and {Georgantopoulos}, Ioannis and {Gilfanov}, Marat and {Gitti}, Myriam and {Gladstone}, Randy and {Goosmann}, Rene and {Gosset}, Eric and {Grosso}, Nicolas and {Guedel}, Manuel and {Guerrero}, Martin and {Haberl}, Frank and {Hardcastle}, Martin and {Heinz}, Sebastian and {Alonso Herrero}, Almudena and {Herv{\'e}}, Anthony and {Holmstrom}, Mats and {Iwasawa}, Kazushi and {Jonker}, Peter and {Kaastra}, Jelle and {Kara}, Erin and {Karas}, Vladimir and {Kastner}, Joel and {King}, Andrew and {Kosenko}, Daria and {Koutroumpa}, Dimita and {Kraft}, Ralph and {Kreykenbohm}, Ingo and {Lallement}, Rosine and {Lanzuisi}, Giorgio and {Lee}, J. and {Lemoine-Goumard}, Marianne and {Lobban}, Andrew and {Lodato}, Giuseppe and {Lovisari}, Lorenzo and {Lotti}, Simone and {McCharthy}, Ian and {McNamara}, Brian and {Maggio}, Antonio and {Maiolino}, Roberto and {De Marco}, Barbara and {de Martino}, Domitilla and {Mateos}, Silvia and {Matt}, Giorgio and {Maughan}, Ben and {Mazzotta}, Pasquale and {Mendez}, Mariano and {Merloni}, Andrea and {Micela}, Giuseppina and {Miceli}, Marco and {Mignani}, Robert and {Miller}, Jon and {Miniutti}, Giovanni and {Molendi}, Silvano and {Montez}, Rodolfo and {Moretti}, Alberto and {Motch}, Christian and {Naz{\'e}}, Ya{\"e}l and {Nevalainen}, Jukka and {Nicastro}, Fabrizio and {Nulsen}, Paul and {Ohashi}, Takaya and {O'Brien}, Paul and {Osborne}, Julian and {Oskinova}, Lida and {Pacaud}, Florian and {Paerels}, Frederik and {Page}, Mat and {Papadakis}, Iossif and {Pareschi}, Giovanni and {Petre}, Robert and {Petrucci}, Pierre-Olivier and {Piconcelli}, Enrico and {Pillitteri}, Ignazio and {Pinto}, C. and {de Plaa}, Jelle and {Pointecouteau}, Etienne and {Ponman}, Trevor and {Ponti}, Gabriele and {Porquet}, Delphine and {Pounds}, Ken and {Pratt}, Gabriel and {Predehl}, Peter and {Proga}, Daniel and {Psaltis}, Dimitrios and {Rafferty}, David and {Ramos-Ceja}, Miriam and {Ranalli}, Piero and {Rasia}, Elena and {Rau}, Arne and {Rauw}, Gregor and {Rea}, Nanda and {Read}, Andy and {Reeves}, James and {Reiprich}, Thomas and {Renaud}, Matthieu and {Reynolds}, Chris and {Risaliti}, Guido and {Rodriguez}, Jerome and {Rodriguez Hidalgo}, Paola and {Roncarelli}, Mauro and {Rosario}, David and {Rossetti}, Mariachiara and {Rozanska}, Agata and {Rovilos}, Emmanouil and {Salvaterra}, Ruben and {Salvato}, Mara and {Di Salvo}, Tiziana and {Sanders}, Jeremy and {Sanz-Forcada}, Jorge and {Schawinski}, Kevin and {Schaye}, Joop and {Schwope}, Axel and {Sciortino}, Salvatore and {Severgnini}, Paola and {Shankar}, Francesco and {Sijacki}, Debora and {Sim}, Stuart and {Schmid}, Christian and {Smith}, Randall and {Steiner}, Andrew and {Stelzer}, Beate and {Stewart}, Gordon and {Strohmayer}, Tod and {Str{\"u}der}, Lothar and {Sun}, Ming and {Takei}, Yoh and {Tatischeff}, V. and {Tiengo}, Andreas and {Tombesi}, Francesco and {Trinchieri}, Ginevra and {Tsuru}, T.~G. and {Ud-Doula}, Asif and {Ursino}, Eugenio and {Valencic}, Lynne and {Vanzella}, Eros and {Vaughan}, Simon and {Vignali}, Cristian and {Vink}, Jacco and {Vito}, Fabio and {Volonteri}, Marta and {Wang}, Daniel and {Webb}, Natalie and {Willingale}, Richard and {Wilms}, Joern and {Wise}, Michael and {Worrall}, Diana and {Young}, Andrew and {Zampieri}, Luca and {In't Zand}, Jean and {Zane}, Silvia and {Zezas}, Andreas and {Zhang}, Yuying and {Zhuravleva}, Irina},
        title = "{The Hot and Energetic Universe: A White Paper presenting the science theme motivating the Athena+ mission}",
      journal = {arXiv e-prints},
         year = 2013,
        month = jun,
          eid = {arXiv:1306.2307},
        pages = {arXiv:1306.2307},
          doi = {10.48550/arXiv.1306.2307},
archivePrefix = {arXiv},
       eprint = {1306.2307},
 primaryClass = {astro-ph.HE},
       adsurl = {https://ui.adsabs.harvard.edu/abs/2013arXiv1306.2307N}
}

@ARTICLE{behroozi13,
       author = {{Behroozi}, Peter S. and {Wechsler}, Risa H. and {Conroy}, Charlie},
        title = "{The Average Star Formation Histories of Galaxies in Dark Matter Halos from z = 0-8}",
      journal = {\apj},
         year = 2013,
        month = jun,
       volume = {770},
       number = {1},
          eid = {57},
        pages = {57},
          doi = {10.1088/0004-637X/770/1/57},
archivePrefix = {arXiv},
       eprint = {1207.6105},
 primaryClass = {astro-ph.CO},
       adsurl = {https://ui.adsabs.harvard.edu/abs/2013ApJ...770...57B}
}

@ARTICLE{fanaroff74,
       author = {{Fanaroff}, B.~L. and {Riley}, J.~M.},
        title = "{The morphology of extragalactic radio sources of high and low luminosity}",
      journal = {\mnras},
         year = 1974,
        month = may,
       volume = {167},
        pages = {31P-36P},
          doi = {10.1093/mnras/167.1.31P},
       adsurl = {https://ui.adsabs.harvard.edu/abs/1974MNRAS.167P..31F}
}

@ARTICLE{mcnamara11,
       author = {{McNamara}, B.~R. and {Rohanizadegan}, Mina and {Nulsen}, P.~E.~J.},
        title = "{Are Radio Active Galactic Nuclei Powered by Accretion or Black Hole Spin?}",
      journal = {\apj},
         year = 2011,
        month = jan,
       volume = {727},
       number = {1},
          eid = {39},
        pages = {39},
          doi = {10.1088/0004-637X/727/1/39},
archivePrefix = {arXiv},
       eprint = {1007.1227},
 primaryClass = {astro-ph.CO},
       adsurl = {https://ui.adsabs.harvard.edu/abs/2011ApJ...727...39M}
}

@ARTICLE{kondapally23,
       author = {{Kondapally}, Rohit and {Best}, Philip N. and {Raouf}, Mojtaba and {Thomas}, Nicole L. and {Dav{\'e}}, Romeel and {Shabala}, Stanislav S. and {R{\"o}ttgering}, Huub J.~A. and {Hardcastle}, Martin J. and {Bonato}, Matteo and {Cochrane}, Rachel K. and {Ma{\l}ek}, Katarzyna and {Morabito}, Leah K. and {Prandoni}, Isabella and {Smith}, Daniel J.~B.},
        title = "{Cosmic evolution of radio-AGN feedback: confronting models with data}",
      journal = {\mnras},
         year = 2023,
        month = aug,
       volume = {523},
       number = {4},
        pages = {5292-5305},
          doi = {10.1093/mnras/stad1813},
archivePrefix = {arXiv},
       eprint = {2306.11795},
 primaryClass = {astro-ph.GA},
       adsurl = {https://ui.adsabs.harvard.edu/abs/2023MNRAS.523.5292K}
}

@ARTICLE{hardcastle19,
       author = {{Hardcastle}, M.~J. and {Williams}, W.~L. and {Best}, P.~N. and {Croston}, J.~H. and {Duncan}, K.~J. and {R{\"o}ttgering}, H.~J.~A. and {Sabater}, J. and {Shimwell}, T.~W. and {Tasse}, C. and {Callingham}, J.~R. and {Cochrane}, R.~K. and {de Gasperin}, F. and {G{\"u}rkan}, G. and {Jarvis}, M.~J. and {Mahatma}, V. and {Miley}, G.~K. and {Mingo}, B. and {Mooney}, S. and {Morabito}, L.~K. and {O'Sullivan}, S.~P. and {Prandoni}, I. and {Shulevski}, A. and {Smith}, D.~J.~B.},
        title = "{Radio-loud AGN in the first LoTSS data release. The lifetimes and environmental impact of jet-driven sources}",
      journal = {\aap},
         year = 2019,
        month = feb,
       volume = {622},
          eid = {A12},
        pages = {A12},
          doi = {10.1051/0004-6361/201833893},
archivePrefix = {arXiv},
       eprint = {1811.07943},
 primaryClass = {astro-ph.GA},
       adsurl = {https://ui.adsabs.harvard.edu/abs/2019A&A...622A..12H}
}

@ARTICLE{croston18,
       author = {{Croston}, J.~H. and {Ineson}, J. and {Hardcastle}, M.~J.},
        title = "{Particle content, radio-galaxy morphology, and jet power: all radio-loud AGN are not equal}",
      journal = {\mnras},
         year = 2018,
        month = may,
       volume = {476},
       number = {2},
        pages = {1614-1623},
          doi = {10.1093/mnras/sty274},
archivePrefix = {arXiv},
       eprint = {1801.10172},
 primaryClass = {astro-ph.GA},
       adsurl = {https://ui.adsabs.harvard.edu/abs/2018MNRAS.476.1614C}
}

@ARTICLE{kelly07,
       author = {{Kelly}, Brandon C.},
        title = "{Some Aspects of Measurement Error in Linear Regression of Astronomical Data}",
      journal = {\apj},
         year = 2007,
        month = aug,
       volume = {665},
       number = {2},
        pages = {1489-1506},
          doi = {10.1086/519947},
archivePrefix = {arXiv},
       eprint = {0705.2774},
 primaryClass = {astro-ph},
       adsurl = {https://ui.adsabs.harvard.edu/abs/2007ApJ...665.1489K}
}

@ARTICLE{desi25,
       author = {{DESI Collaboration} and {Abdul Karim}, M. and {Adame}, A.~G. and {Aguado}, D. and {Aguilar}, J. and {Ahlen}, S. and {Alam}, S. and {Aldering}, G. and {Alexander}, D.~M. and {Alfarsy}, R. and et al.},
        title = "{Data Release 1 of the Dark Energy Spectroscopic Instrument}",
      journal = {\aj},
         year = 2026,
        month = may,
       volume = {171},
       number = {5},
          eid = {285},
        pages = {285},
          doi = {10.3847/1538-3881/ae4c43},
archivePrefix = {arXiv},
       eprint = {2503.14745},
 primaryClass = {astro-ph.CO},
       adsurl = {https://scixplorer.org/abs/2026AJ....171..285D}
}

@ARTICLE{hardcastle25,
       author = {{Hardcastle}, M.~J. and {Pierce}, J.~C.~S. and {Duncan}, K.~J. and {G{\"u}rkan}, G. and {Gong}, Y. and {Horton}, M.~A. and {Mingo}, B. and {R{\"o}ttgering}, H.~J.~A. and {Smith}, D.~J.~B.},
        title = "{Radio AGN selection in LoTSS DR2}",
      journal = {\mnras},
         year = 2025,
        month = may,
       volume = {539},
       number = {2},
        pages = {1856-1878},
          doi = {10.1093/mnras/staf622},
archivePrefix = {arXiv},
       eprint = {2504.09303},
 primaryClass = {astro-ph.GA},
       adsurl = {https://ui.adsabs.harvard.edu/abs/2025MNRAS.539.1856H}
}

@ARTICLE{arnaud05,
       author = {{Arnaud}, M. and {Pointecouteau}, E. and {Pratt}, G.~W.},
        title = "{The structural and scaling properties of nearby galaxy clusters.  II. The M-T relation}",
      journal = {\aap},
         year = 2005,
        month = oct,
       volume = {441},
       number = {3},
        pages = {893-903},
          doi = {10.1051/0004-6361:20052856},
archivePrefix = {arXiv},
       eprint = {astro-ph/0502210},
 primaryClass = {astro-ph},
       adsurl = {https://ui.adsabs.harvard.edu/abs/2005A&A...441..893A}
}

@ARTICLE{barkus26,
       author = {{Barkus}, B. and {Croston}, J.~H. and {Mingo}, B. and {Hardcastle}, M.~J. and {G{\"u}rkan}, G. and {Mahatma}, V.~H.},
        title = "{The diverse morphologies and evolution of low-luminosity edge-brightened radio galaxies}",
      journal = {\mnras},
         year = 2026,
        month = may,
          doi = {10.1093/mnras/stag894},
archivePrefix = {arXiv},
       eprint = {2605.07684},
 primaryClass = {astro-ph.GA},
       adsurl = {https://ui.adsabs.harvard.edu/abs/2026MNRAS.tmp..837B}
}

@ARTICLE{yue26,
       author = {{Yue}, B.-H. and {Best}, P.~N. and {R{\"o}ttgering}, H.~J.~A. and {Duncan}, K.~J. and {Hale}, C.~L. and {Morabito}, L.~K. and {Smith}, D.~J.~B.},
        title = "{Revealing the link between halo mass and radio jet activities in quasars}",
      journal = {arXiv e-prints},
         year = 2026,
        month = jan,
          eid = {arXiv:2601.20576},
        pages = {arXiv:2601.20576},
          doi = {10.48550/arXiv.2601.20576},
archivePrefix = {arXiv},
       eprint = {2601.20576},
 primaryClass = {astro-ph.GA},
       adsurl = {https://scixplorer.org/abs/2026arXiv260120576Y}
}

@ARTICLE{pan26,
       author = {{Pan}, Tong and {Fu}, Yuming and {Rottgering}, H.~J.~A. and {de Jong}, J.~M.~G.~H.~J. and {Hardcastle}, M.~J. and {Mingo}, B. and {Clews}, L. and {Magliocchetti}, M. and {Petley}, J.~W. and {Yue}, Bohan},
        title = "{Probing the environments of FRI and FRII radio galaxies in LoTSS DR2 with galaxy clusters}",
      journal = {\aap},
         year = 2026,
        month = jun,
       volume = {710},
          eid = {A326},
        pages = {A326},
          doi = {10.1051/0004-6361/202557097},
       adsurl = {https://ui.adsabs.harvard.edu/abs/2026A&A...710A.326P}
}

@ARTICLE{shimwell26,
       author = {{Shimwell}, T.~W. and {Hardcastle}, M.~J. and {Tasse}, C. and {Drabent}, A. and {Botteon}, A. and {Williams}, W.~L. and {Best}, P.~N. and {R{\"o}ttgering}, H.~J.~A. and {Br{\"u}ggen}, M. and {Brunetti}, G. and {Callingham}, J.~R. and {Chy{\.z}y}, K.~T. and {Conway}, J.~E. and {De Gasperin}, F. and {Haverkorn}, M. and {Horellou}, C. and {Jackson}, N. and {Miley}, G.~K. and {Morabito}, L.~K. and {Morganti}, R. and {O'Sullivan}, S.~P. and {Schwarz}, D.~J. and {Smith}, D.~J.~B. and {van Weeren}, R.~J. and {Vedantham}, H.~K. and {White}, G.~J. and {Ahmadi}, A. and {Alegre}, L. and {Arias}, M. and {Asabere}, B. and {Bahr-Kalus}, B. and {Barkus}, B. and {Bilicki}, M. and {B{\"o}hme}, L. and {Brentjens}, M. and {Brienza}, M. and {Bomans}, D.~J. and {Bonafede}, A. and {Bonato}, M. and {Bonnassieux}, E. and {Boxelaar}, J.~M. and {Camera}, S. and {Cassano}, R. and {Chilufya}, J. and {Cianfaglione}, M. and {Croston}, J.~H. and {Cuciti}, V. and {Dabhade}, P. and {De Rubeis}, E. and {de Jong}, J.~M.~G.~H.~J. and {Dallacasa}, D. and {Dettmar}, R.~J. and {Duncan}, K.~J. and {Di Gennaro}, G. and {Edler}, H.~W. and {Groeneveld}, C. and {G{\"u}rkan}, G. and {Hajduk}, M. and {Hale}, C.~L. and {Heesen}, V. and {Hoang}, D.~N. and {Hoeft}, M. and {Holties}, H. and {Horton}, M.~A. and {Iacobelli}, M. and {Jamrozy}, M. and {Jarvis}, M.~J. and {Jelic}, V. and {Kadler}, M. and {Kondapally}, R. and {Kunert-Bajraszewska}, M. and {Loose}, M. and {Magliocchetti}, M. and {Ma{\l}ek}, K. and {Manzano}, C. and {McKean}, J.~P. and {Mevius}, M. and {Mingo}, B. and {Miskolczi}, A. and {Misra}, A. and {Mold{\'o}n}, J. and {Nair}, D.~G. and {Nakoneczny}, S.~J. and {Orru}, E. and {Pashapour-Ahmadabadi}, M. and {Pasini}, T. and {Petley}, J. and {Pierce}, J.~C.~S. and {Prandoni}, I. and {Rafferty}, D. and {Rajpurohit}, K. and {Riseley}, C.~J. and {Roberts}, I.~D. and {Sethi}, S. and {Shulevski}, A. and {Stein}, M. and {Stuardi}, C. and {Sweijen}, F. and {ter Veen}, S. and {Timmerman}, R. and {Vaccari}, M. and {Wijnholds}, S.},
        title = "{The LOFAR Two-metre Sky Survey: VII. Third Data Release}",
      journal = {\aap},
         year = 2026,
        month = mar,
       volume = {707},
          eid = {A198},
        pages = {A198},
          doi = {10.1051/0004-6361/202557749},
archivePrefix = {arXiv},
       eprint = {2602.15949},
 primaryClass = {astro-ph.GA},
       adsurl = {https://ui.adsabs.harvard.edu/abs/2026A&A...707A.198S}
}

\appendix
\section{Environment catalogue description}
\label{app:cats}
The environmental measurements presented in the paper are made publicly available at \url{https://lofar-surveys.org/dr2_release.html}. The primary dataset used in this paper is the LoTSS DR2 RLAGN optical environments catalogue, which contains the 383,802 objects of the RLAGN subsample used for the main analysis of the paper. We also release a full LoTSS DR2 source environments catalogue, which includes all 1,755,191 radio sources with $z< 1$ for which an environmental estimate is available. A description of the catalogue columns is provided in Table~\ref{tab:catalogues}.

\begin{table*}
\begin{tabular}{llp{0.5\textwidth}l}
\hline
Column name & Units & Description & Origin\\
\hline
\texttt{Source\_Name}&&Source name&\citet{shimwell22}\\
\texttt{RA}&&LoTSS DR2 source right ascension&\citet{shimwell22}\\
\texttt{DEC}&&LoTSS DR2 source declination&\citet{shimwell22}\\
\texttt{ID\_RA}&&Optical ID right ascension&\citet{hardcastle23}\\
\texttt{ID\_DEC}&&Optical ID declination&\citet{hardcastle23}\\
\texttt{z\_best}&&redshift&\citet{hardcastle23}\\
\texttt{L\_144}&W Hz$^{-1}$&144-MHz luminosity&\citet{hardcastle23}\\
\texttt{Resolved}&&True if radio source is resolved&\citet{hardcastle23}\\
\texttt{LAS}&arcsec&Radio source largest angular scale&\citet{hardcastle23}\\
\texttt{Size}&kpc&Radio source projected physical size&\citet{hardcastle23}\\
\texttt{Mass\_median}&dex($M_{\odot}$)&Stellar mass estimate for host galaxy&\citet{hardcastle23}\\
\texttt{Mass\_l68}&dex($M_{\odot}$)&Lower bound on stellar mass&\citet{hardcastle23}\\
\texttt{Mass\_u68}&dex($M_{\odot}$)&Upper bound on stellar mass&\citet{hardcastle23}\\
\texttt{flag\_mass}&&True if stellar mass is measured and reliable&\citet{hardcastle23}\\
\texttt{clusRA\_bcg}&&Cluster centre right ascension (BCG method) &This work\\
\texttt{clusDec\_bcg}&&Cluster centre declination (BCG method) &This work\\
\texttt{clusRA\_lumw}&&Cluster centre right ascension (LUMW method) &This work\\
\texttt{clusDec\_lumw}&&Cluster centre declination (LUMW method) &This work\\
\texttt{env\_offs\_bcg}&arcsec&Angular offset of host galaxy from cluster centre (BCG method)&This work\\
\texttt{env\_offsp\_bcg}&kpc&Projected physical offset of host galaxy from cluster centre (BCG method)&This work\\
\texttt{env\_offs\_lumw}&arcsec&Angular offset of host galaxy from cluster centre (LUMW method)&This work\\
\texttt{env\_offsp\_lumw}&kpc&Projected physical offset of host galaxy from cluster centre (LUMW method)&This work\\
\texttt{flag\_cen}&&Quality of central position estimate: 1 if BCG and lumw centre positions within projected distance of 250 kpc; 2 if BCG and AGN host within projected 250 kpc distance, but 
BCG and lum positions separated by > 250 kpc; 0 if neither 1 or 2&This work\\
\texttt{Ngal\_bcg}&&Number of galaxies within 1Mpc of BCG centre&This work\\
\texttt{Ngal\_bcg\_bgsub}&&Background subtracted \texttt{Ngal\_bcg}&This work\\
\texttt{L1Mpc\_bgsub\_bcg}&$L*(z)$&1Mpc region environmental richness estimate (BCG method)&This work\\
\texttt{L1Mpc\_bgsub\_bcg\_err}&$L*(z)$&Uncertainty on \texttt{L1Mpc\_bgsub\_bcg}&This work\\
\texttt{L500\_bgsub\_bcg}&$L*(z)$&$1.5R_{500}$ region environmental richness estimate (BCG method) &This work\\
\texttt{L500\_bgsub\_bcg\_err}&$L*(z)$&Uncertainty on \texttt{L500\_bgsub\_bcg}&This work\\
\texttt{R500\_bcg}&&$R_{500}$ estimate (BCG method)&This work\\
\texttt{Ngal\_lumw}&&Number of galaxies within 1Mpc of LUMW centre&This work\\
\texttt{Ngal\_lumw\_bgsub}&&Background subtracted \texttt{Ngal\_lumw}&This work\\
\texttt{L1Mpc\_bgsub\_lumw}&$L*(z)$&1Mpc region environmental richness estimate (LUMW method)&This work\\
\texttt{L1Mpc\_bgsub\_lumw\_err}&$L*(z)$&Uncertainty on \texttt{L1Mpc\_bgsub\_lumw}&This work\\
\texttt{L500\_bgsub\_lumw}&$L*(z)$&$1.5R_{500}$ region environmental richness estimate (LUMW method) &This work\\
\texttt{L500\_bgsub\_lumw\_err}&$L*(z)$&Uncertainty on \texttt{L500\_bgsub\_lumw}&This work\\
\texttt{R500\_lumw}&&$R_{500}$ estimate (LUMW method)&This work\\
\texttt{M500\_est}&$M_{\odot}$&Halo mass estimate (derived from \texttt{L500\_bgsub\_bcg})&This work\\

\texttt{RLAGN}&&True if source in RLAGN sample&This work\\
\texttt{good\_cen}&&True if central position is well defined&This work\\
\texttt{spec\_z}&&True if redshift is spectroscopic&This work\\
\texttt{lcomplete}&&True if source in luminosity complete RLAGN subsample ($0.2 < z < 0.8$ and $L_{\rm 144MHz} > 3 \times 10^{24}\,\text{W}\,\text{Hz}^{-1}$ with defined $M_{500}$ and $M_{*}$)&This work\\
\hline
\end{tabular}
\caption{Column information for LoTSS DR2 environment catalogues}
\label{tab:catalogues}
\end{table*}

%\begin{thebibliography}{99}
%\end{thebibliography}

%%%%%%%%%%%%%%%%%%%%%%%%%%%%%%%%%%%%%%%%%%%%%%%%%%

% Don't change these lines
\bsp	% typesetting comment
\label{lastpage}
\end{document}